\documentclass[
  aps,
  prx,
  reprint,
  superscriptaddress,
  amsmath,
  amssymb,
  longbibliography,
  floatfix
]{revtex4-2}

\usepackage{graphicx}
\usepackage{dcolumn}
\usepackage{bm}
\usepackage{microtype}
\usepackage{hyperref}
\usepackage{braket}
\usepackage{xcolor}
\usepackage{booktabs}
\newcommand{\CZn}{\ensuremath{\mathrm{Ce}_2\mathrm{Zn}_{17}}}
\newcommand{\SM}{Supplemental Material~\cite{SM}}
\newcommand{\LZn}{La$_2$Zn$_{17}$}
\newcommand{\KKL}{$(K,\bar{K},L)$}
\newcommand{\Tbase}{1.6}

\begin{document}

\title{Hidden Order Near the Spin-1/2 Honeycomb Lifshitz Point in Metallic Ce$_2$Zn$_{17}$}

\author{Emily J. Chambers}
\thanks{These authors contributed equally to this work.}
\affiliation{Department of Materials Science and Engineering,
The University of Tennessee, Knoxville, Tennessee 37996, USA}
\affiliation{Center for Advanced Materials and Manufacturing, UTK-MRSEC,
The University of Tennessee, Knoxville, Tennessee 37996, USA}

\author{Fletcher Williams}
\thanks{These authors contributed equally to this work.}
\affiliation{Center for Advanced Materials and Manufacturing, UTK-MRSEC,
The University of Tennessee, Knoxville, Tennessee 37996, USA}
\affiliation{Department of Physics and Astronomy,
The University of Tennessee, Knoxville, Tennessee 37996, USA}

\author{Vasile O. Garlea}
\affiliation{Neutron Scattering Division,
Oak Ridge National Laboratory, Oak Ridge, Tennessee 37831, USA}

\author{Huibo Cao}
\affiliation{Neutron Scattering Division,
Oak Ridge National Laboratory, Oak Ridge, Tennessee 37831, USA}

\author{Yiqing Hao}
\affiliation{Neutron Scattering Division,
Oak Ridge National Laboratory, Oak Ridge, Tennessee 37831, USA}

\author{Colin L. Sarkis}
\affiliation{Neutron Scattering Division,
Oak Ridge National Laboratory, Oak Ridge, Tennessee 37831, USA}

\author{Brenden R. Ortiz}
\affiliation{Materials Science and Technology Division, Oak Ridge National Laboratory, Oak Ridge, Tennessee 37831, USA}

\author{Yiming Qiu}
\affiliation{NIST Center for Neutron Research, National Institute of Standards and Technology, Gaithersburg, Maryland 20899, USA}

\author{Haidong Zhou}
\affiliation{Department of Physics and Astronomy,
The University of Tennessee, Knoxville, Tennessee 37996, USA}

\author{Kipton Barros}
\affiliation{Theoretical Division,
Los Alamos National Laboratory, Los Alamos, New Mexico 87544, USA}

\author{Cristian D. Batista}
\affiliation{Center for Advanced Materials and Manufacturing, UTK-MRSEC,
The University of Tennessee, Knoxville, Tennessee 37996, USA}
\affiliation{Department of Physics and Astronomy,
The University of Tennessee, Knoxville, Tennessee 37996, USA}

\author{Yishu Wang}
\email{wangyishu@utk.edu}
\affiliation{Department of Materials Science and Engineering,
The University of Tennessee, Knoxville, Tennessee 37996, USA}
\affiliation{Center for Advanced Materials and Manufacturing, UTK-MRSEC,
The University of Tennessee, Knoxville, Tennessee 37996, USA}
\affiliation{Department of Physics and Astronomy,
The University of Tennessee, Knoxville, Tennessee 37996, USA}

\date{December 18, 2026}

\begin{abstract}
The spin-$\tfrac12$ honeycomb antiferromagnet with competing first- and second-neighbor exchange is a paradigm of frustration-enhanced quantum fluctuations. Beyond the classical Lifshitz point $J_2/J_1=1/6$, the collinear N\'eel state gives way to a ring of degenerate spirals, yet no effective spin-$\tfrac12$ material has been shown to reach this regime. Here we show that metallic \CZn{}, built from ABC-stacked honeycomb layers, brings such exchange close to the Lifshitz point with RKKY interactions supplying the competition, and hosts an order hidden from conventional probes. The transition in \CZn{} at $1.59\,\mathrm{K}$ produces no detectable magnetic Bragg intensity, and crystal-field spectroscopy reveals a well-isolated Ce Kramers doublet with $g_{\parallel c}\gg g_{\perp c}$, leaving the in-plane pseudospin nearly invisible to neutrons. The $c$-axis component, by contrast, carries sharp, dispersive excitations, which we map by inelastic neutron scattering. Polarization analysis and a Goldstone-like mode that fades toward the nuclear Bragg positions identify in-plane order, which the spectrum places at $\mathbf{k}=0$ as an antiferromagnet carrying higher-rank multipoles. The dispersion, with a large acoustic--optical splitting, further constrains an anisotropic exchange Hamiltonian. All models within the seven-parameter XXZ family that we found consistent with these spectra give $J_2/J_1\approx 0.2$, and in all of them the leading $1/S$ correction to the soft-mode energy exceeds the harmonic energy. We trace both features to a three-dimensional analog of the $J_1$--$J_2$ model, in which interlayer couplings stabilize the collinear in-plane order although the honeycomb couplings alone lie beyond the Lifshitz point, while the $c$-axis fluctuations soften on a nearly degenerate ring. In three separate scattering geometries, the soft modes below $T_{\mathrm N}$ are located on the calculated ring within a few percent, and the diffuse scattering above $T_{\mathrm N}$ follows the predicted valley. We thus establish a diagnostic of strong  quantum fluctuations by evaluating the leading $1/S$ correction across the Hamiltonians consistent with a spin-wave fit, and demonstrate its utility in revealing spin-$1/2$ honeycomb Lifshitz physics in a three-dimensional metal.
\end{abstract}

\maketitle

\section{Introduction}

Frustration from competing exchange is a controlled route to strong quantum fluctuations. Unlike geometric frustration, which is fixed by the lattice, frustration on a bipartite lattice can be tuned by further-neighbor exchange, and the honeycomb lattice, with the smallest coordination number of three, makes quantum fluctuations strong from the outset. In the honeycomb $J_1$--$J_2$ model, the N\'eel state becomes classically unstable at the Lifshitz point $J_2/J_1=1/6$, beyond which the energy minimum spreads over a ring of degenerate spirals~\cite{Rastelli1979,Mulder2010,Okumura2010}. For spin $\tfrac12$, N\'eel order is predicted to survive slightly beyond this point despite growing quantum fluctuations~\cite{Mulder2010,Cabra2011}, and to give way to plaquette or other nonmagnetic states near $J_2/J_1\approx0.2$--$0.22$~\cite{Albuquerque2011,Ganesh2013,Zhu2013,Gong2013,Bishop2013}. Experimentally, this regime has been approached only partly. The effective spin-$\tfrac12$ honeycomb magnet $\mathrm{YbBr_3}$, with $J_2/J_1\approx0.13$ below the Lifshitz point, shows short-range N\'eel correlations and fluctuations attributed to plaquettes, without long-range order~\cite{Wessler2020}. Later measurements up to the field-polarized state, however, found that nearest-neighbor exchange alone accounts for its spectrum~\cite{Hernandez2025}. The ring-shaped diffuse scattering characteristic of a spiral spin liquid, in turn, has been mapped in single crystals only for large spins, in the honeycomb magnet $\mathrm{FeCl_3}$~\cite{Gao2022} and on the diamond lattice of $\mathrm{MnSc_2S_4}$~\cite{Gao2017}. A spiral spin liquid has also been proposed for honeycomb $\mathrm{GdZnPO}$ from bulk measurements~\cite{Wan2024} and inferred from powder data for the effective spin-$\tfrac12$ magnet $\mathrm{LiYbO_2}$ on a stretched diamond lattice~\cite{Graham2023}.

Effective spin-$\tfrac12$ moments arise naturally from the Kramers doublets of $f$ electrons of rare-earth ions. Reaching the regime near the Lifshitz point, however, requires a sizable second-neighbor exchange, which is hard to achieve in insulators. Metals offer a way around this limitation. The Ruderman--Kittel--Kasuya--Yosida (RKKY) interaction couples local moments over many neighbors with a sign that oscillates on a scale set by the Fermi surface, so that further-neighbor couplings can compete with the nearest-neighbor one and frustrate a bipartite lattice~\cite{Batista2016,Hayami2021}. When RKKY exchange dominates over Kondo screening, this frustration acts as a tuning axis for quantum fluctuations distinct from the Kondo coupling of the canonical Doniach picture~\cite{Doniach1977,Lohneysen2007,Coleman1989,Coleman2010}. Yet the same ingredients that make this route attractive also raise two obstacles. The spin--orbit coupling that produces effective spin-$\tfrac12$ doublets renders them strongly anisotropic, which can hide the order from dipolar probes, and the long range of the RKKY interaction makes the Hamiltonian that places a material relative to the Lifshitz point difficult to establish.

The first obstacle concerns the visibility of the order. The pseudospin of a spin--orbit-coupled doublet carries not only a magnetic dipole but also higher-rank multipoles, arising from the anisotropic wave function set by the crystal electric field (CEF)~\cite{Kuramoto2009,Santini2009}. When the ordered components have small dipolar matrix elements, the order appears hidden from dipolar probes~\cite{Li2016,Patri2019}. Neutron scattering can still detect such multipoles directly, at large momentum transfer, or their order indirectly, through a lattice distortion or field-induced dipolar modulation, as demonstrated in $\mathrm{Ce_2Sn_2O_7}$~\cite{Sibille2020}, $\mathrm{DyB_4}$~\cite{Sim2016}, $\mathrm{CeB_6}$~\cite{Sera2001}, and $\mathrm{PrPb_3}$~\cite{Onimaru2005}. In inelastic neutron scattering (INS), by contrast, the excitations of a multipolar ordered state can carry dipolar weight, so that its dynamics remain visible in zero field even when its statics are not~\cite{Li2016}. The dispersion and dynamical spin structure factor $\mathcal{S}(\mathbf Q,\omega)$ of these excitations encode the ordering wave vector and the exchange interactions~\cite{Portnichenko2020}. This approach has revealed dominant quadrupolar interactions in $\mathrm{PrOs}_4\mathrm{Sb}_{12}$~\cite{Kuwahara2005}, intertwined dipolar and multipolar order in $\mathrm{TmMgGaO}_4$ ~\cite{Shen2019}, and the anisotropic exchange that reduces the ordered moment in $\mathrm{Nd}_2\mathrm{Zr}_2\mathrm{O}_7$~\cite{Lhotel2015,Petit2016,Benton2016,Xu2020}.

The second obstacle follows from this reliance on collective dynamics, which makes reliable microscopic modeling unusually consequential. In practice, linear spin-wave theory is efficient enough to explore many candidate Hamiltonians, but with the numerous parameters that long-range RKKY exchange requires~\cite{Scheie2022Gd}, several parameter sets can reproduce the measured spectrum equally well, and a unique solution, although always sought, is not guaranteed. Moreover, agreement at harmonic order is no guarantee of reliability, because quantum corrections from magnon interactions can be substantial~\cite{Zhitomirsky2013,Thompson2017}, particularly near an instability such as the Lifshitz point. A common remedy is to fit field-polarized spectra, in which these corrections are suppressed~\cite{Coldea2002,Sala2023}. For strongly anisotropic moments, however, the required fields may be out of reach, or the polarized excitations nearly invisible to neutrons~\cite{Huang2014,Rau2019}. The alternative is to evaluate the corrections in zero field, but even the leading $1/S$ correction has traditionally required a calculation tailored to each magnetic structure~\cite{Chernyshev2009,Scheie2024NLSWT}, which is impractical when many candidate Hamiltonians must be compared. As a result, the effective spin-$\tfrac12$ moments of spin--orbit doublets in metals, though a promising platform for $J_1$--$J_2$ Lifshitz physics, are difficult both to probe and to model reliably.

\begin{figure*}[!t]
    \centering
    \includegraphics[width=\textwidth]{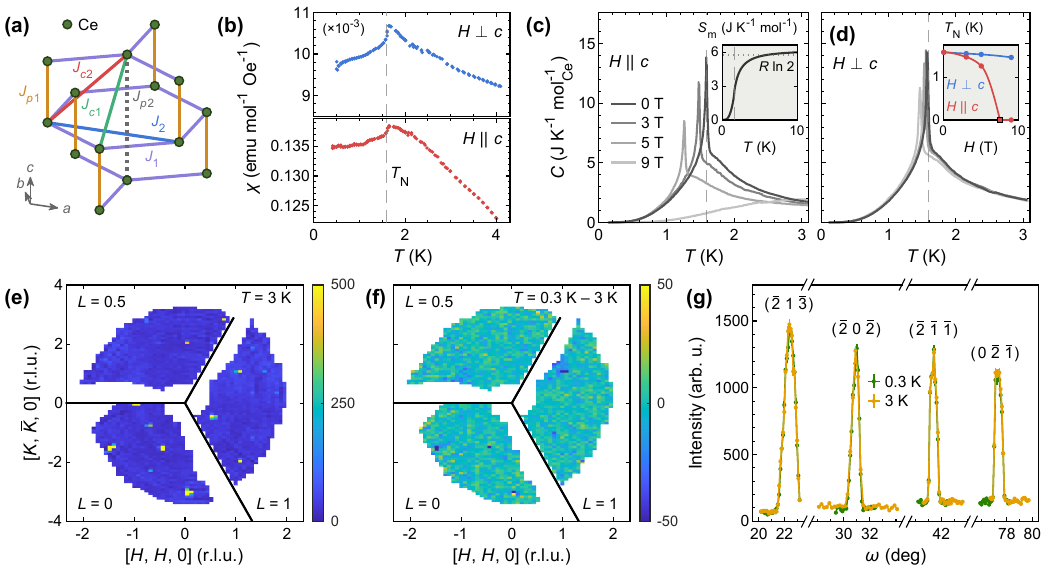}
    \caption{\textbf{Thermodynamic transition and elastic neutron scattering in \CZn{}.} (a) Rhombohedral $R\bar{3}m$ crystal structure, showing the Ce honeycomb layers (green), linked by Ce pairs along $c$, within the Zn framework (not shown). The exchange paths of Table~\ref{tab:exchange} are indicated. (b) Low-temperature susceptibility for $H\perp c$ (blue, top panel) and $H\parallel c$ (red, bottom panel); the dashed line marks $T_{\mathrm N}=1.59\,\mathrm{K}$. (c,d) Heat capacity in fields along $c$ and in-plane, respectively. The insets show the magnetic entropy relative to $R\ln 2$ (horizontal dashed line) across $T_{\mathrm N}$ (vertical dashed line) in (c), and the field dependence of the transition temperature for both orientations in (d). For $H\parallel c$, the total suppression at $7.5$~T was inferred from $M$ vs. $H$~\cite{Sato1988}, while at $9$~T no heat-capacity anomaly was resolved down to $0.12$~K. (e,f) Elastic intensity at $T=3$~K and the difference between $T=0.3$~K and $3$~K assembled from reciprocal-space sections at $L=0$, $1/2$, and $1$. (g) Rocking scans through selected reflections at low $|\bf Q|$, comparing $0.3\,\mathrm{K}$ and $3\,\mathrm{K}$.
    }
    \label{fig:ThermodynamicProp}
\end{figure*}

In metallic \CZn{}, we show that the spin dynamics identify the hidden order, and that the breakdown of spin-wave theory shared across multiple candidate Hamiltonians reveals, rather than obscures, the Lifshitz physics. \CZn{} crystallizes in the rhombohedral $R\bar{3}m$ structure, with two Ce ions per primitive cell forming ABC-stacked honeycomb layers that are linked by Ce pairs~\cite{Iandelli1967,Siegrist1987} (Fig.~\ref{fig:ThermodynamicProp}(a)). Earlier studies reported a stable trivalent Ce state, strong magnetic anisotropy, and a thermodynamic transition near $1.6\,\mathrm{K}$, with no evidence of a dense Kondo effect~\cite{Sato1987,Sato1988,Sato1989}, and magnetization was interpreted in terms of an Ising antiferromagnet with moments along $c$~\cite{Sato1988}. Surprisingly, below this transition, we detected no magnetic Bragg peaks but sharp, dispersive magnetic excitations. Crystal-field spectroscopy establishes a well-isolated Kramers doublet with $g_\parallel\gg g_\perp$, for which in-plane moments are nearly invisible to neutrons whereas $c$-axis moments scatter strongly (Sec.~\ref{sec:transition}). On this basis, the polarization of the excitations and a Goldstone mode that fades toward the nuclear Bragg positions identify in-plane pseudospin order, which the spectrum places at $\mathbf{k}=0$ as an antiferromagnet carrying higher-rank multipoles (Secs.~\ref{sec:order} and \ref{sec:landscape}). We model the dynamics with an XXZ Hamiltonian, fitted to the dispersion along selected cuts and tested against $\mathcal{S}(\mathbf Q,\omega)$ over the full data set. Several parameter sets pass this test, and their shared features prove highly informative (Sec.~\ref{sec:landscape}). Each places $J_2/J_1\approx0.2$ just beyond the classical Lifshitz point, and each yields a leading $1/S$ shift of the soft-mode energies that exceeds the harmonic energies. Both features point to a ring of nearly degenerate states, which is further confirmed in three separate scattering geometries, both in the ordered state and above $T_{\mathrm N}$ (Sec.~\ref{sec:lifshitz}).

These results support a mechanism for hidden order in which exchange anisotropy selects an in-plane pseudospin state carrying higher-rank multipoles, while $g$-tensor anisotropy, set by the single-ion wave function rather than by symmetry, suppresses its static dipolar signature. In \CZn{}, RKKY-mediated competition supplies frustration that places the effective spin-$\tfrac12$ honeycomb layers beyond the classical Lifshitz point while the order survives, and the associated ring of nearly degenerate states, so far mapped in single crystals only for large spins, appears directly in the scattering.

\section{A Hidden transition in an Ising-Doublet Magnet}
\label{sec:transition}

A magnetic phase transition in \CZn{} occurs at $T_{\mathrm N}=1.59\,\mathrm{K}$, evidenced by a peak in the low-field magnetic susceptibility (Fig.~\ref{fig:ThermodynamicProp}(b)) accompanied by a sharp zero-field anomaly in the specific heat (Fig.~\ref{fig:ThermodynamicProp}(c,d)). A field $H\parallel c$ rapidly suppresses the transition temperature, and the specific-heat anomaly is no longer visible at $9\,\mathrm{T}$ (Fig.~\ref{fig:ThermodynamicProp}(c)). For this field orientation, the magnetization at $T=0.4\,\mathrm{K}$ rises to $\approx2.0\,\mu_{\mathrm B}$/Ce at $7\,\mathrm{T}$, the highest field measured (\SM); at $1.3$~K it saturates near $7.5\,\mathrm{T}$ at $\approx1.8\,\mu_{\mathrm B}$/Ce~\cite{Sato1988}. In contrast, a field perpendicular to $c$ suppresses the transition much more weakly, reducing $T_{\mathrm N}$ from $1.59\,\mathrm{K}$ at zero field to $1.50\,\mathrm{K}$ at $9\,\mathrm{T}$ (Fig.~\ref{fig:ThermodynamicProp}(d)). The susceptibility shows a corresponding anisotropy, with $\chi$ for $H\parallel c$ exceeding the basal-plane value by about an order of magnitude just above $T_{\mathrm N}$ (Fig.~\ref{fig:ThermodynamicProp}(b) and Ref.~\cite{Sato1987}).

Despite the thermodynamic transition, neutron diffraction reveals no additional magnetic Bragg intensity (Fig.~\ref{fig:ThermodynamicProp}(e--g)). Neither mesh scans over an extended region of reciprocal space nor rocking scans through weak low-$\lvert\mathbf Q\rvert$ nuclear reflections show new peaks or additional intensity on cooling from $3$ to $0.3\,\mathrm{K}$. Mesh scans bound any in-plane $\mathbf k=0$ ordered moment to $\lesssim0.16\,\mu_{\mathrm B}$, independent of its in-plane direction and of the domain populations (\SM).

\begin{figure}[t]
    \centering
    \includegraphics[width=\linewidth]{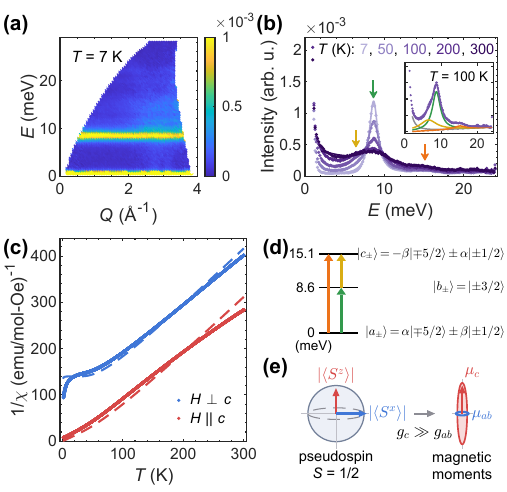}
    \caption{\textbf{Crystal-field states and anisotropic dipolar moments in \CZn{}.} (a) Powder inelastic neutron spectrum at $7\,\mathrm{K}$, measured with incident energy $E_i=30\,\mathrm{meV}$. (b) Energy cuts for the indicated temperatures, integrated over $Q\leq2\,\text{\AA}^{-1}$. Arrows indicate the principal excitation near $8.6\,\mathrm{meV}$, the weaker feature near $15.1\,\mathrm{meV}$, and the thermally activated contribution near $6.4\,\mathrm{meV}$. Inset: decomposition of the $100\,\mathrm{K}$ spectrum into the three interdoublet transitions, their sum, and the fitted background. (c) Measured inverse susceptibility (symbols) and the calculation from the refined CEF states (dashed lines) for $H\parallel c$ (red) and $H\perp c$ (blue). (d) Three-doublet level scheme and wave-function parameterization within the Ce$^{3+}$, $J=5/2$ manifold. (e) Projection of the pseudospin onto the magnetic moment: $g_\parallel\gg g_\perp$ produces a large $c$-axis dipolar response and a strongly suppressed basal-plane response. }
    \label{fig:CEF}
\end{figure}

The contrast between the thermodynamic anomalies and the absence of magnetic Bragg intensity is sharpest for the Ising antiferromagnet proposed earlier~\cite{Sato1988}, for which the single-ion state inferred from susceptibility and saturated magnetization implies a moment of $\approx1.71\,\mu_{\mathrm B}$ along $c$ that would produce strong magnetic Bragg peaks. This motivates a closer look at the single-ion states and their dipolar matrix elements. For Ce$^{3+}$, these states arise from the splitting of the $J=5/2$ manifold by the local $C_{3v}$ crystal field, described by the Stevens Hamiltonian
\begin{equation}
H_{\rm CEF}
= B_2^0\,O_2^0
+ B_4^0\,O_4^0
+ B_4^3\,O_4^3,
\label{eq:CEF}
\end{equation}
where $B_2^0$, $B_4^0$, and $B_4^3$ are constrained by the energies and intensities of transitions between the CEF levels. The six states form three Kramers doublets parameterized as $\ket{a_\pm}=\alpha\ket{\mp5/2}\pm\beta\ket{\pm1/2}$, $\ket{b_\pm}=\ket{\pm3/2}$, and $\ket{c_\pm}=-\beta\ket{\mp5/2}\pm\alpha\ket{\pm1/2}$, with $\alpha^2+\beta^2=1$.

Neutron spectroscopy has established the CEF schemes of other members of the $R_2$Zn$_{17}$ family~\cite{Ibarra1992,Garcia-Landa1995}, whereas for \CZn{} the level scheme has so far been inferred only from the anisotropic magnetic susceptibility~\cite{Sato1988}. Here we determine it directly by inelastic neutron scattering. At $T=7\,\mathrm{K}$, a non-dispersive excitation is observed near $8.6\,\mathrm{meV}$ (Fig.~\ref{fig:CEF}(a)). On warming to $300\,\mathrm{K}$, this response broadens asymmetrically toward lower energies, and its temperature evolution (Fig.~\ref{fig:CEF}(b)) constrains the Stevens parameters of Eq.~(\ref{eq:CEF}). A simultaneous fit to the spectra at all the measured temperatures yields $\alpha=0.989(3)$ and $\beta=0.146(19)$, with $a$ as the ground doublet and $b$ and $c$ lying at $8.6$ and $15.1\,\mathrm{meV}$, respectively (inset of Fig.~\ref{fig:CEF}(b)). Here the uncertainties are systematic, estimated from the spread of physically acceptable fits (\SM). The small $\beta$ suppresses the dipolar matrix elements between $a$ and $c$, which scale as $\alpha\beta$, consistent with the weak visibility of the $\sim15\,\mathrm{meV}$ transition at $7\,\mathrm{K}$, whereas the dipole-allowed $b$--$c$ transition, connecting their dominant $\ket{\pm3/2}$ and $\ket{\pm1/2}$ components, gains spectral weight near $6.4\,\mathrm{meV}$ as the $8.6\,\mathrm{meV}$ doublet becomes thermally populated. The same solution captures the overall susceptibility anisotropy between $10$ and $300\,\mathrm{K}$ (Fig.~\ref{fig:CEF}(c)), providing an independent check of the CEF description. Below about $10\,\mathrm{K}$, the measured basal-plane susceptibility exceeds the calculation. A similar downturn of the inverse susceptibility appears in Ref.~\cite{Sato1988} for a different crystal, which suggests an intrinsic origin, such as an enhancement of the in-plane susceptibility by exchange correlations above $T_{\mathrm N}$, rather than a sample-specific artifact. The resulting level scheme is shown in Fig.~\ref{fig:CEF}(d). The susceptibility-based scheme~\cite{Sato1988} placed the excited doublets near $12$ and $24\,\mathrm{meV}$ with $\beta\simeq0.41$. Direct spectroscopy places both levels lower and gives a ground doublet with about one third of that $\ket{\pm1/2}$ admixture amplitude, which raises $g_\parallel$ from $\approx3.42$ to $4.18(3)$ and reduces $g_\perp$ from $\approx0.43$ to $0.055(14)$.

The first excited doublet at $8.6\,\mathrm{meV}$ lies well above the ordering scale $k_{\mathrm B}T_{\mathrm N}\simeq0.14\,\mathrm{meV}$, allowing us to describe the low-energy degrees of freedom by a pseudospin-$\tfrac12$, with Pauli matrices $\sigma^{\alpha}$ acting on the ground-state Kramers doublet $\ket{a_\pm}$. Projecting the magnetic moment onto this doublet gives $\mu^{z}=g_{\parallel}\mu_{\mathrm B}\sigma^{z}/2$ and $\mu^{x,y}=g_{\perp}\mu_{\mathrm B}\sigma^{x,y}/2$, with $g_{\parallel}\simeq4.18(3)$ and $g_{\perp}\simeq0.055(14)$. The corresponding single-ion saturation moments, $g_\alpha\mu_{\mathrm B}/2$, are approximately $2.09(1)\,\mu_{\mathrm B}$ along $c$ and $0.028(7)\,\mu_{\mathrm B}$ within the basal plane (Fig.~\ref{fig:CEF}(e)). The $c$-axis value agrees with the $\approx2.0\,\mu_{\mathrm B}$/Ce reached at $7\,\mathrm{T}$, indicating that the moments are nearly saturated there (\SM). These unequal moment scales establish a single-ion contribution to the bulk anisotropy, including the much more efficient suppression of $T_{\mathrm N}$ by a $c$-axis field (Fig.~\ref{fig:ThermodynamicProp}(c,d)), and imply strongly anisotropic dipolar visibility in neutron scattering.

\begin{figure*}[t]
    \centering
    \includegraphics[width=\textwidth]{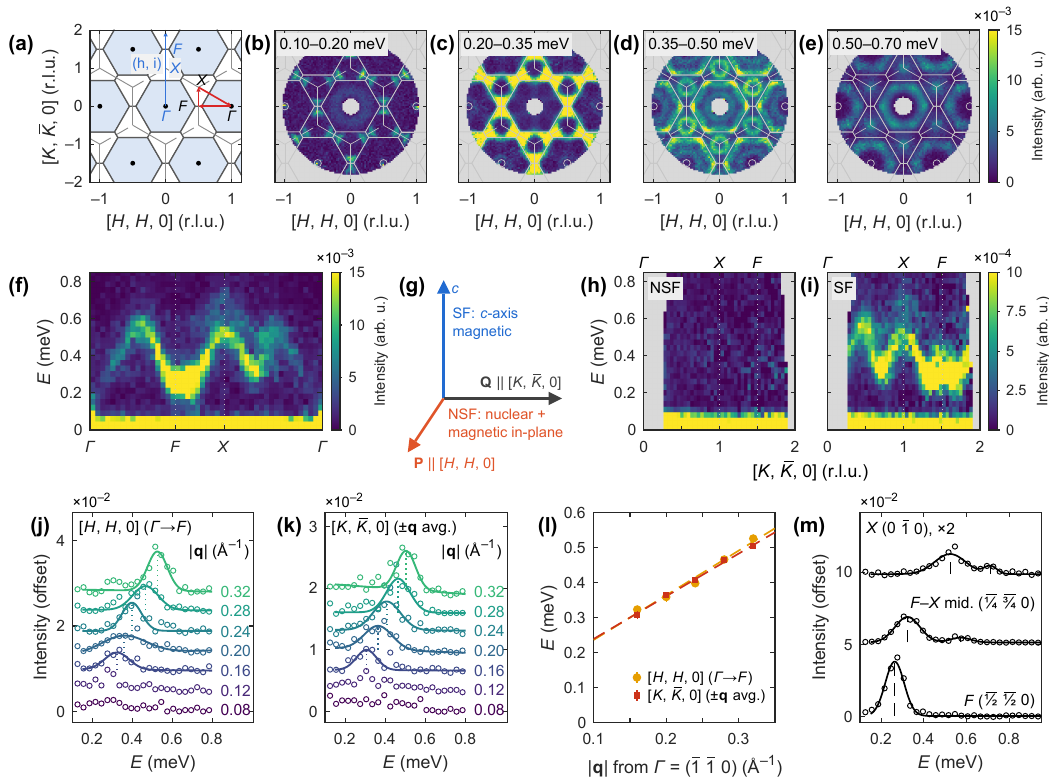}
    \caption{\textbf{Collective excitations of \CZn{} in the $(H,K,0)$ plane at $T=0.3$~K.}
   (a)~Brillouin zones in the $(H,K,0)$ plane, sectioned from the three-dimensional zones (solid lines). Shaded sections belong to zones centered on in-plane reciprocal-lattice points ($\Gamma$, filled circles), unshaded ones to zones centered at finite $L$, such as $(1,0,1)$. Dashed lines show the Wigner--Seitz hexagons of the in-plane Bragg lattice. Red and blue lines mark the paths in (f) and (h,i). High-symmetry points are defined in Table~\ref{tab:hsp} and Fig.~\ref{fig:BZ3D} of the \SM.
    (b)--(e)~Constant-energy maps over the energy windows indicated. Open circles mark $\Gamma$.
    (f)~Spectrum along the high-symmetry path $\Gamma$--$F$--$X$--$\Gamma$ indicated in red in (a).
    (g--i)~Polarization analysis along $\mathbf{Q}\parallel[K,\bar{K},0]$ with $\mathbf P\parallel[H,H,0]$ (g), showing the non-spin-flip (h) and spin-flip (i) channels. These data were measured with the $(K,\bar K,L)$ plane horizontal ($P_z$ vertical) but, with $L=0$, they lie in the $(H,K,0)$ plane.
    (j--l)~Goldstone mode. Energy cuts at the indicated $|\mathbf q|$ from $\Gamma=(\bar{1},\bar{1},0)$ along $[H,H,0]$ (j) and $[K,\bar{K},0]$ (k, averaged over $\pm\mathbf q$), offset vertically. Lines for $|\mathbf q|\geq0.16$~\AA$^{-1}$ are Gaussian fits on a linear background, with dotted lines at the peak energies, which are plotted in (l). Linear fits in (l) (dashed) give velocities $v_{[H,H,0]} = 1.3(1)$ and $v_{[K,\bar{K},0]} = 1.22(5)$~meV\,\AA{}.
    (m)~Energy cuts at $F=(\bar{\tfrac12},\bar{\tfrac12},0)$, the $F$--$X$ midpoint $(\bar{\tfrac14},\bar{\tfrac34},0)$, and $X=(0,\bar{1},0)$, offset vertically ($X$ scaled by 2). Lines are Gaussian fits; vertical dashed lines at the fitted peak energies show the lower and upper branches.}
    \label{fig:HK0}
\end{figure*}

\begin{figure*}[t]
    \centering
    \includegraphics[width=\textwidth]{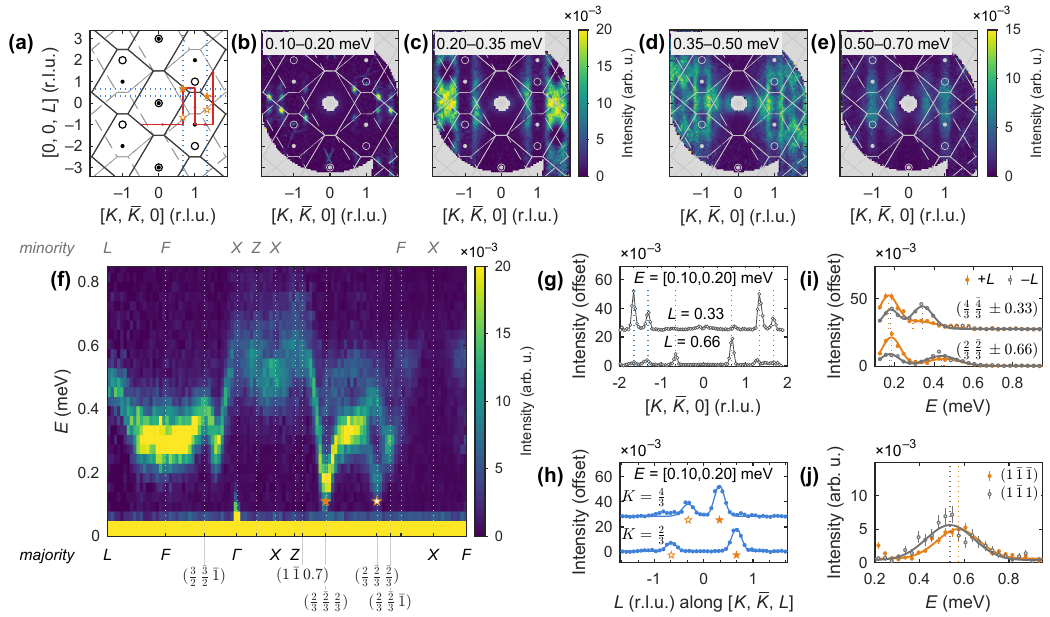}
    \caption{\textbf{Collective excitations of \CZn{} in the $(K,\bar K,L)$ plane at $T=0.3$~K.} The two structural twins, related by $L\rightarrow-L$, contribute with populations of $\approx71{:}29$ (\SM). Panels (b),(c) and (d),(e) share the color bars to their right, and (f) has its own.
   (a)~Brillouin zones in the $(K,\bar K,L)$ plane for the majority (solid lines) and minority (dashed lines) twins. Circles mark the zone centers ($\Gamma$) of the majority (filled), minority (open), and both twins (circled dots), and stars the soft-mode positions $\mathbf q^{*}$ of the majority twin and their mirror images at $-L$. The red line is the path in (f), and blue lines mark the cuts in (g) and (h). High-symmetry points are defined in Table~\ref{tab:hsp} and Fig.~\ref{fig:BZ3D} of the \SM.
    (b)--(e)~Constant-energy maps over the same energy windows as Fig.~\ref{fig:HK0}(b)--(e).
    (f)~Spectrum along the path in (a), with coordinates and high-symmetry points labeled for the majority (below) and minority (above) twins. Stars as in (a).
   (g)~Constant-energy cuts along $[K,\bar{K},0]$ at the indicated $L$, offset vertically. Dotted lines mark $K=\pm\tfrac23$, $\pm\tfrac43$, and $\pm\tfrac53$.
(h)~Constant-energy cuts along $[0,0,L]$ at the indicated $K$. Lines are fits to two Gaussians on a constant background; stars mark the fitted peak centers ($+L$, filled; $-L$, open). Curves are offset vertically for clarity.
(i)~Energy cuts at $\mathbf q^{*}$ ($+L$, filled) and its mirror image ($-L$, open), offset vertically, with two-Gaussian fits and dotted lines at the peak energies. The soft mode near $0.2$~meV comes from the majority twin at $+L$ and from the minority twin at $-L$, and the band at $0.3$--$0.4$~meV the reverse.
(j)~Energy cuts at $(1,\bar{1},\bar{1})$, a zone center of the majority twin and an $X$ point of the minority twin, and at $(1,\bar{1},1)$, where the roles are reversed. Lines are Gaussian fits.}
    \label{fig:H0L}
\end{figure*}

\section{In-plane Pseudospin Order at $\mathbf k=0$}
\label{sec:order}
Although no additional magnetic Bragg intensity is detected, inelastic neutron scattering at $T=0.3$~K reveals sharp, dispersive excitations with the principal branch lying below $\sim0.6$~meV. Figures~\ref{fig:HK0} and \ref{fig:H0L} present constant-energy maps, spectra, and one-dimensional cuts measured in the $(H,K,0)$ and $(K,\bar K,L)$ planes, respectively. On warming, these modes soften and give way to diffuse scattering above $T_{\mathrm N}$ (Fig.~\ref{fig:SI_Tdep} of the \SM), confirming that they are collective excitations of the ordered state. They therefore constrain both the magnetic structure and the underlying exchange interactions.

We employed polarization analysis with $P_z$ perpendicular to the $(K,\bar K,L)$ scattering plane to identify the fluctuating components. In this geometry, for $\mathbf{Q}\parallel[K,\bar{K},0]$ (Fig.~\ref{fig:HK0}(g)), the spin-flip (SF) channel probes fluctuations of the moment component along the $c$-axis, while the non-spin-flip (NSF) channel probes the nuclear scattering together with  fluctuations of the honeycomb-plane component  parallel to $\mathbf P$ and perpendicular to $\mathbf{Q}$ ~\cite{Moon1969,Zaliznyak2017}, averaged over the three domains. The dispersive mode appears in the SF channel and is absent from the NSF channel (Fig.~\ref{fig:HK0}(h,i)), showing that the observed excitations involve fluctuations along the $c$-direction, the only component with appreciable dipolar visibility for $g_{\parallel}\gg g_{\perp}$. By the same anisotropy, any static $c$-axis component would scatter strongly ($\mu_{\parallel}\approx2\,\mu_{\mathrm B}$), so the absence of magnetic Bragg intensity argues against a sizable $\sigma^{z}$ component, in contrast to the Ising antiferromagnet with moments along $c$ inferred from earlier magnetization measurements~\cite{Sato1988}. Moreover, spin waves in an ordered magnet are fluctuations transverse to the ordered moment, so sharp, dispersive modes with fluctuations along the $c$-axis imply an ordered pseudospin lying in the honeycomb plane.

In-plane order makes a distinctive prediction for the Goldstone mode. When all moment components scatter neutrons comparably, this mode is easy to locate, because the transverse order-parameter fluctuations diverge as $1/\omega$ toward the magnetic Bragg peak~\cite{Halperin1969}. For in-plane order with $g_\perp\ll g_\parallel$, however, the Goldstone mode rotates the moments within the plane, and these diverging fluctuations are nearly invisible to neutrons. The visible component, $\sigma^{z}$, is conjugate to the in-plane angle, so its fluctuations vanish as $\omega$, and the mode should lose rather than gain intensity as it softens. Because this rotation is uniform, the mode should also appear at the chemical zone centers. Exactly this is observed toward $\Gamma=(\bar1,\bar1,0)$. Along both $[H,H,0]$ and $[K,\bar{K},0]$, the lower branch softens linearly, with velocities of $1.3(1)$ and $1.22(5)$~meV\,\AA, while its intensity fades (Fig.~\ref{fig:HK0}(j--l)). Below $|\mathbf q|\approx0.16$~\AA$^{-1}$, the vanishing weight and the elastic tail of the nuclear Bragg peak prevent us from following the mode, so a gap smaller than $\approx0.25$~meV cannot be excluded. The Goldstone mode thus establishes that the pseudospins order within the honeycomb plane, and it rules out static order along $c$ with a strongly reduced moment, whose $c$-axis fluctuations would be longitudinal and would not fade. With no other mode softening toward zero energy in the measured planes and no bands folded by an enlarged magnetic cell (Figs.~\ref{fig:HK0}(b--f) and \ref{fig:H0L}(f)), $\mathbf k=0$ is the simplest ordering wave vector consistent with the data, as the full spectrum supports in Sec.~\ref{sec:landscape}.

Together, the polarization analysis and the Goldstone mode suggest in-plane order with $\mathbf k=0$. A magnetic symmetry analysis~\cite{PerezMato2015} of the in-plane states (\SM) yields two ferromagnetic and two antiferromagnetic collinear candidates, in which the two inversion-related Ce ions of the primitive cell carry parallel or antiparallel pseudospins.
The cusp in the in-plane susceptibility at $T_{\mathrm N}$ (Fig.~\ref{fig:ThermodynamicProp}(b)) favors the antiferromagnetic candidates. Although a small hysteretic in-plane moment is observed, $\approx0.005\,\mu_{\mathrm B}$/Ce at $0.4$~K, it shows no anomaly at $T_{\mathrm N}$ and persists above it (\SM), so it is not associated with the transition. We therefore conclude that \CZn{} hosts collinear in-plane antiferromagnetic pseudospin order with $\mathbf{k}=0$. Because the two Ce ions carry antiparallel moments, the magnetic structure factor is proportional to $\sin(2\pi zL)$, so magnetic Bragg intensity can appear only at $L\neq0$. Rocking scans through such reflections show no additional intensity on cooling through $T_{\mathrm N}$ (Fig.~\ref{fig:ThermodynamicProp}(g)), as expected for an in-plane dipole of at most $g_{\perp}\mu_{\mathrm B}/2\approx0.028(7)\,\mu_{\mathrm B}$ per Ce, well below the $0.16\,\mu_{\mathrm B}$ bound from the mesh scans (\SM).

The in-plane antiferromagnetic pseudospin order carries more than a dipole. Within a Kramers doublet, magnetic multipoles of rank one, three, and five all project onto the same Pauli matrices~\cite{Kuramoto2009,Huang2014}. For the ground doublet $\ket{a_\pm}$, the in-plane dipole is strongly suppressed while the rank-3 and rank-5 components remain sizable (Appendix~\ref{app:doublet}). Unlike in dipole--octupole doublets~\cite{Huang2014}, this suppression arises from the single-ion wave function rather than from symmetry, and because these multipoles share the $C_{3v}$ transformation properties of $(\sigma^{x},\sigma^{y})$, they describe the same order parameter rather than distinct ones.

\section{Energy Landscape of the Excitations and a Minimal $XXZ$ Spin Hamiltonian}
\label{sec:landscape}

Beyond identifying the ordered state, the spectrum constrains the interactions that stabilize the order. The crystal contains two structural twins related by $L\to-L$, as is common for rhombohedral lattices (Sec.~\ref{sec:methods}). The $(H,K,0)$ plane, together with any other $L=0$ data such as the polarized cuts (Fig.~\ref{fig:HK0}(h,i)), is therefore free of twin effects, whereas the $(K,\bar K,L)$-plane spectrum is a weighted sum of the two twins, with populations of $\approx71{:}29$ (Table~\ref{tab:twin} of the \SM).

The excitations disperse in all three directions, indicating that both in-plane and interlayer couplings are significant. The constant-energy maps in the twin-free $(H,K,0)$ plane repeat under in-plane Bragg vectors such as $(1,1,0)$ but not under $(1,0,0)$ (Fig.~\ref{fig:HK0}(b--e)), thus following the rhombohedral lattice rather than that of a single Ce honeycomb layer. Moreover, in the $(K,\bar K,L)$ plane, the spectral weight forms stripes along $L$ whose structure depends strongly on $K$ and changes from one energy window to the next (Fig.~\ref{fig:H0L}(b--e)), and the spectrum along the path in Fig.~\ref{fig:H0L}(a) shows the dispersion along $L$ directly (Fig.~\ref{fig:H0L}(f)). The intensity fades as $\mathbf{Q}$ approaches the $(0,0,L)$ axis, which reflects the polarization factor rather than an absence of excitations, because $c$-axis fluctuations become invisible as $\mathbf{Q}$ turns toward $c$.

Beyond its dimensionality, the dispersion has several distinct energy minima. In the $(H,K,0)$ plane (zones in Fig.~\ref{fig:HK0}(a)), the band has a local minimum of $\approx0.26$~meV at $F$ and stays nearly flat up to about halfway along the $F$--$X$ line (Fig.~\ref{fig:HK0}(f,m)). This low-energy line extends along $c^{*}$ into a sheet. As shown in Fig.~\ref{fig:H0L}(a,f), the band also stays nearly flat over the first part of the path from $F=(\tfrac32,\bar{\tfrac32},0)$ toward the zone-boundary point $\mathrm{L}=(\tfrac32,\bar{\tfrac32},\tfrac32)$ in the $(K,\bar K,L)$ plane. Staying in this plane and away from this sheet, the energy drops further, to $\approx0.18$~meV, at a low-symmetry point close to the zone boundary, $\mathbf{q}^{*}\approx(\tfrac23,\bar{\tfrac23},L_0)$ with $L_0\approx0.67$, and at the related position $(\tfrac43,\bar{\tfrac43},0.33)$ (stars in Fig.~\ref{fig:H0L}), as most clearly demonstrated by the 1D energy and momentum cuts through these points (Fig.~\ref{fig:H0L}(g--i)). Consistent with the twin populations, this minimum appears both at $\mathbf q^{*}$ and, more weakly, at its mirror image at $-L_0$, with intensity ratios of $\approx2.1(4)$--$2.6(3)$ (Fig.~\ref{fig:H0L}(h)), consistent with the $2.3$--$2.4$ expected for the twin fraction $p=0.71(2)$ determined in the \SM. Because the twins are related by $L\rightarrow-L$, energy cuts at $\pm L$ sample the same modes with exchanged twin weights, so that the soft mode near $0.2$~meV dominates at $+L$, whereas a higher band at $0.3$--$0.4$~meV, from the majority twin, dominates at $-L$ (Fig.~\ref{fig:H0L}(i)). These minima at low-symmetry momenta, together with the flat region about $F$, are not expected from nearest-neighbor exchange alone and instead point to competing couplings of longer range, characteristic of RKKY interactions in a metal~\cite{Batista2016, Hayami2021}. As we will show in Sec.~\ref{sec:lifshitz}, they are not isolated points but parts of a connected low-energy manifold in reciprocal space, whose geometry follows from the exchange model.

The spectrum also contains a second, weaker branch $0.15$--$0.25$~meV above the main one, most clearly resolved in the twin-free $(H,K,0)$ plane near the $X$ point (Fig.~\ref{fig:HK0}(f,m)). Since the $\mathbf{k}=0$ order excludes bands folded by an enlarged magnetic cell, this branch must be the second mode of the two Ce ions in the primitive cell, located at $(0,0,\pm z)$ with $z=0.336$ (\SM; see also Ref.~\cite{Siegrist1987}). A $\mathbf{k}=0$ state with two ions per cell has two modes, an acoustic (Goldstone) mode and an optical mode, in which the $c$-axis components of the two ions fluctuate at the zone center in phase and out of phase, respectively.

At a zone center, the two Ce ions scatter with a relative phase $\mathbf{Q}\cdot\Delta\mathbf{r}=4\pi zL$, so neutrons see the acoustic and optical modes with weights $\cos^{2}(2\pi zL)$ and $\sin^{2}(2\pi zL)$, respectively. In the $(H,K,0)$ plane ($L=0$), the optical mode is therefore invisible at the zone center, which explains why only the fading Goldstone branch is seen toward $(1,1,0)$ (Fig.~\ref{fig:HK0}(f)). Zone centers at finite $L$ instead reveal the optical mode. At $(1,\bar{1},\bar{1})$, which is $\Gamma$ for the majority twin and $X$ for the minority twin (Fig.~\ref{fig:H0L}(a) and Table~\ref{tab:path} of the \SM), four modes can contribute, two from each twin. Apart from the elastic tail, no intensity is observed there below $\sim0.4$~meV (Fig.~\ref{fig:H0L}(f,j)). Since the optical mode carries $\approx75\%$ of the zone-center weight at $(1,\bar{1},\bar{1})$, it would be clearly visible if it lay below this energy. It must therefore lie within the band observed at $\approx0.5$--$0.6$~meV (Fig.~\ref{fig:H0L}(f,j)), which here also contains the minority-twin $X$-point band maximum. This maximum ($\approx0.53$~meV) is resolved unambiguously in the twin-free $(H,K,0)$ plane (Fig.~\ref{fig:HK0}(m)). The acoustic and optical modes at $\Gamma$ are thus split by $\approx0.5$--$0.6$~meV, comparable to the entire bandwidth. Since the two Ce sublattices order antiparallel, isotropic exchange would leave both modes gapless at $\Gamma$. A splitting this large therefore points to strong exchange anisotropy, as expected for spin--orbit-coupled $f$ moments~\cite{Pi2014}.

\begin{figure*}[t]
    \centering
    \includegraphics[width=\textwidth]{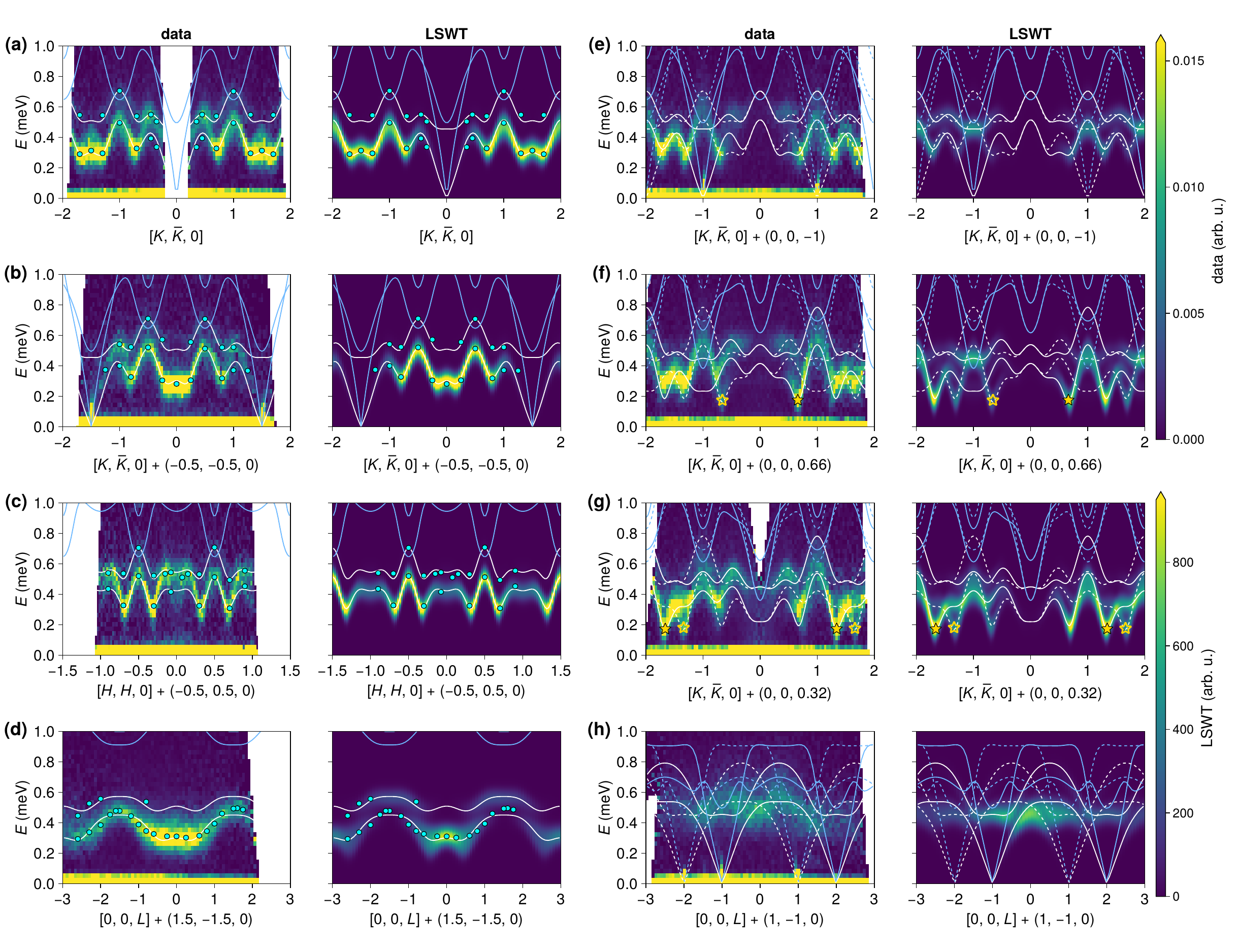}
    \caption{\textbf{Dispersion-constrained modeling of the collective excitations of \CZn{} at $T=0.3$~K.} Columns 1 and 3 show measured spectra, and columns 2 and 4 the corresponding LSWT calculations for model A (Table~\ref{tab:exchange}). (a)--(d)~Cuts whose dispersion (cyan points) enters the fit. (e)--(h)~Cuts not used in the fit, calculated as a test of the model. White lines show the LSWT dispersion, and blue lines add the first-order $1/S$ shift (Eq.~(\ref{eq:magnon_shift}), Sec.~\ref{sec:lifshitz}) at the same exchange parameters. Dashed lines denote the minority twin. Filled (open) stars mark $\mathbf q^{*}$ in the majority (minority) twin. Calculated intensities are weighted over the two twins ($71{:}29$) and broadened in energy by a Gaussian of $0.09$~meV full width at half maximum.}
    \label{fig:INS_Modeling}
\end{figure*}

\begin{table*}[t]
\caption{Exchange parameters and spectral features of the seven-parameter XXZ model (Eq.~(\ref{eq:XXZ})). Model A is fitted to the measured dispersion; model A$'$ is obtained from A by a reduced fit to selected spectral features described in Secs.~\ref{sec:lifshitz} and~\ref{sec:methods}. Sublattices A and B are the two Ce at $(0,0,\pm 0.336)$ that order antiparallel. Alignment $+$ ($-$) marks bonds that are antiparallel (parallel) in the ground state; with $J_n>0$ antiferromagnetic, a bond is frustrated when the sign of $J_n$ differs from its alignment. $z_n$ is the number of neighbors per site. All bonds are isotropic except $J_{p1}$, whose $c$-axis coupling is $\Delta_{p1}J_{p1}$. Energies refer to the lowest LSWT mode of the majority twin, except the optical mode at $\Gamma$. $J_n$ is given in meV.}
\label{tab:exchange}
\centering
\setlength{\tabcolsep}{4pt}
\begin{tabular}{lcccccccl}
\hline\hline
Bond & $d$ (\AA) & Geometry & $z_n$ & Pair & Align. & Model A & Model A$'$ & Main spectral imprint \\
\hline
$J_{p1}$ & 4.356 & $\parallel c$       & 1 & A--B & $+$ & $-0.3665$ & $-0.3459$ & interlayer scale; $L$ bandwidth \\
$J_{1}$  & 5.249 & in-plane$^{a}$      & 3 & A--B & $+$ & $0.6591$ & $0.7265$& frustration (with $J_2$) \\
$J_{c1}$ & 6.914 & diagonal       & 3 & A--B & $+$ & $0.0189$ & $0.0378$& ring warping; $E(\mathbf q^{*})$ \\
$J_{c2}$ & 6.867 & diagonal       & 6 & A--A & $-$ & $-0.0906$ & $-0.0819$ & in-plane stiffness; $E(\mathbf q^{*})$ \\
$J_{p2}$ & 8.929 & $\parallel c$       & 1 & A--B & $+$ & $0.0472$ & $0.0215$& ring warping; $E(F)$\\
$J_{2}$  & 9.091 & in-plane            & 6 & A--A & $-$ & $0.1309$ & $0.1439$& ring radius (with $J_1$) \\
$\Delta_{p1}J_{p1}$ & & & & & & $-0.6086$ & $-0.6065$& optical gap at $\Gamma$ \\
\hline
Derived quantity or feature & & & & & & Model A & Model A$'$ & Measured \\
\hline
\multicolumn{6}{l}{$J_2/J_1$} & 0.199 & 0.198& \\
\multicolumn{6}{l}{In-plane stiffness, rel.\ to $J_1$ alone$^{b}$} & 0.112& 0.089& \\
\multicolumn{6}{l}{$r^{*}$, classical ring ($a^{*}$)} & 0.33& 0.32& \\
\multicolumn{6}{l}{$r$ of lowest-energy point ($a^{*}$)} & 0.334 & 0.340& 0.337(3)$^{c}$\\
\multicolumn{6}{l}{$E(X)$; $E(F)$ (meV)} & 0.52; 0.30 & 0.51; 0.28& 0.53; 0.26--0.28 \\
\multicolumn{6}{l}{Optical mode at $\Gamma$ (meV)} & 0.46 & 0.51& 0.5--0.6 \\
\multicolumn{6}{l}{Goldstone velocity (meV\,\AA)} & 1.11 & 1.11& 1.2--1.3 \\
\multicolumn{6}{l}{$E$ at measured $\mathbf q^{*}$ (meV)} & 0.17 & 0.21& 0.18 \\
\multicolumn{6}{l}{Lowest energy near $\mathbf q^{*}$ (meV)} & 0.14 & 0.21& --- \\
\multicolumn{6}{l}{$L_0$ at $K=\tfrac23$ / $\tfrac43$} & 0.52 / 0.48 & 0.67 / 0.33& 0.67 / 0.33 \\
\multicolumn{6}{l}{Diffuse weight at $F$$^{d}$} & 0.47 & 0.88 & 1.0 \\
\multicolumn{6}{l}{rms, fitted / held out (meV)} & 0.080 / 0.062& 0.097 / 0.084& \\
\multicolumn{6}{l}{Relative $1/S$ shift at $F$, $\delta E(F)/E^{\mathrm{LSWT}}(F)$} & $+5.28$& $+6.81$& \\
\hline\hline
\end{tabular}
\\[2pt]
\raggedright\footnotesize $^{a}$Honeycomb bond, buckled out of the plane by 0.07~\AA.
$^{b}$Curvature $\kappa_{ab}$ of the lowest classical eigenvalue at $\mathbf k=0$, divided by its value $\tfrac34a_0^2J_1$ from $J_1$ alone; a single layer with the same $J_2/J_1$ gives $-0.19$ for both A and A$'$ models (Appendix~\ref{app:ring}).
$^{c}$In-plane distance of the lowest-energy points $\mathbf q^{*}$ from the $(1,\bar1,L)$ column. The measured value is the ratio of the radii obtained by applying the same fit to the data and to LSWT A$'$ for this column, $0.99\pm0.01$ (Fig.~\ref{fig:ring}(g) and the \SM), multiplied by the LSWT A$'$ value; the ratio cancels the outward bias of the fit caused by the asymmetric dispersion.
$^{d}$Cut along $L$ through $F$ in the tilted plane at a nominal $\Tbase$~K, relative to the maximum of the cut; calculation in the self-consistent Gaussian approximation just above its ordering temperature, at $1.006\,T_{\mathrm N}$.
\end{table*}

The INS data, the susceptibility, and the CEF analysis thus fix the ordered state, a collinear in-plane antiferromagnet with $\mathbf{k}=0$, and the $\mathsf g$ tensor, with $g_{\parallel}\approx4.18(3)$ and $g_{\perp}\approx0.055(14)$. They also require strongly anisotropic exchange extending beyond nearest neighbors. Guided by these constraints, we describe the ground doublets of the two Ce ions per primitive cell by pseudospins $\mathbf{S}_i=\boldsymbol{\sigma}_i/2$ coupled by the simplest anisotropic Hamiltonian, the XXZ model,
\begin{equation}
\mathcal H_{\mathrm{XXZ}}=\sum_{n}J_n\sum_{\langle ij\rangle_n}
\left(S_i^{x}S_j^{x}+S_i^{y}S_j^{y}+\Delta_n S_i^{z}S_j^{z}\right),
\label{eq:XXZ}
\end{equation}
where $\langle ij\rangle_n$ runs over the bonds of the $n$th-neighbor shell, and $\Delta_n$ is the ratio of the $c$-axis to the in-plane coupling, with $\Delta_n=1$ recovering isotropic exchange. The XXZ form deliberately keeps U(1) symmetry about the $c$ axis and omits the symmetry-allowed bond-dependent anisotropies that would select the in-plane ordering direction. The $\mathsf g$ tensor enters only through the dynamical spin structure factor,
\begin{equation}
\mathcal S(\mathbf Q,\omega)\propto|f(Q)|^{2}\sum_{\alpha\beta}
\left(\delta_{\alpha\beta}-\hat Q_\alpha\hat Q_\beta\right)
g_{\alpha\alpha}\,g_{\beta\beta}\,S^{\alpha\beta}(\mathbf Q,\omega),
\label{eq:SQw}
\end{equation}
where $f(Q)$ is the Ce$^{3+}$ magnetic form factor and $S^{\alpha\beta}(\mathbf Q,\omega)$ is the dynamical pseudospin correlation function.

We restrict the model to seven parameters, namely isotropic exchanges on the six shortest bond shells and a single anisotropy $\Delta_{p1}$ on the vertical nearest-neighbor bond $J_{p1}$ (Table~\ref{tab:exchange}; Fig.~\ref{fig:ThermodynamicProp}(a)). We calculate spin-wave spectra and intensities in linear spin-wave theory (LSWT) with Sunny~\cite{Sunny2025} and optimize the exchange parameters by minimizing $\chi^{2}$ between the measured and calculated dispersion with the Nelder--Mead simplex algorithm~\cite{Nelder1965}, starting from multiple initial parameter sets. Only the dispersion points marked in Fig.~\ref{fig:INS_Modeling}(a--d) enter the fit, while the remaining momentum regions (Fig.~\ref{fig:INS_Modeling}(e--h)) and the calculated intensities (all panels) serve as independent checks.

Within this family we find several parameter sets that reproduce the fitted dispersion at harmonic order (Fig.~\ref{fig:INS_Modeling}; Table~\ref{tab:exchange}; further sets in Table~\ref{tab:SM_models} and Fig.~\ref{fig:more_model} of the \SM). These models also pass the more stringent test of predicting features that were deliberately withheld from the fit (Fig.~\ref{fig:INS_Modeling}(e--h); right column of Fig.~\ref{fig:more_model} of the \SM). Model A, for example, places the lowest mode at the measured $\mathbf{q}^{*}$ at $0.17$~meV, close to the measured $0.18$~meV (Fig.~\ref{fig:INS_Modeling}(f,g)), and gives a Goldstone velocity of $1.1$~meV\,\AA, slightly below the measured $1.22(5)$ and $1.3(1)$~meV\,\AA\ along $[K,\bar{K},0]$ and $[H,H,0]$ (Fig.~\ref{fig:HK0}(l); $\Gamma$ point in Fig.~\ref{fig:INS_Modeling}(b)). All other sets except model 2 also place this mode within $0.05$~meV of the measured energy (Tables~\ref{tab:exchange} and \ref{tab:SM_models}).

\begin{figure*}[t]
    \centering
    \includegraphics[width=\textwidth]{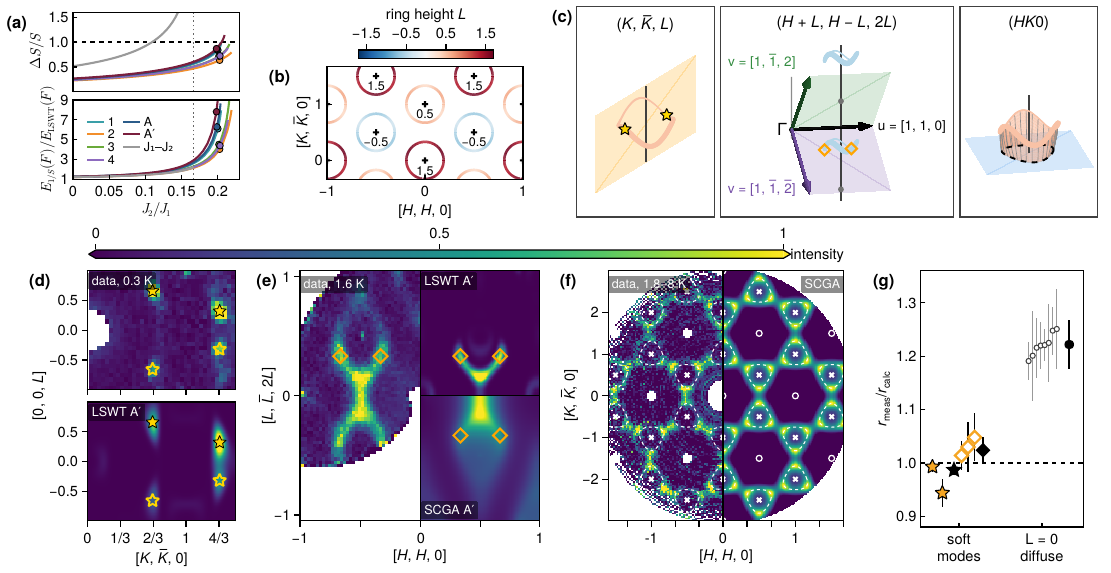}
    \caption{\textbf{Breakdown of the $1/S$ expansion at $F$ and signatures of the soft ring in the $c$-axis exchange spectrum.}
    (a)~Leading $1/S$ corrections versus $J_2/J_1$, varying only $J_2$, for each model and for the isolated $J_1$--$J_2$ honeycomb layer (gray). The upper panel shows the reduction of the ordered moment, $\Delta S/S$, and the lower panel the ratio of the corrected to the harmonic energy of the soft mode at $F$. Circles mark the fitted $J_2/J_1$.
    (b)~Rings of soft $S^{zz}$ fluctuations ($r^{*}\simeq0.32$--$0.33\,a^{*}$) around the Bragg columns (crosses), projected onto $(H,K,0)$ and colored by height $L$.
    (c)~The ring in the three geometries, with its crossings with the $(K,\bar K,L)$ plane (stars), the crossings of the rings around $(1,0,L)$ with the $(H+L,H-L,2L)$ plane of the minority twin (diamonds; majority- and minority-twin planes in green and purple), and the soft surface that meets $L=0$ in a valley (dashed).
    (d)~$(K,\bar K,L)$ plane at $0.10$--$0.20$~meV. Filled (open) stars mark majority (minority) twin crossings.
    (e)~Tilted plane at $0.10$--$0.20$~meV, with data at a nominal $\Tbase$~K, in the ordered state but close to $T_{\mathrm N}$ (Methods), and SCGA just above its ordering temperature ($1.006\,T_{\mathrm N}$). Diamonds as in (c).
    (f)~Elastic diffuse scattering in $(H,K,0)$, $1.8$~K minus $8$~K, and the same difference in SCGA, between $T/T_{\mathrm N}=1.13$ and $5.0$, averaged over $L$ with $\sigma_L=0.22$~r.l.u. Crosses mark the $(1,\bar1,0)$-type columns with the calculated valley (dashed); open circles mark the $(1,1,0)$-type zone centers, where no valley is expected.
    (g)~Measured over calculated radius for the soft-mode minima in (d) (stars) and (e) (diamonds), relative to the same fit to LSWT, and for the radial peak in (f) relative to SCGA (circles, one per zone) (Appendix~\ref{app:ring} and \SM). Black symbols are means; gray bars include the systematic uncertainty. The maps in (d)--(f) come from three separate experiments and are each scaled to their own range.
    The calculated scattering maps in panels (d)--(f) use model A$^{\prime}$ and include both twins with weights of 71:29.}
    \label{fig:ring}
\end{figure*}

The individual exchanges differ from set to set, a natural limitation of a multi-parameter inverse problem, compounded by the limited accuracy of the harmonic approximation in the presence of strong quantum fluctuations, as discussed below. Nevertheless, two features common to all models (Tables~\ref{tab:exchange} and~\ref{tab:SM_models}) stand out. First, the vertical bond $J_{p1}$ is ferromagnetic, opposing the antiparallel alignment of its two ions, and its anisotropy is large, as required by the acoustic--optical splitting at $\Gamma$. Second, the in-plane second-neighbor exchange is sizable and antiferromagnetic, and therefore frustrated by the order, which aligns second neighbors parallel. All models give $J_2/J_1=0.198$--$0.203$, and in linear spin-wave theory their zero-point fluctuations reduce the ordered moment strongly, $\Delta S/S=0.64$--$0.87$ (Fig.~\ref{fig:ring}(a), top), compared with $0.52$ for a spin-$\tfrac12$ honeycomb layer with nearest-neighbor exchange only. A reduction of this size would also lower any ordered moment several-fold, so neither the diffraction bound on a $c$-axis moment nor the magnetization data alone are conclusive about the moment direction or a ferromagnetic component. The in-plane orientation of the order rests instead on the transverse character of the $c$-axis excitations and on the fading Goldstone mode, which exclude even a strongly reduced $c$-axis moment. Its antiferromagnetic character rests on the cusp in the in-plane susceptibility (Sec.~\ref{sec:order}). As we show next, the frustration implied by $J_2/J_1\approx0.2$, enhanced in the $c$-axis channel by the anisotropy on $J_{p1}$, has consequences that reach beyond harmonic order.

\section{Breakdown of the $1/S$ expansion and frustration near a Lifshitz point}
\label{sec:lifshitz}

The strong zero-point reduction found in Sec.~\ref{sec:landscape} raises the question of how far the harmonic description can be trusted. A direct test is whether the spin-wave expansion is controlled for the magnon energies themselves. To this end, we keep the fitted exchange parameters fixed and calculate the leading $1/S$ shift of each magnon energy. For the collinear zero-field state of Eq.~(\ref{eq:XXZ}), the cubic terms vanish, so the shift follows from first-order perturbation theory in the quartic interaction $\mathcal H_4$~\cite{Dyson1956a,Beliaev1958a,Beliaev1958b,Oguchi1960,Chernyshev2009},
\begin{equation}
 \delta E_{\nu\mathbf q}
 = \langle 1_{\nu\mathbf q}|\mathcal H_4|1_{\nu\mathbf q}\rangle
 - \langle 0|\mathcal H_4|0\rangle ,
 \label{eq:magnon_shift}
\end{equation}
where $|0\rangle$ is the harmonic ground state and $|1_{\nu\mathbf q}\rangle$ is the one-magnon state of branch $\nu$. Using our implementation of this correction in Sunny~\cite{Sunny2025}, we evaluated Eq.~(\ref{eq:magnon_shift}) for each fitted model. For model A, the corrected dispersion (blue lines in Fig.~\ref{fig:INS_Modeling}) departs strongly from both the harmonic one and the data, with the largest relative shifts for the soft modes. At $F$, the correction is about five times the harmonic energy, $\delta E(F)/E^{\mathrm{LSWT}}(F)=+5.28$, suggesting that the $1/S$ expansion is uncontrolled there. The other parameter sets behave alike (Fig.~\ref{fig:ring}(a), bottom), even though the in-plane $\mathbf{k}=0$ state remains a stable classical ground state for all of them.

All fits point to the same origin for the strong fluctuations. Their common ratio $J_2/J_1\simeq0.20$ lies just beyond the Lifshitz point $J_2/J_1=1/6$ of the isolated isotropic honeycomb layer, where the classical minimum moves from the zone center onto a continuous ring of spiral wave vectors~\cite{Rastelli1979,Mulder2010,Okumura2010}. As this point is approached from below, the in-plane stiffness vanishes, and in spin-wave theory the moment reduction diverges, while the relative $1/S$ shift of the soft mode at $F$ grows but remains finite (gray curves in Fig.~\ref{fig:ring}(a))~\cite{Mulder2010,Cabra2011}. In the spin-$\tfrac12$ layer, quantum fluctuations extend N\'eel order beyond this point, but only up to $J_2/J_1\approx0.20$--$0.22$~\cite{Albuquerque2011,Ganesh2013,Zhu2013,Gong2013,Bishop2013}, essentially the ratio found here. In \CZn{}, the unfrustrated diagonal interlayer bonds $J_{c1}$ and $J_{c2}$ restore a small in-plane stiffness (Table~\ref{tab:exchange}; Appendix~\ref{app:ring}), which moves the classical instability to larger $J_2/J_1$, where both quantities rise steeply (colored curves in Fig.~\ref{fig:ring}(a)), and stabilizes the in-plane $\mathbf{k}=0$ order.

The exchange anisotropy adds a second, $c$-axis channel of frustration. The vertical bond $J_{p1}$ is ferromagnetic but connects antiparallel pseudospins, and its easy-axis anisotropy ($\Delta_{p1}\approx1.7$--$2.0$) penalizes antiparallel $c$-axis components more strongly than in-plane ones. As a result, the lowest eigenvalue $\lambda_\parallel(\mathbf q)$ of the exchange matrix for $S^{z}$ lies only $0.02$--$0.05$~meV above the in-plane minimum $\lambda_\perp(\mathbf 0)$ for models A and A$'$ along a ring of radius $r^{*}\simeq0.32$--$0.33\,a^{*}$ around each $(1,\bar1,L)$-type column (Fig.~\ref{fig:ring}(b); Appendix~\ref{app:ring}). This extended, nearly degenerate region of momentum space adds to the quantum fluctuations that reduce the ordered moment and renormalize the magnon energies. Because every fit shares this ring, the breakdown of the $1/S$ expansion is unlikely to reflect a deficient parameterization and instead points to the proximity of a frustration-driven instability. The ring also predicts where the soft modes should lie, which we test in three scattering geometries that cut it differently, all beyond the cuts used to fit model A (Fig.~\ref{fig:ring}(c)).

The $(K,\bar K,L)$ plane contains the $(1,\bar1,L)$ column and crosses its ring on opposite sides, near $K=\tfrac23$ and $\tfrac43$ (stars in Fig.~\ref{fig:ring}(c,d)), at the two low-energy minima $\mathbf q^{*}$ identified in Sec.~\ref{sec:landscape}. As a spectral imprint of the ring, their heights $L_0$ are particularly sensitive to the exchange. Because the ABC stacking leaves each column with a threefold rather than sixfold axis, the ring can warp about its center height $L_{\mathrm c}=\tfrac12$, halfway between the Bragg points at $L=-1$ and $2$, as $L(\varphi)=\tfrac12+\delta\cos3\varphi$, where $\varphi$ is the azimuth about the column measured from $[\bar1,1,0]$ (Appendix~\ref{app:ring}). The crossings at $K=\tfrac23$ ($\varphi=0$) and $\tfrac43$ ($\varphi=\pi$) therefore lie at $L=\tfrac12\pm\delta$, and the measured $L_0=0.67$ and $0.33$ display this alternation with $\delta\simeq0.17$.

Among the fitted exchanges, the warping is controlled mainly by $J_{c1}$ and $J_{p2}$ (Fig.~\ref{fig:ThermodynamicProp}(a)), which act in opposite directions (Appendix~\ref{app:ring}). In model A they nearly cancel, leaving the ring almost flat, with crossings at $L=0.52$ and $0.48$ ($\delta=0.023$). Model A$'$ is obtained by refining A so that the minima fall at the measured $L_0$, while the energies at $F$, $X$, and $\Gamma$ and the Goldstone velocity stay close to their measured values (Table~\ref{tab:exchange}; Sec.~\ref{sec:methods}). It differs from A mainly in these two couplings, with $J_{c1}$ doubled and $J_{p2}$ halved, and places the magnon minima at the measured heights, with a ring warping $\delta=0.153$ and nearly the same ring radius and $J_2/J_1$. Model A$'$ also demonstrates zero-point reduction of the ordered moment and a $1/S$ shift as large as for the other fits (Fig.~\ref{fig:ring}(a)), so the strong fluctuations do not depend on a particular parameterization.

A more selective test is posed by the tilted plane $(H+L,\,H-L,\,2L)$, which misses all rings of the majority twin but cuts those of the minority twin at points well separated from the soft modes at $F$ (diamonds in Fig.~\ref{fig:ring}(c,e); Appendix~\ref{app:ring}). At the nominal $\Tbase$~K of that measurement, where the spectra show that the sample is ordered but close to $T_{\mathrm N}$ (Methods), neither linear spin-wave theory nor the self-consistent Gaussian approximation (SCGA)~\cite{Isakov2004} is expected to capture the full spectrum. Nonetheless, both place the enhanced weight at the ring crossings, where the soft modes are observed (Fig.~\ref{fig:ring}(e); Sec.~\ref{sec:SM_ring_tilt} of the \SM). Since one treats the fluctuations as magnons of the ordered state and the other as classical paramagnetic correlations, their agreement indicates that the location of the enhanced scattering is determined by the frustrated exchange landscape rather than a particular approximation.

The $(H,K,0)$ plane provides a third check. It cuts no ring but meets the soft surface that connects rings at neighboring heights, which at $L=0$ forms a threefold valley around the $(1,\bar1,0)$-type columns and none around the $(1,1,0)$-type columns (Fig.~\ref{fig:ring}(c); Appendix~\ref{app:ring}). The elastic diffuse scattering at $1.8$~K, above $T_{\mathrm N}$, follows this valley and obeys the same selection rule (Fig.~\ref{fig:ring}(f)).

Each geometry also yields a radius that tests the ring quantitatively. We apply the same extraction to the data and to the calculation and show the ratio $r_{\rm meas}/r_{\rm calc}$ in Fig.~\ref{fig:ring}(g) (Appendix~\ref{app:ring}; Sec.~\ref{sec:SM_ring} of the \SM). In the two inelastic planes, the soft-mode minima lie on the ring, and their distance from the column gives $0.98\pm0.01$ in the $(K,\bar K,L)$ plane and $1.02\pm0.03$ in the tilted plane. The first is a consistency check, since model A$'$ was refined to these minima, whereas the second is an independent test. In $(H,K,0)$, the radial peak of the diffuse scattering, which follows the valley rather than directly the ring, lies at $1.22\pm0.02\,(\mathrm{stat})\pm0.04\,(\mathrm{sys})$ times the SCGA value. This larger deviation may reflect the approximate treatment of paramagnetic correlations in the SCGA, or the fact that the valley lies away from the ring. Overall, the ring signatures predicted by the exchange models appear in all three scattering geometries, both in the ordered state and above $T_{\mathrm N}$.

\section{Discussion and Conclusions}

In \CZn{}, exchange anisotropy stabilizes collinear in-plane antiferromagnetic pseudospin order with $\mathbf{k}=0$. The small $g_{\perp}$ limits its static in-plane dipole to at most approximately $0.03\,\mu_{\mathrm B}$ within the ground doublet, yet the same ordered pseudospin carries higher magnetic multipoles. The large $c$-axis matrix element instead makes the transverse collective fluctuations readily visible, so the excitation spectrum reveals an order that diffraction cannot resolve. Because this suppression requires only a strongly anisotropic $g$ tensor rather than a special doublet symmetry, it should extend to other Ising-like Kramers ions, including metals in which RKKY interactions are long-ranged and frustrated. Combining the CEF ground state, polarization analysis, and the dynamical spin structure factor $\mathcal S(\mathbf Q,\omega)$ thus offers a general route to ordered states with suppressed dipolar signatures, including multipolar order.

Within the seven-parameter XXZ family, several models stabilize the observed in-plane order and reproduce the measured dispersion at harmonic order, but the individual exchanges are not uniquely determined. The usual way to pin them down, field-polarized spectra in which magnon interactions are suppressed~\cite{Coldea2002,Sala2023}, is not available here. A $c$-axis field cants the pseudospins and generates cubic vertices that allow spontaneous two-magnon decay~\cite{Zhitomirsky2013}, and because $g_{\perp}\ll g_{\parallel}$, the fully polarized regime is either out of reach for in-plane fields or leaves only neutron-invisible in-plane fluctuations for fields along $c$. The leading $1/S$ correction, by contrast, provides an alternative test, which all models fail in the same informative way. For every fitted model, the leading $1/S$ correction to the soft-mode energy at $F$ exceeds the harmonic energy itself,
indicating that the harmonic description of this mode lacks perturbative control.

Linear spin-wave theory is widely used to extract exchange parameters from neutron spectra because it is fast enough to explore many candidate Hamiltonians. The leading $1/S$ correction has traditionally required a calculation tailored to the magnetic structure. Because it depends on fluctuations throughout the Brillouin zone, it must also be recalculated whenever the exchanges change, even when the dispersion is measured along only a few cuts. A fast, general-purpose solver, as implemented here in Sunny~\cite{Sunny2025}, makes it practical to test every candidate Hamiltonian identified by an LSWT fit. We propose holding the fitted exchanges fixed and comparing the leading $1/S$ shift of each measured mode with its harmonic energy. If the shifts are small across the fitted dispersion, the exchanges can be refined against the corrected energies. A shift comparable to the harmonic energy, as found here, identifies a mode for which the harmonic fit lacks perturbative control. Where the shift is large, the expansion about the fitted state must give way to a treatment of the interacting magnons beyond leading order.

Comparing these shifts across candidate Hamiltonians can reveal which modes are especially sensitive to quantum fluctuations even when the individual exchanges remain uncertain, and identify the competing correlations that make them soft. In \CZn{}, all fits associate the large correction at $F$ with the same feature, the ring of nearly degenerate $c$-axis modes, whose signatures appear in all three scattering geometries. The azimuthal modulation of the ring height around each column offers a particularly sensitive test of the models, and it is the feature that separates models A and A$'$, which differ mainly in $J_{c1}$ and $J_{p2}$. Since the measured minima sample this modulation at only two opposite azimuths, mapping it in full would test the predicted threefold warping. More generally, identifying the competing correlations responsible for soft modes can guide the search for strongly fluctuating magnets and indicate which wave vectors and spin polarizations to probe. In \CZn{} itself, the balance of RKKY couplings is set by the Fermi surface, so that chemical substitution or pressure could tune its proximity to the Lifshitz point. Further softening of the ring would favor an incommensurate modulation of the $c$-axis components with wave vectors on the ring, either collinear or combined with the in-plane order into a conical state, and could lead to ring-like correlations analogous to those of a spiral spin liquid. Any static order of these components would couple to neutrons through the large $c$-axis dipolar matrix element and should therefore be more readily detectable by magnetic diffraction.

The spectrum of \CZn{} shows that its hidden order lies close to a frustration-driven instability, with the honeycomb layers beyond their classical Lifshitz point. In the ordered state, the soft modes occur near the predicted ring crossings. Above $T_{\mathrm N}$, the diffuse scattering follows the associated valley. Whereas such ring correlations have so far been mapped in single crystals only in insulators with large spins~\cite{Gao2017,Gao2022}, \CZn{} brings spin-$\tfrac12$ honeycomb Lifshitz physics into a three-dimensional metal, where the excitations that reveal a hidden order also provide a diagnostic of the strong quantum fluctuations associated with its proximity to a frustration-driven instability.

\section{Methods}
\label{sec:methods}

\textit{Crystal growth.}---Single crystals of \CZn{} and of the nonmagnetic analog $\mathrm{La_2Zn_{17}}$ were grown from Zn self-flux. The reacted elements were heated to $1070\,^{\circ}\mathrm{C}$, held for 1 hour, cooled at $1.5$ or $3\,^{\circ}\mathrm{C}/\mathrm{h}$ to $850\,^{\circ}\mathrm{C}$, and quenched in water. Powder x-ray diffraction confirmed the rhombohedral $\mathrm{Th_2Zn_{17}}$ structure ($R\bar{3}m$)~\cite{Iandelli1967}. The crystals contain two structural twins, related by a twofold rotation about $c$, equivalent to $L\rightarrow-L$ in reciprocal space up to inversion, with a majority-twin fraction $p=0.71(2)$, determined from mirror-related features of the excitation spectrum and consistent with the lower bound $p\ge0.60$ from twin-specific nuclear reflections (\SM). The samples used for each measurement are listed in Table~\ref{tab:samples} of the \SM.

\textit{Thermodynamic measurements.}---Susceptibility and heat capacity were measured in a Quantum Design PPMS DynaCool. The susceptibility was measured with the vibrating-sample magnetometer ($H=0.1$~T parallel and perpendicular to $c$), using the He-3 insert below $2$~K, and the diamagnetic and conduction-electron background was removed with $\mathrm{La_2Zn_{17}}$. The zero-field heat capacity was measured by the relaxation method, with the standard heat-capacity option above $2$~K and the dilution-refrigerator insert below $3.1$~K, with overlapping temperature ranges. The magnetic contribution was obtained by subtracting the nonmagnetic (conduction-electron and lattice) contribution measured on $\mathrm{La_2Zn_{17}}$ (\SM). The field dependence of $T_{\mathrm N}$ was tracked on two crystals with the dilution-refrigerator insert in fields of $3$, $5$, and $9$~T parallel and perpendicular to $c$, using the long-pulse method with dual-slope analysis. Magnetization was measured up to $7$~T between $0.4$ and $5$~K in a Quantum Design MPMS3 SQUID magnetometer, with the He-3 insert up to $1.8$~K and without it from $1.8$~K.

\textit{Neutron diffraction.}---Single-crystal diffraction was measured on DEMAND (HB-3A) at the High Flux Isotope Reactor~\cite{Cao2019} in two-axis mode, with $\lambda=1.546$~\AA{} from a Si(220) monochromator and a $^{3}$He insert in an orange cryostat, at $0.3$ and $3$~K. Mesh scans covered the $(H,K,0)$-type planes at $L=0$, $0.5$, and $1$; rocking scans were measured through nuclear reflections at low and high $\lvert\mathbf Q\rvert$, including the $(\bar2,0,\bar2)$, $(\bar2,\bar1,\bar1)$, and $(0,\bar2,\bar1)$ reflections of Fig.~\ref{fig:ThermodynamicProp}(g), where the $\mathbf k=0$ antiferromagnetic structures would scatter, and the $(\bar2,1,\bar3)$ reflection, where the ferromagnetic ones would. The nuclear structure at $3$~K was refined with Mag2Pol~\cite{Qureshi2019} and cross-checked with FullProf~\cite{RodriguezCarvajal1993}. Magnetic intensities of the candidate structures were calculated in Mag2Pol with the Ce$^{3+}$ form factor and converted to counts with the scale factor of the nuclear refinement to obtain the upper bound on the ordered moment (\SM). A second crystal, measured at $1.5$ and $3$~K, likewise showed no magnetic intensity.

\textit{Inelastic neutron scattering.}---Crystal-field excitations were measured on $7.6$~g of powder ground from single crystals with the SEQUOIA spectrometer~\cite{Granroth2010} at the Spallation Neutron Source, with $E_i=30$~meV and the high-resolution Fermi chopper spinning at $240$~Hz, and data collected at $T=7$--$300$~K. The Stevens parameters of Eq.~(\ref{eq:CEF}) were fitted to energy cuts at all temperatures simultaneously with Mantid~\cite{Arnold2014} (\SM). Single-crystal spectra were measured on HYSPEC~\cite{Winn2015} with $E_i=3.8$~meV, the Fermi chopper at $420$~Hz, and a vertically focusing PG monochromator, giving an elastic resolution of $\approx0.09$~meV (FWHM). The $(H,K,0)$ and $(K,\bar K,L)$ planes were measured at $0.3$~K in an orange cryostat with a $^{3}$He insert. The tilted plane $(H+L,\,H-L,\,2L)$ was measured in a separate experiment in an orange cryostat at a base temperature of $\Tbase$~K (sensor reading $1.59$--$1.60$~K) and at $3$~K. This reading coincides with $T_{\mathrm N}=1.59$~K within the calibration uncertainty between setups, but the spectra show that the sample was in the ordered state. At $\Tbase$~K the spin waves are softened but well defined, whereas at $3$~K they give way to broad quasielastic scattering (Fig.~\ref{fig:SI_Tdep} of the \SM). Polarized spectra were measured in the $(K,\bar{K},L)$ scattering plane with the neutron polarization  perpendicular to it ($P_z$ configuration~\cite{Zaliznyak2017}). The incident beam was polarized with a vertically focused Heusler polarizer and its polarization was flipped using a Mezei flipper. The scattered beam was analyzed with a wide-angle supermirror analyzer. The flipping ratio was $11$ and the data were normalized using a TiZr standard. For $\mathbf Q$ along $[K,\bar{K},0]$, the spin-flip (SF) channel is sensitive to magnetic fluctuations along the $c$-axis and the non-spin-flip (NSF) channel to fluctuations along $\mathbf P$, the honeycomb-plane direction perpendicular to $\mathbf Q$.

\textit{Diffuse scattering.}---Diffuse scattering in the $(H,K,0)$ plane was measured on MACS~\cite{Rodriguez2008} at the NIST Center for Neutron Research with $E_i=E_f=5$~meV and horizontal and vertical focusing, giving an elastic resolution of $\approx0.35$~meV (FWHM). Two cooled Be filters were placed before and after the sample to reduce contamination from higher-order neutrons. The vertical divergence of the doubly focused beam, $\approx\pm6.8^{\circ}$, integrates the data over $\lvert L\rvert\lesssim0.39$~r.l.u.; calculations are averaged over $L$ with a Gaussian of the same rms width, $\sigma_L=0.22$~r.l.u. Data were collected at $1.8$ and $8$~K, and Fig.~\ref{fig:ring}(f) shows the elastic $1.8$~K$\,-\,8$~K difference. Only detectors at positive scattering angles were used.

\textit{Data reduction.}---HYSPEC data were reduced and normalized in Mantid~\cite{Arnold2014}, and MACS data with Mslice in DAVE~\cite{Azuah2009}. Apart from the temperature difference used for the MACS data, no background was subtracted. HYSPEC data in the twin-free $(H,K,0)$ plane were symmetrized with $C_3$, and the MACS data were not symmetrized. In planes with $L\neq0$, only operations that preserve the twin information were used, namely $\mathbf Q\to-\mathbf Q$ for the $(K,\bar K,L)$ plane, while the tilted-plane map in Fig.~\ref{fig:ring}(e) is shown without symmetrization (\SM). Dispersion points were obtained from Gaussian fits to one-dimensional energy cuts. The energy windows and momentum integration widths of the maps and cuts in the main-text figures are listed in the \SM.

\textit{Spin-wave modeling.}---Linear spin-wave spectra and intensities were computed with Sunny~\cite{Sunny2025} for Eq.~(\ref{eq:XXZ}), with Eq.~(\ref{eq:SQw}) for the cross section, averaging over the three in-plane domains and over the two twins ($71{:}29$), and convolving with the instrumental energy resolution of $0.09$~meV of full width at half maximum. The fits use peak energies $E_{\mathbf q,k}$, obtained by Gaussian fits of the intensity vs. energy data at each labeled wavevector on cuts (a)--(d)  of Fig.~\ref{fig:INS_Modeling}, which lie in twin-free regions where at most two bands appear. At each labeled wavevector $\mathbf q$ there are one or two peaks ($k = 1,\dots,n_{\mathbf q}$, with $n_{\mathbf q}\le 2$).

Model A was obtained by Nelder--Mead minimization~\cite{Nelder1965}, started from thousands of random initial guesses, of the weighted squared deviations between the measured and calculated mode energies at the dispersion points marked in Fig.~\ref{fig:INS_Modeling},
\begin{equation}
  \chi^2_{\mathrm A}(\mathbf J)
  = \sum_{p} w_p \sum_{\mathbf q\in p}\;
    \sum_{k=1}^{n_{\mathbf q}}
    \bigl[E_{\mathbf q,k} - \omega_{\pi(k)}(\mathbf q;\mathbf J)\bigr]^2.
  \label{eq:chi2A}
\end{equation}
Each cut $p$ is individually normalized by
\begin{equation}
  w_p =
    \Bigl(\sum_{\mathbf q\in p}\sum_{k} E_{\mathbf q,k}^2\Bigr)^{-1},
  \label{eq:weights}
\end{equation}
so that each cut contributes its squared deviations relative to its total squared energy. The vector $\mathbf J$ denotes the seven coupling parameters, and $\pi(k)$ is the assignment of labeled peak $k$ to an LSWT band index. A single labeled peak is assigned to the closest LSWT band. If there are two labeled peaks, these are assigned to two LSWT bands such that the brighter labeled peak is matched to the brighter LSWT band. If the model parameters $\mathbf J$ are such that LSWT becomes unstable, then $\chi^2_{\mathrm A}$ becomes an infinite penalty. In our experience, fitting labeled peaks to LSWT calculations tended to push the model fit toward this limit of stability, reflecting the proximity of the model to a Lifshitz point.

Model A$'$ was obtained from model A by Nelder--Mead minimization of $\chi^{2}$ for the height $L_0$ of the lower-branch minimum near $\mathbf q^{*}=(\tfrac23,\bar{\tfrac23},0.67)$. The minimum near $(\tfrac43,\bar{\tfrac43},0.33)$ is related to it by inversion and a reciprocal-lattice vector and gives the same constraint. Stiff penalties hold the lower-branch energies at $F$ and $X$, the optical mode at $\Gamma$, and the Goldstone velocity close to their measured ranges, a weak prior of $0.05$~meV per parameter keeps the couplings near model A, and a wall rejects models whose LSWT spectrum is imaginary at any evaluated wavevector.

Additional models 1--4, listed in Table~\ref{tab:SM_models} of the \SM, were obtained by Nelder--Mead minimization of Eq.~(\ref{eq:chi2A}) in 200 fits, with an LSWT stability wall evaluated on a dense $12\times12\times12$ grid plus 300 random wavevectors. The fits comprised multistarts with all seven couplings free and with $J_{p2}=0$ fixed, together with a profile in which $J_2/J_1$ was fixed at values between $0.05$ and $0.30$ while the other couplings were optimized. Each fit started from the best of 300 points drawn uniformly from a box chosen by hand to enclose model A with generous margins, and was restarted twice from its own endpoint.

\textit{Leading $1/S$ correction.}---For each set of exchange
parameters obtained from the LSWT fit, we used a development version of Sunny~\cite{Sunny2025} to evaluate Eq.~(\ref{eq:magnon_shift}) for $S=\tfrac12$ using the harmonic ground state and one-magnon eigenstates. The corrected dispersion is $E_{\nu\mathbf q}^{\mathrm{LSWT}}+\delta E_{\nu\mathbf q}$, with the exchange parameters held fixed. Comparing the two dispersions thus isolates the leading quantum correction for the same fitted Hamiltonian. The reduction of the ordered moment, $\Delta S/S$, was obtained from the harmonic zero-point fluctuations summed over the Brillouin zone, and the curves in Fig.~\ref{fig:ring}(a) vary only $J_2$ about each fitted model.

\textit{Paramagnetic correlations.}---In the self-consistent Gaussian approximation~\cite{Isakov2004}, the spin-length constraint $\langle\mathbf S_i^{2}\rangle=S(S+1)$ is imposed on average through a single Lagrange multiplier, fixed self-consistently at each temperature, for the full anisotropic exchange of Eq.~(\ref{eq:XXZ}); only the $\sigma^{z}\sigma^{z}$ correlations enter the neutron intensity.
Temperatures are expressed relative to the ordering temperature of the approximation, $T/T_{\mathrm N}$, and twins are weighted $71{:}29$. Because the SCGA describes only the paramagnetic phase, the tilted-plane data below $T_{\mathrm N}$ are compared with the calculation just above its ordering temperature, at $1.006\,T_{\mathrm N}$ (Fig.~\ref{fig:ring}(e)). For comparison with the MACS difference data, the calculation at $T/T_{\mathrm N}=5.0$ ($8$~K) is subtracted from that at $1.13$ ($1.8$~K). The SCGA yields equal-time correlations, so the comparison with the $0.10$--$0.20$~meV map in Fig.~\ref{fig:ring}(e) tests only where the scattering weight lies.

\begin{acknowledgments}
We thank Kotaro Shimizu for valuable discussions. We acknowledge Chun Him Cheng for performing the earliest magnetization measurement on \CZn{} during his summer internship. We thank Jiasen Guo for sample alignment assistance and valuable discussions. E.J.C., F.W., C.D.B., and Y.W. acknowledge the support by the National Science Foundation Materials Research Science and Engineering Center program through the UT Knoxville Center for Advanced Materials and Manufacturing (DMR-2309083). H.Z. (crystal growth) was supported by the U.S. Department of Energy (DOE) under Grant No. DE-SC0020254. Work by B.R.O. (low-temperature heat capacity and magnetization measurements) was supported by the U.S. Department of Energy (DOE), Office of Science, Basic Energy Sciences (BES), Materials Sciences and Engineering Division. K.B. acknowledges support from the U.S. DOE, Office of Science, BES, Scientific User Facilities Division. A portion of this research used resources at the High Flux Isotope Reactor and Spallation Neutron Source, DOE Office of Science User Facilities operated by the Oak Ridge National Laboratory. The beam time was allocated to DEMAND HB-3A on proposal number IPTS-32207; HYSPEC BL-14B on proposal numbers IPTS-32426 and IPTS-34188; and to SEQUOIA BL-17 on proposal number IPTS-34818. Access to MACS was provided by the Center for High Resolution Neutron Scattering, a partnership between the National Institute of Standards and Technology and the National Science Foundation under Agreement No. DMR-2010792.
\end{acknowledgments}

\medskip
\noindent
Y.W. conceived the project and supervised it together with C.D.B. H.Z. grew the single crystals. E.J.C. measured the susceptibility, the heat capacity above $2$~K, and the magnetization without the $^{3}$He insert, and B.R.O. measured the heat capacity in the dilution refrigerator and the magnetization with the $^{3}$He insert. E.J.C., V.O.G., H.C., Y.H., C.L.S., Y.Q., and Y.W. performed the neutron scattering experiments, with V.O.G. (HYSPEC, including polarization analysis), H.C. and Y.H. (DEMAND), C.L.S. (SEQUOIA), and Y.Q. (MACS) providing instrument support. E.J.C. and Y.W. analyzed the experimental data. F.W. and C.D.B. performed the spin-wave modeling, fitting, and $1/S$ calculations, and K.B. implemented the leading $1/S$ correction in Sunny. Y.W., E.J.C., F.W., and C.D.B. prepared the manuscript. All authors discussed the results and commented on the manuscript.

\medskip
\noindent
The identification of any commercial product or trade name does not imply endorsement or recommendation by the National Institute of Standards and Technology. This manuscript has been authored by UT-Battelle, LLC, under Contract No. DE-AC05-00OR22725 with the U.S. Department of Energy. The United States Government retains and the publisher, by accepting the article for publication, acknowledges that the United States Government retains a non-exclusive, paid-up, irrevocable, world-wide license to publish or reproduce the published form of this manuscript, or allow others to do so, for the United States Government purposes. The Department of Energy will provide public access to these results of federally sponsored research in accordance with the DOE Public Access Plan (http://energy.gov/downloads/doe-public-access-plan).

\section*{Data availability}
The data and code that support the findings of this article are available from the authors upon reasonable request and will be deposited in public repositories upon publication.

\section*{Conflicts of interest}
The authors declare no competing interests.

\section*{AI use disclosure}
The authors used Claude Opus 5.5 (Anthropic) to explore strategies for data analysis, to write and debug analysis and simulation code, and to proofread and polish the text. The authors directed these uses and reviewed all AI-generated code, and verified it with stringent testing criteria. The scripts and data that generate every figure from the raw data will be deposited as described in the Data Availability statement. The authors take full responsibility for the text, the data analysis, and the presentation of the figures.

\makeatletter\let\SMhangfrom\@hangfrom@section\let\SMcntformat\@sectioncntformat\makeatother
\appendix

\section{Ground Doublet and Multipolar Content of the Order}
\label{app:doublet}

The crystal field of Eq.~(\ref{eq:CEF}) splits the $J=\tfrac52$ multiplet of Ce$^{3+}$ into three Kramers doublets,
\begin{equation}
\begin{aligned}
\ket{a_{\pm}}&=\alpha\ket{\mp\tfrac52}\pm\beta\ket{\pm\tfrac12},\qquad
\ket{b_{\pm}}=\ket{\pm\tfrac32},\\
\ket{c_{\pm}}&=-\beta\ket{\mp\tfrac52}\pm\alpha\ket{\pm\tfrac12},
\end{aligned}
\label{eq:doublets}
\end{equation}
with $\alpha=0.989(3)$ and $\beta=0.146(19)$ determined from neutron spectra (Fig.~\ref{fig:CEF} and \SM). The ground doublet $\ket{a_\pm}$ lies $8.6$ and $15.1$~meV below $\ket{b_\pm}$ and $\ket{c_\pm}$, gaps far larger than $k_{\mathrm B}T_{\mathrm N}\approx0.14$~meV, and thus defines the pseudospin $\boldsymbol\sigma$. With $g_J=\tfrac67$,
\begin{equation}
\begin{aligned}
g_{\parallel}&=2g_J\left(\tfrac52\alpha^{2}-\tfrac12\beta^{2}\right)=4.18(3),\\
g_{\perp}&=g_J\bigl|\langle a_{+}|J_{+}|a_{-}\rangle\bigr|=3g_J\beta^{2}=0.055(14),
\end{aligned}
\label{eq:gtensor}
\end{equation}
corresponding to single-ion moments $g\mu_{\mathrm B}/2$ of $2.09(1)\,\mu_{\mathrm B}$ along $c$ and $0.028(7)\,\mu_{\mathrm B}$ in the basal plane.

Within an isolated Kramers doublet, every Hermitian local operator $\mathcal O$ projects onto $c_0\,\mathbb 1+\sum_\alpha c_\alpha\sigma^{\alpha}$. Time-reversal-even operators, including all electric quadrupoles and hexadecapoles, project onto the identity, because a Kramers doublet cannot be split by a time-reversal-even perturbation. Time-reversal-odd operators, the magnetic multipoles of rank one, three, and five, project onto the Pauli matrices. They are therefore not independent degrees of freedom. Each pseudospin component represents all time-reversal-odd multipoles of the same symmetry at once, and the coefficients $c_\alpha$ in Table~\ref{tab:multipole} measure how strongly that component couples to external fields of each rank. For an operator normalized to $\mathrm{Tr}\,\mathcal O^{2}=1$ within the $J=\tfrac52$ multiplet, $c_z=\langle a_{+}|\mathcal O|a_{+}\rangle$ and $c_x=\mathrm{Re}\,\langle a_{+}|\mathcal O|a_{-}\rangle$.

\begin{table}[h]
\caption{\label{tab:multipole}Magnitudes of the projections of magnetic multipole operators onto the ground doublet, $\mathcal O\to c_\alpha\sigma^\alpha$, for representative operators of each rank: $J_x$, $O_3^2$, and $O_5^5$ for $\sigma^{x}$, and $J_z$, $O_3^0$, and $O_5^0$ for $\sigma^{z}$, where $O_k^q$ are Stevens operators. Each operator is normalized to $\mathrm{Tr}\,\mathcal O^2=1$ within the $J=\tfrac52$ multiplet, so coefficients of different rank can be compared directly. Time-reversal-even operators project onto the identity.}
\begin{ruledtabular}
\begin{tabular}{lccc}
Pseudospin component & Rank 1 & Rank 3 & Rank 5 \\
\hline
$\sigma^{x}$, $\sigma^{y}$ & $0.008$ & $0.13$ & $0.69$ \\
$\sigma^{z}$ & $0.58$ & $0.37$ & $0.05$ \\
\end{tabular}
\end{ruledtabular}
\end{table}

The hierarchy of the transverse coefficients follows from Eq.~(\ref{eq:doublets}). The matrix element $\langle a_{+}|\mathcal O|a_{-}\rangle$ connects the components $\{\ket{-\tfrac52},\ket{+\tfrac12}\}$ of $\ket{a_+}$ with $\{\ket{+\tfrac52},\ket{-\tfrac12}\}$ of $\ket{a_-}$, which differ in $m$ by $\pm1$ (amplitude $\beta^{2}$), $\pm2$ ($\alpha\beta$), and $\pm5$ ($\alpha^{2}$). A dipole changes $m$ by at most one, so the transverse dipole is of order $\beta^{2}$, which gives the small $g_\perp$. Rank-3 operators with $\Delta m=\pm2$ are of order $\alpha\beta$, larger by $\alpha/\beta\approx7$ before normalization, and rank-5 operators with $\Delta m=\pm5$ connect the dominant components directly and are of order $\alpha^{2}$. Operators with $\Delta m=\pm3$, such as $J_{+}^{3}+J_{-}^{3}$, connect components within each state of the doublet and contribute only to $\sigma^{z}$. Because the transverse higher-rank operators and the in-plane dipole share the $C_{3v}$ transformation properties of $(\sigma^{x},\sigma^{y})$, they describe the same order parameter rather than symmetry-distinct ones. The in-plane order of Sec.~\ref{sec:order} therefore carries an almost vanishing dipole together with a dominant rank-5 and a sizable rank-3 component.

\section{Lifshitz Point and Ring Geometry}
\label{app:ring}

The fitted exchanges of \CZn{} give $J_2/J_1\simeq0.20$. At this ratio, an isolated honeycomb layer has a continuous ring of classical spiral ordering wave vectors. In the crystal, the interlayer exchanges stabilize the observed in-plane $\mathbf k=0$ antiferromagnet, while a ring of fluctuations polarized along the $c$ axis remains low in energy. We begin with the isolated layer to see how the spiral ring arises and why it enhances quantum fluctuations even at zero temperature.

\textit{From N\'eel order to a spiral ring in one layer.}---The anisotropic bond $J_{p1}$ connects adjacent layers. Within a single layer, both $J_1$ and $J_2$ are isotropic, so the relevant model is the honeycomb Heisenberg antiferromagnet with $J_1,J_2>0$. In the $\mathbf q=\mathbf 0$ N\'eel state, the two spins in the honeycomb unit cell are antiparallel. A slowly varying twist of this state costs nearest-neighbor exchange energy but relieves some of the frustration of $J_2$, which favors antiparallel spins on the same sublattice.

Let $\boldsymbol{\delta}_1,\boldsymbol{\delta}_2,\boldsymbol{\delta}_3$ be the three bond vectors from a site on sublattice $A$ to its nearest neighbors on sublattice $B$. In Fourier space, these bonds give the off-diagonal exchange $J_1 f(\mathbf q)$, where $f(\mathbf q)=\sum_{n=1}^3 e^{i\mathbf q\cdot\boldsymbol{\delta}_n}$. Reversing the bonds gives the conjugate matrix element $J_1f^*(\mathbf q)$. The six second neighbors belong to the same sublattice and have displacements $\boldsymbol{\delta}_n-\boldsymbol{\delta}_m$ with $n\ne m$. Their structure factor is therefore
\begin{equation}
 g(\mathbf q)
 =\sum_{n\ne m}e^{i\mathbf q\cdot(\boldsymbol{\delta}_n-\boldsymbol{\delta}_m)}
 =|f(\mathbf q)|^2-3 ,
\end{equation}
where the subtraction removes the three zero-displacement terms with $n=m$. In the $(A,B)$ sublattice basis, the exchange matrix is
\begin{equation}
 \mathcal J_{\mathrm{2D}}(\mathbf q)=
 \begin{pmatrix}
 J_2g & J_1f \\
 J_1f^* & J_2g
 \end{pmatrix}.
\end{equation}
Spin-rotation symmetry makes this matrix identical for all three spin components. Its characteristic equation, $(J_2g-\lambda)^2-J_1^2|f|^2=0$, gives the two eigenvalues $J_2g\pm J_1|f|$. Since $J_1>0$, the lower eigenvalue is
\begin{equation}
 \lambda_{\mathrm{2D}}(\mathbf q)=J_2(|f|^2-3)-J_1|f| .
\end{equation}
At the zone center, $f(\mathbf 0)=3$ and the lower eigenvector is $(1,-1)/\sqrt{2}$, corresponding to the N\'eel pattern.

To see when the N\'eel state loses stability, write $x=3-|f|\geq0$. Substituting $|f|=3-x$ and subtracting $\lambda_{\mathrm{2D}}(\mathbf 0)=6J_2-3J_1$ gives
\begin{equation}
 \lambda_{\mathrm{2D}}(\mathbf q)-\lambda_{\mathrm{2D}}(\mathbf 0)
 =(J_1-6J_2)x+J_2x^2 .
 \label{eq:ring_layer}
\end{equation}
For a small wave vector of magnitude $q_{ab}$ in the plane of the layer, $x=3a_0^2q_{ab}^2/4+O(q_{ab}^4)$, where $a_0$ is the projected nearest-neighbor distance. The stiffness for a twist along the layer is therefore $\kappa_{ab}=\tfrac34a_0^2(J_1-6J_2)$. For $J_2/J_1<1/6$, Eq.~(\ref{eq:ring_layer}) is minimized at $x=0$, and the N\'eel state is the classical ground state. At the Lifshitz point, $J_2/J_1=1/6$, the stiffness vanishes, and the remaining term $J_2x^2$ makes the exchange cost of a long-wavelength twist quartic in $q_{ab}$.

Just above the Lifshitz point, minimizing Eq.~(\ref{eq:ring_layer}) gives $x=3-J_1/(2J_2)$, or equivalently $|f(\mathbf q)|=J_1/(2J_2)$. For each wave vector satisfying this condition, the first row of the eigenvalue equation gives $v_B/v_A=-f^*/|f|$. The two sublattice amplitudes thus have equal magnitude, so each minimizing mode can be realized as a coplanar spiral of fixed spin length. Spin-rotation symmetry leaves the orientation of the spin plane arbitrary. The ordering wave vectors of these classically degenerate spirals form a continuous ring around the zone center~\cite{Rastelli1979,Mulder2010}.

\textit{Large quantum fluctuations.}---The uniform transverse susceptibility stays finite at the classical Lifshitz point, so the squared energy of the long-wavelength N\'eel mode scales with the exchange cost of a twist. On the N\'eel side the harmonic magnon energy is linear in $q_{ab}$. At the classical Lifshitz point, linear spin-wave theory for spins of length $S$ gives
\begin{equation}
 \hbar\omega_{\mathbf q}=\frac{S J_1}{6}(9-|f|^2)
 \ \propto\ q_{ab}^2 \qquad (q_{ab}\to0).
 \label{eq:ring_layer_magnon}
\end{equation}
The zero-point reduction $\Delta S$ of the ordered spin weights each soft mode by a factor proportional to $1/\omega_{\mathbf q}$. For a linear magnon the two-dimensional phase-space integral converges. For the quadratic magnon its infrared contribution is $\Delta S\propto\int q_{ab}\,dq_{ab}/q_{ab}^2 =\int dq_{ab}/q_{ab}$, which grows logarithmically with system size. On the spiral side, expanding about any one classical spiral leaves accidental harmonic zero modes along the entire contour. There the integral over momentum normal to the contour gives a logarithmic correction to the ordered spin~\cite{Mulder2010}. In both cases the harmonic correction grows without bound for fixed $S$, invalidating the assumption $\Delta S/S\ll 1$ in the thermodynamic limit.

\textit{In-plane order and the soft ring in the crystal.}---We now restore the interlayer exchanges and consider the three-dimensional XXZ model of Eq.~(\ref{eq:XXZ}) for \CZn{}. In this model, the vertical bond $J_{p1}$ couples the basal-plane pseudospin components with strength $J_{p1}$ and the $c$-axis components with strength $\Delta_{p1}J_{p1}$. All other bonds are isotropic. The two-sublattice exchange matrix therefore depends on the spin polarization. We denote its lowest eigenvalue by $\lambda_\perp(\mathbf q)$ for spins polarized in the basal plane and by $\lambda_\parallel(\mathbf q)$ for spins polarized along $c$. The subscripts refer to the spin direction relative to $c$. In the isolated Heisenberg layer, both eigenvalues reduce to $\lambda_{\mathrm{2D}}(\mathbf q)$.

For both fitted parameter sets, the lowest classical exchange eigenvalue is $\lambda_\perp(\mathbf 0)$, corresponding to the observed in-plane antiferromagnet with $\mathbf k=0$. To see how the interlayer bonds stabilize this state, consider a long-wavelength rotation of the ordered moments within the basal plane. Expanding about the zone center gives
\begin{equation}
 \lambda_\perp(\mathbf q)-\lambda_\perp(\mathbf 0)
 =\kappa_{ab}q_{ab}^2+\kappa_c q_c^2+O(q^4),
 \label{eq:ring_expansion}
\end{equation}
where $q_{ab}$ and $q_c$ are the basal-plane magnitude and the $c$-axis component of the wave vector in inverse-length units. Threefold symmetry makes the quadratic cost independent of the azimuth of the in-plane wave vector. At $L=0$, expanding the bond structure factor as $f=3-3a_0^2q_{ab}^2/4+O(q_{ab}^3)$, with $a_0=a/\sqrt{3}$, gives
\begin{equation}
 \kappa_{ab}=\frac{3a_0^2}{4}
 \left(J_1-6J_2+J_{c1}-2J_{c2}\right).
 \label{eq:ring_stiffness}
\end{equation}
At the fitted ratio $J_2/J_1\simeq0.20$, the isolated-layer contribution $J_1-6J_2$ is negative. The diagonal interlayer bonds supply the positive contribution $J_{c1}-2J_{c2}$, just large enough to restore a positive stiffness. Using the exchanges provided in Table~\ref{tab:exchange}, $\kappa_{ab}$ is only $11.2\%$ for model A and $8.9\%$ for model A$'$ of the $J_1$-only value $3a_0^2J_1/4$. The vertical bonds $J_{p1}$ and $J_{p2}$ have zero in-plane displacement and drop out of Eq.~(\ref{eq:ring_stiffness}).

The competing ring appears in the $c$-axis channel. Because $\Delta_{p1}J_{p1}<J_{p1}<0$, the vertical bond penalizes antiparallel $c$-axis components more strongly than antiparallel basal-plane components. For both fits, $\lambda_\parallel(\mathbf q)$ has six symmetry-related minima along a closed trough around the $(1,\bar 1,L)$ column (Fig.~\ref{fig:ring}(b)). The quadratic energy cost of tilting the ordered moments out of the plane in the lowest mode at $\mathbf q$ is proportional to $\lambda_\parallel(\mathbf q)-\lambda_\perp(\mathbf 0)$. At the bottom of the trough, this difference is only $0.022$~meV for A and $0.052$~meV for A$'$. The peak-to-peak variation around the ring is smaller still, $0.00018$ and $0.0064$~meV, respectively. Thus an out-of-plane modulation costs little energy anywhere along the ring, even though the classical ground state remains ordered in the basal plane at $\mathbf k=0$. These energy scales are differences between classical exchange eigenvalues. The measured magnon energies depend on both transverse spin polarizations.

Dispersion along the $c$ axis and the finite energy of the ring modes cut off the singularity of the isolated layer. Even with this cutoff, the leading $1/S$ shift of the soft mode at $F$ is $5.28$ times its harmonic energy for model A and $6.81$ times its harmonic energy for model A$'$ (Table~\ref{tab:exchange}). The fitted models thus identify proximity to the ring of soft modes as a source of strong quantum fluctuations, while the magnitude of the corrections limits the reliability of the exchange parameters inferred from the harmonic dispersion alone.

\textit{Ring geometry and reciprocal-space coverage.}---Consider first the majority-twin ring around the $(1,\bar 1,L)$ column. Viewed along the $c$ axis, it is nearly circular, with radius $r^*\simeq0.32$--$0.33\,a^*\simeq0.26~\text{\AA}^{-1}$. This projection hides an important feature for experiment. Although the ring is centered at $L_{\mathrm c}=1/2$, its height varies as one moves around it. For model A$'$, the radius varies only from $0.316\,a^*$ to $0.328\,a^*$, while the height ranges from $L=0.347$ to $0.653$. Model A predicts nearly the same radius, $0.327$--$0.329\,a^*$, but a much smaller variation in height, $L=0.477$--$0.523$. The two models are therefore more readily distinguished by measuring the height of the ring at different azimuths than by measuring its projected radius.

To specify where to look, write $\mathbf q=(h,k,L)$ in hexagonal reciprocal-lattice units. For the $(1,\bar 1,L)$ column, take $\varphi=0$ along the in-plane direction toward the $(0,0,L)$ axis. The majority-twin ring is centered halfway between consecutive nuclear Bragg heights on the column, which obey $-h_0+k_0+L=3n$. For a ring around an integer column $(h_0,k_0,L)$, its height is well described by
\begin{equation}
 L(\varphi)\simeq L_{\mathrm c}+\delta\cos3\varphi,
 \qquad L_{\mathrm c}=h_0-k_0-\tfrac32\pmod 3 .
 \label{eq:ringheight}
\end{equation}
Reciprocal-lattice translations carry the azimuthal convention to the other columns. The minority-twin positions follow by $L\to-L$. Threefold rotation repeats the height after $120^\circ$, while inversion about the ring center takes a point above $L_{\mathrm c}$ to one equally far below it. The ring thus rises and falls three times in one revolution. The calculated half-ranges in $L$ give $\delta\simeq0.153$ for A$'$ and $0.023$ for A.

Equation~(\ref{eq:ringheight}) determines which parts of the ring a given scattering geometry can capture. An ideal horizontal cut at $L=L_{\mathrm c}$ intersects the ring at six azimuths, $\varphi=\pi/6+n\pi/3$. A slice with finite half-width $\Delta L$ includes the portions satisfying $|\delta\cos3\varphi|\lesssim\Delta L$. For model A$'$, mapping the full ring around $(1,\bar 1,1/2)$ therefore requires coverage of all in-plane azimuths and of the corresponding heights from $L\simeq0.33$ to $0.67$. If a single sample orientation leaves some of these sectors inaccessible, complementary orientations can cover them. Integrating over the full $L$ interval gives the projected ring. To resolve the warping, one must retain the $L$ dependence and track, as a function of azimuth, the height at which the magnon energy is lowest. An intensity maximum in a fixed energy window can shift as the window changes. With more limited coverage, the $(K,\bar K,L)$ plane provides a direct test, since it samples opposite sides of the ring at $\varphi=0$ and $\pi$, where the predicted height difference is largest, $2\delta$ (Fig.~\ref{fig:ring}(c)).

We obtain these positions from the lower exchange eigenvalue in the $c$-axis channel. In hexagonal reciprocal-lattice units, the honeycomb structure factor is
\begin{equation}
 f(h,k)=e^{2\pi i(-2h-k)/3}+e^{2\pi i(h-k)/3}+e^{2\pi i(h+2k)/3}.
 \label{eq:ring_structure}
\end{equation}
For either polarization $\mu=\perp,\parallel$, the two sublattices have the same diagonal exchange $D$. In a common sublattice phase convention, the exchange matrix and its lower eigenvalue are
\begin{equation}
 \mathcal J^\mu(\mathbf q)=
 \begin{pmatrix}D&B_\mu\\B_\mu^*&D\end{pmatrix},
 \qquad \lambda_\mu(\mathbf q)=D-|B_\mu|,
 \label{eq:ring_matrix}
\end{equation}
with
\begin{align}
 D &= J_2(|f|^2-3)
 +2J_{c2}\,\mathrm{Re}\!\left(e^{-2\pi iL/3}f\right),
 \nonumber\\
 B_\mu &= J_1f+J_{c1}e^{-2\pi iL/3}f^*
 \nonumber\\
 &\quad +J_{p1}^\mu e^{2\pi iL/3}+J_{p2}e^{-4\pi iL/3}.
 \label{eq:ring_exchange}
\end{align}
Only the vertical bond $J_{p1}$ depends on the spin polarization, with $J_{p1}^\perp=J_{p1}$ and $J_{p1}^\parallel=\Delta_{p1}J_{p1}$. The eigenvalues are in meV for the exchanges in Table~\ref{tab:exchange}. A classical state of spin length $S$ realizing one of these eigenmodes while satisfying the local spin-length constraint has energy $S^2\lambda_\mu/2$ per site.

To trace the ring, we fix $\varphi$ and minimize $\lambda_\parallel$ over both the radius $r$ and the height $L$. For in-plane offsets $(\Delta h,\Delta k)$ from the column axis, the radius is given by
\begin{equation}
 \frac{r}{a^*}=\sqrt{(\Delta h)^2+\Delta h\,\Delta k+(\Delta k)^2},
 \label{eq:ring_metric}
\end{equation}
where $a^*=4\pi/(\sqrt{3}a)=0.798~\text{\AA}^{-1}$. The leading symmetry-allowed coupling between height and azimuth is proportional to $(L-L_{\mathrm c})r^3\cos3\varphi$. It accounts for the threefold height modulation in Eq.~(\ref{eq:ringheight}), while relaxation of $L$ contributes a sixfold variation of the energy proportional to $r^6\cos^2 3\varphi$. The height can therefore vary appreciably even when the energy changes very little around the ring.

\textit{Crossings with the scattering planes.}---The $(K,\bar K,L)$ plane is the most direct geometry for measuring the warping amplitude $\delta$. It passes through the $(1,\bar 1,L)$ column and samples opposite sides of the ring at $\varphi=0$ and $\pi$, where the separation in height is largest (Fig.~\ref{fig:ring}(c)). For the majority twin, Eq.~(\ref{eq:ringheight}) predicts the higher crossing near $K=\tfrac23$ and the lower one near $K=\tfrac43$. The numerical crossings are $(K,L)=(0.672,0.653)$ and $(1.328,0.347)$ for model A$'$, compared with $(0.671,0.523)$ and $(1.329,0.477)$ for model A. Thus $L$ scans on opposite sides of the same column distinguish the two models even though their ring radii are nearly identical. The measured magnon-energy minima near $K=\tfrac23$ and $\tfrac43$ occur at $L_0\simeq0.67$ and $0.33$, respectively (Table~\ref{tab:exchange} and Fig.~\ref{fig:ring}(d)). These two heights were used to refine model A$'$. These crossings minimize the $c$-axis exchange eigenvalue $\lambda_\parallel(\mathbf q)$, and the magnon-energy minima can lie at slightly different heights because the magnon energies depend on both transverse pseudospin components. Measuring the dispersion at intermediate azimuths would independently test the predicted threefold warping of the ring. The minority-twin crossings occur at the same $K$ values with $L\to-L$. The warping amplitude is set mainly by $J_{c1}$ and $J_{p2}$, which act in opposite directions. At model A, $\partial\delta/\partial J_{c1}\approx+1.7$ and $\partial\delta/\partial J_{p2}\approx-0.8$ per meV. Replacing only $J_{c1}$ or only $J_{p2}$ by its A$'$ value raises $\delta$ from $0.023$ to $0.064$ or $0.071$, whereas each of the other five couplings changes $\delta$ by less than $0.01$.

The tilted plane $\mathbf Q=(u+v,u-v,2v)$, labeled $(H+L,H-L,2L)$ in Fig.~\ref{fig:ring}(e) with $u\equiv H$ and $v\equiv L$, provides a complementary test because it intersects rings of only the minority twin. To see this, note that the plane obeys $L=h-k$ and therefore passes through a majority-twin Bragg point on each integer column $(h_0,k_0,L)$. At the column axis, the nearest ring center is displaced from the plane by $3/2$ in $L$. Moving from the axis to the ring changes the plane height by $\Delta(\varphi)=\Delta h-\Delta k$, with $|\Delta|\leq 2r/a^*$, while the ring height changes by at most $0.153$ for A$'$. Even together, these changes account for less than $0.82$ in $L$, so the plane misses every majority-twin ring.

For the minority twin, reflection of the ring height gives the crossing condition $-L(\varphi)\equiv h-k\pmod 3$, or equivalently
\begin{equation}
 \Delta(\varphi)+L(\varphi)-L_{\mathrm c}
 \equiv \tfrac32-2(h_0-k_0)\pmod 3 .
 \label{eq:tiltcross}
\end{equation}
The same bound excludes crossings for $h_0-k_0\equiv0\pmod 3$. The other two column types are related by inversion. Around $(1,0,L)$, the full A$'$ calculation predicts two crossings, at $(u,v)=(0.340,0.326)$ and $(0.660,0.326)$. These are the positions marked in Figs.~\ref{fig:ring}(c) and (e). A second region near $(u,v)=(0.499,0.173)$ requires more care. There the trough approaches the plane to within $0.0015$ in $L$, so a slice of finite thickness can sample the ring even though the plane itself misses it. Approximating the ring by a circle of radius $r^*=0.32a^*$ artificially turns this near contact into two additional crossings. Retaining the calculated $r(\varphi)$ and $L(\varphi)$ is therefore important when interpreting intensity in this region.

\textit{What the $(H,K,0)$ plane measures.}---The $L=0$ plane misses the rings of both twins. The nearest ring centers have $|L_{\mathrm c}|=1/2$ for the $(1,\bar 1,L)$- and $(1,0,L)$-type columns and $|L_{\mathrm c}|=3/2$ for the $(1,1,L)$-type columns. In each case the center height exceeds the warping amplitude. The measured $(H,K,0)$ data and the SCGA calculation are, however, both averaged over the vertical acceptance $\lvert L\rvert\le0.39$~r.l.u.\ with a Gaussian of the same rms width, $\sigma_L=0.22$~r.l.u. (Methods), which reaches the lowest parts of the A$'$ rings near $\lvert L\rvert\approx0.35$. The exchange spectrum at $L=0$ also retains a valley around the six columns at $|\mathbf Q_{ab}|=a^*$. To locate it, we fix $L=0$ and minimize $\lambda_\parallel$ over $r$ at each azimuth $\varphi$. For A$'$, this gives the threefold valley traced by the dashed curve in Fig.~\ref{fig:ring}(f), with radius varying from $0.250$ to $0.316\,a^*$. The same calculation gives no annular valley around the $(1,1,L)$-type columns. A radius extracted from an $(H,K,0)$ diffuse-scattering map therefore probes a different quantity from the radius $r^*$ of the ring.

\textit{Quantitative comparison with the measured radii.}---For Fig.~\ref{fig:ring}(g), we apply the same procedure to the data and to the corresponding calculation for model A$'$; no step uses the twin fraction. In the two inelastic scattering planes, we locate the soft-mode energy minima by local paraboloid fits and measure their in-plane distances from the column axis. Relative to identical fits to the LSWT dispersion, the measured radii are $0.98\pm0.01$ times the calculated value in the $(K,\bar K,L)$ plane and $1.02\pm0.03$ times the calculated value for the three resolved minority-twin minima in the tilted plane. In $(H,K,0)$, we instead locate the peak of the azimuthally averaged diffuse intensity about each column center. Across eight zones, the peak lies at $0.352\pm0.004\,a^*$, compared with $0.289\,a^*$ for the SCGA difference map of model A$'$ averaged over the vertical acceptance, a ratio of $1.22\pm0.02\,(\mathrm{stat})\pm0.04\,(\mathrm{sys})$, whose systematic uncertainty comes from the background model. The fits and uncertainty estimates are described in Secs.~\ref{sec:SM_ring_soft}, \ref{sec:SM_ring_tilt}, and \ref{sec:SM_ring_hk0} of the \SM.

\bibliography{Ref}

\clearpage
\onecolumngrid
\makeatletter
\let\@hangfrom@section\SMhangfrom
\let\@sectioncntformat\SMcntformat
\@removefromreset{equation}{section}
\makeatother
\setcounter{section}{0}\setcounter{figure}{0}\setcounter{table}{0}\setcounter{equation}{0}
\renewcommand{\thesection}{S\arabic{section}}
\renewcommand{\thesubsection}{\thesection.\arabic{subsection}}
\makeatletter\renewcommand{\p@subsection}{}\makeatother
\renewcommand{\thefigure}{S\arabic{figure}}
\renewcommand{\thetable}{S\arabic{table}}
\renewcommand{\theequation}{S\arabic{equation}}
\renewcommand{\theHsection}{S\arabic{section}}
\renewcommand{\theHfigure}{S\arabic{figure}}
\renewcommand{\theHtable}{S\arabic{table}}
\renewcommand{\theHequation}{S\arabic{equation}}
\begin{center}
{\large\textbf{Supplemental Material for}}\\[2pt]
{\large\textit{Hidden Order Near the Spin-1/2 Honeycomb Lifshitz Point in Metallic Ce$_2$Zn$_{17}$}}
\end{center}
\bigskip

\section{Samples}
\label{sec:SM_samples}

The samples used for each measurement are listed in Table~\ref{tab:samples}. For the thermodynamic measurements, crystals were aligned with a Laue diffractometer to within $3$--$5^{\circ}$.

\begin{table}[h]
\caption{\label{tab:samples}Samples used for each measurement. Growth gives the cooling rate from $1070$ to $850\,^{\circ}\mathrm{C}$.}
\begin{ruledtabular}
\begin{tabular}{llccl}
Measurement & Instrument & Mass & Growth ($^{\circ}$C/h) & Orientation and conditions \\
\hline
Susceptibility & PPMS VSM, standard & 13.2 mg$^*$ & 3 & $H\parallel c$ and $H\perp c$; $2$--$300$~K; $0.1$~T \\
 & VSM with He-3 insert & 60 mg & 3 & $H\parallel c$; $H=0.1$~T; $T=0.4$--$4$~K \\
 & VSM with He-3 insert & 13.2 mg$^*$ & 3 & $H\perp c$; $H=0.1$~T; $T=0.4$--$4$~K\\
Heat capacity & PPMS, standard & $23.5$~mg & 3 & zero-field; $T=2$--$300$~K \\
 & PPMS, DR insert & $0.82$~mg & 1.5 & $H\perp c$; $H=0,3,5,9$~T; $T=0.12$--$3.1$~K\\
 & PPMS, DR insert & $0.62$~mg & 1.5 & $H\parallel c$; $H=0,3,5,9$~T; $T=0.12$--$3.1$~K\\
Magnetization & MPMS3, with and without He-3 insert & 8 mg & 1.5 & $H\parallel c$, $H\perp c$; $T=0.4$--$5$~K \\
Neutron diffraction & DEMAND (HB-3A) & $\sim1.5$~mg & 3 & crystal 1; $0.3$ and $3$~K \\
 & DEMAND (HB-3A) & $\sim1.5$~mg & 3 & crystal 2; $1.5$ and $3$~K \\
CEF excitations & SEQUOIA & $7.6$~g & 1.5 & powder ground from crystals \\
Single-crystal INS & HYSPEC & $\sim 10$~g$^{\dagger}$ & 1.5 & $(H,K,0)$ \\
 & HYSPEC & $\sim 10$~g & 1.5 & $(K,\bar K,L)$, tilted plane; polarized \\
Diffuse scattering & MACS & $\sim 10$~g$^{\dagger}$ & 1.5 & $(H,K,0)$ \\
\LZn{} reference & PPMS & 18.5 mg & 3 & susceptibility; nonmagnetic heat capacity \\
\end{tabular}
\end{ruledtabular}
\raggedright\footnotesize $^{*,\dagger}$ Each symbol marks one crystal used for both measurements.
\end{table}

\clearpage
\section{Magnetization and magnetic entropy}
\label{sec:SM_magnetization}

\subsection{Saturation along $c$}

\begin{figure}[htbp]
    \centering
    \includegraphics[width=0.5\linewidth]{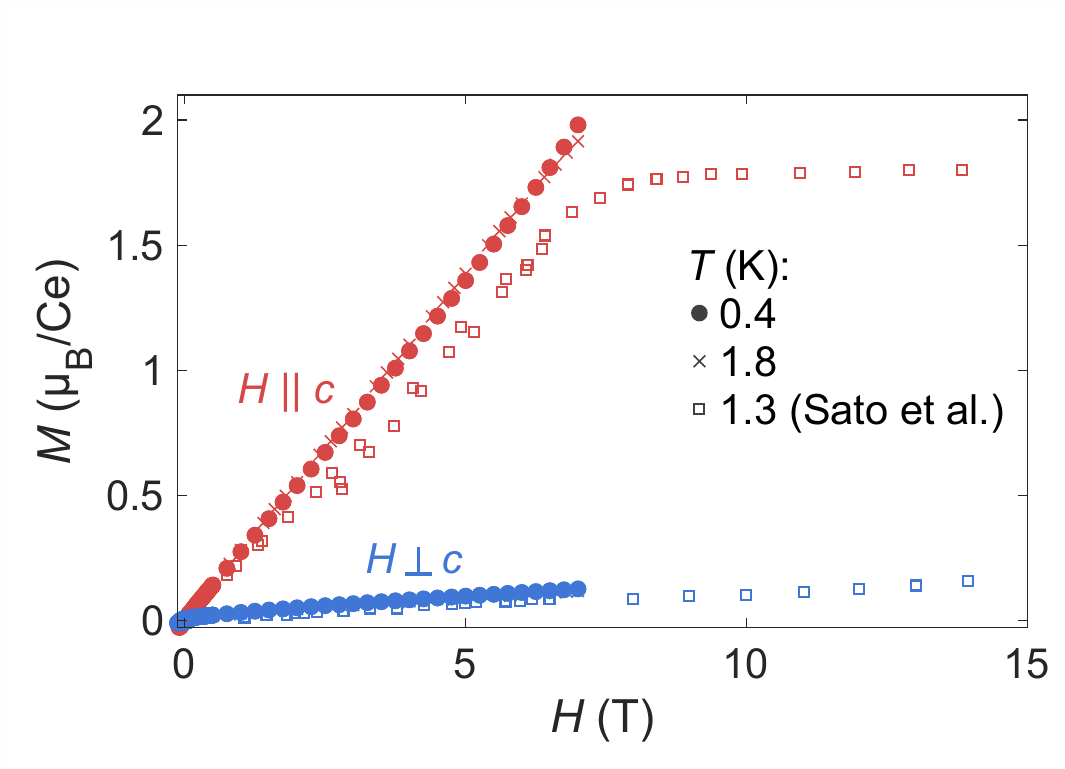}
    \caption{\textbf{Magnetization $M(H)$ at $T=0.4$~K and $T=1.8$~K.} Red symbols: $H\parallel c$; blue symbols: $H\perp c$. Filled circles: 0.4~K; crosses: 1.8~K; open circles: 1.3~K data of Ref.~\cite{Sato1988} for $H\parallel c$ and $H\perp c$.}
    \label{fig:SI_MH}
\end{figure}

The magnetization at $0.4$~K for $H\parallel c$ approaches saturation near $7$~T, the highest field measured (Fig.~\ref{fig:SI_MH}), consistent with Ref.~\cite{Sato1988}. The saturation fields calculated for the parameter sets, $6.0$--$7.6$~T, lie within the window of $7\pm1$~T used to select them (Sec.~\ref{sec:SM_models}). $M(H)$ was measured on one 8~mg single crystal at 0.4~K ($^3$He insert) and 1.8~K (MPMS3) for $H \parallel c$ and $H \perp c$; for $H \perp c$, $M$ shows no sign of saturation up to 7~T.

\subsection{Small in-plane hysteretic moment}
\label{sec:SM_chi_ab}

\begin{figure}[htbp]
    \centering
    \includegraphics[width=0.8\linewidth]{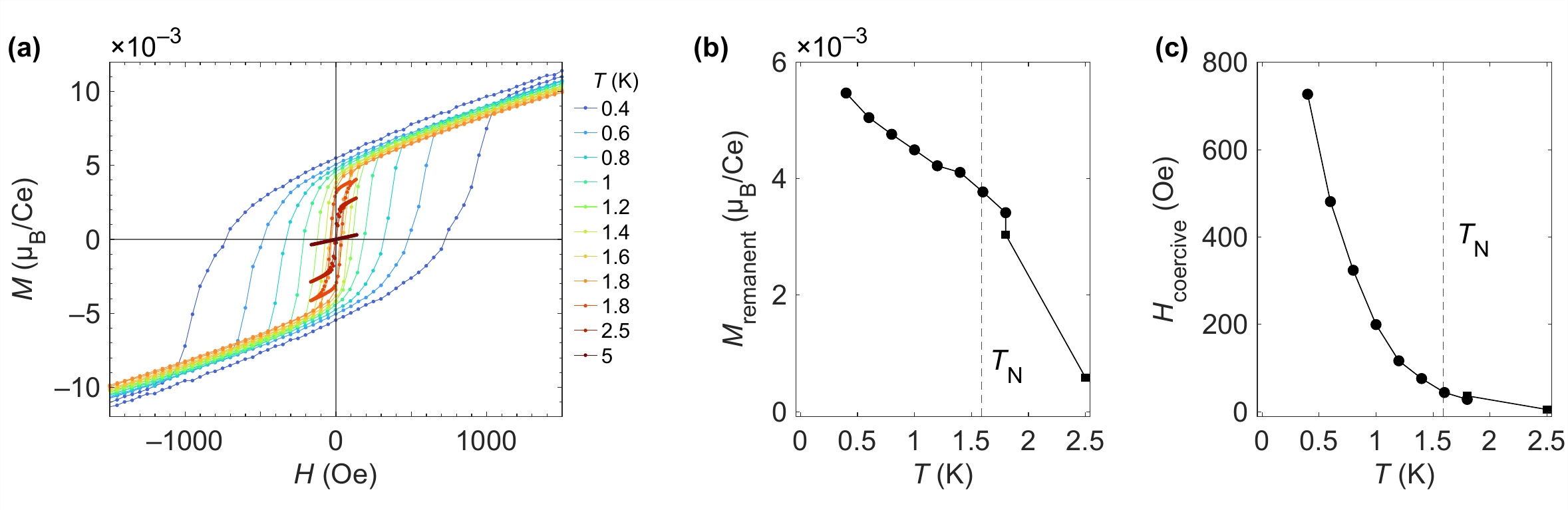}
    \caption{\textbf{In-plane magnetic hysteresis of Ce$_2$Zn$_{17}$ for $H \parallel [1,1,0]$.} All measurements were conducted on the same 8~mg single crystal as in Fig.~\ref{fig:SI_MH}.
    (a) Magnetization per Ce versus field. Loops from 0.4 to 1.8~K were measured with the $^3$He insert, and loops at 1.8, 2.5 and 5~K without it (MPMS3). Each loop is shifted along the field axis by a small offset $\Delta H$ (0.2--6.9~Oe with the $^3$He insert, 13--17~Oe without it) so that it is centered on $H = 0$; $M$ is not rescaled.
    (b) Remanent magnetization $M_{\mathrm{rem}}$ and (c) coercive field $H_c$ versus temperature, both extracted from the loops up to 2.5~K after the same $\Delta H$ shifts as in (a). $M_{\mathrm{rem}}$ and $H_c$ are determined by averaging the absolute values of the two linearly interpolated crossings at $H = 0$ and $M = 0$, respectively. Circles: $^3$He insert; squares: without it; at 1.8~K, both setups were used. Lines are guides to the eye. The dashed lines mark $T_{\mathrm N} = 1.59$~K.}
    \label{fig:SI_Minplane}
\end{figure}

The low-temperature in-plane magnetization shows only a small hysteretic moment, $\approx0.005\,\mu_{\mathrm B}$/Ce at $0.4$~K (Fig.~\ref{fig:SI_Minplane}), about one-sixth of the $g_{\perp}\mu_{\mathrm B}/2\approx0.028\,\mu_{\mathrm B}$ expected for ferromagnetic pseudospin order. It shows no anomaly at $T_{\mathrm N}$ and persists above it, so it is not associated with the transition. Data at $T = 0.4$ to 1.8~K were measured in an MPMS3 with a $^{3}$He insert; data at 1.8, 2.5, and 5~K were measured without it. A small field offset $\Delta H$ (0.2--6.9~Oe with the $^{3}$He insert, 13--17~Oe without) was subtracted from each curve so that the loops are centered at $H = 0$. The origin of this small hysteretic moment is not resolved; a minority ferromagnetic phase or defect-related moments at the level of $10^{-3}\,\mu_{\mathrm B}$/Ce would produce a comparable signal.

\subsection{Magnetic entropy}

\begin{figure}[htbp]
    \centering
    \includegraphics[width=0.8\linewidth]{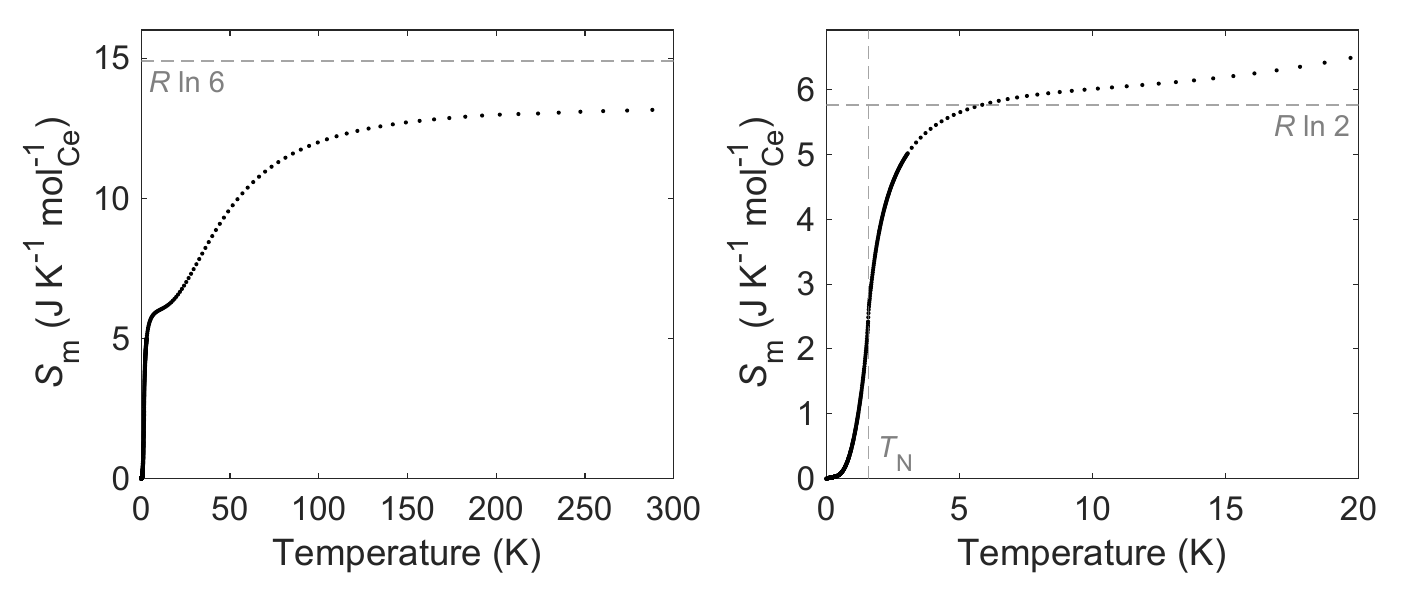}
    \caption{\textbf{Magnetic entropy of Ce$^{3+}$ in \CZn{}.} The nonmagnetic (conduction-electron and lattice) contribution is subtracted using \LZn{} (left). The right panel marks $T_{\mathrm N}$ and the recovery of $R\ln2$ at $T\approx6$~K.}
    \label{fig:SI_Entropy}
\end{figure}

The heat capacity of \LZn{}, measured from $2.5$ to $300$~K, was used to estimate the nonmagnetic (conduction-electron and lattice) contribution in two ranges. Above $3.1$~K the measured \LZn{} data were subtracted from the \CZn{} data directly; below $3.1$~K we subtracted $C_{\mathrm{nm}}=\gamma T+\beta_{\mathrm{ph}}T^3$, obtained from a linear fit of $C/T$ versus $T^{2}$ for \LZn{} between $2.5$ and $6$~K and extrapolated to lower temperatures. The magnetic entropy, obtained by integrating $C_{\mathrm{mag}}/T$ and normalizing per mole of Ce$^{3+}$, reaches $R\ln2$ near $6$~K (Fig.~\ref{fig:SI_Entropy}), as expected for the isolated ground doublet, whose excited doublets lie at $8.6$ and $15.1$~meV. Below the lowest measured temperature, $0.12$~K, $C_{\mathrm{mag}}/T$ was taken as constant, as for a metal in which the $4f$ moments may leave a residual Sommerfeld contribution. If the magnon contribution, which vanishes as $T\to0$, dominates there instead, this choice overestimates the entropy by at most $C_{\mathrm{mag}}(0.12\,\mathrm K)$, which is negligible on the scale of $R\ln2$. A substantial part of the entropy is released above $T_{\mathrm N}$, indicating strong short-range correlations. Only $\approx45\%$ of $R\ln2$ is released below $T_{\mathrm N}$.

\clearpage
\section{Neutron diffraction data analysis}
\label{sec:SM_diffraction}

\subsection{Nuclear structure and Ce position}

\begin{figure}[htbp]
    \centering
    \includegraphics[width=0.5\linewidth]{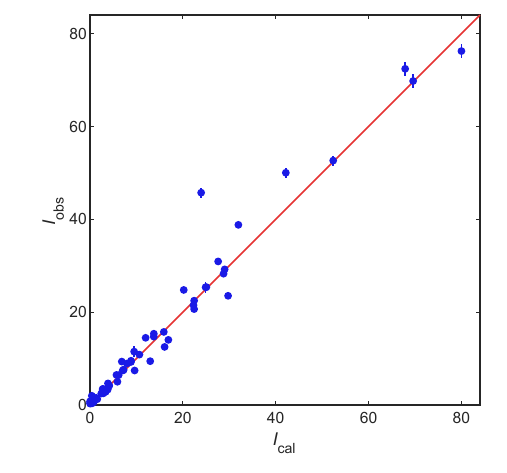}
    \caption{\textbf{Observed versus calculated integrated intensities from the nuclear structure refinement of Ce$_2$Zn$_{17}$ at $T = 3$~K}. The refinement used 63 reflections and was carried out in Mag2Pol~\cite{Qureshi2019}. The red line indicates $I_{\mathrm{obs}} = I_{\mathrm{cal}}$. The agreement factors are $R_F=7.5\%$ and $\chi^2_{\mathrm{red}}=110$.}
    \label{fig:SI_3K_nuclear}
\end{figure}

The nuclear structure at $3$~K was refined from the DEMAND data with Mag2Pol, refining the scale factor, a $\lambda/2$ correction, diagonal extinction parameters, and atomic coordinates (Fig.~\ref{fig:SI_3K_nuclear} and Table~\ref{tab:nuclear_refinement}), and an independent refinement with FullProf~\cite{RodriguezCarvajal1993} gave consistent results. The two Ce ions of the primitive cell lie at $(0,0,\pm z)$ with $z=0.336(2)$, consistent with $z=0.336$ of Ref.~\cite{Siegrist1987}. This parameter sets the relative phase $4\pi zL$ of the two ions, which determines the magnetic Bragg intensity of the candidates (Sec.~\ref{sec:SM_bound}) and the weights of the acoustic and optical modes (main-text Sec.~\ref{sec:landscape}). The refined scale factor normalizes the calculated magnetic intensities below.

\begin{table}[htbp]
  \centering
  \caption{\textbf{Atomic coordinates from the nuclear structure refinement at $T = 3$~K.} Coordinates given as fractions are fixed by site symmetry; for Zn(4) on the 18$h$ site, $y = 1 - x$. All remaining coordinates were refined. Isotropic displacement parameters $B_{\mathrm{iso}}$ were not refined and were fixed at the values reported in Ref.~\cite{Siegrist1987}.}
  \label{tab:nuclear_refinement}
  \setlength{\tabcolsep}{9pt}
  \begin{tabular}{llcccc}
    \toprule
    Atom & Site & $x$ & $y$ & $z$ & $B_{\mathrm{iso}}$ (\AA$^{2}$) \\
    \midrule
    Ce      & 6$c$  & 0         & 0         & 0.336(2)  & 0.49 \\
    Zn(1)   & 6$c$  & 0         & 0         & 0.100(2)  & 0.92 \\
    Zn(2)   & 9$d$  & 1/2       & 0         & 1/2       & 0.84 \\
    Zn(3)   & 18$f$ & 0.710(1)  & 0         & 0         & 0.79 \\
    Zn(4)   & 18$h$ & 0.4972(6) & 0.5028(6) & 0.1526(8) & 0.83 \\
    \bottomrule
  \end{tabular}
\end{table}

\subsection{Magnetic symmetry analysis}
\label{sec:SM_msg}

We enumerated the magnetic space groups (MSGs) compatible with the parent group $R\bar{3}m$ and $\mathbf{k}=0$ using MAXMAGN at the Bilbao Crystallographic Server~\cite{PerezMato2015}. The two Ce ions of the primitive cell, at $(0,0,\pm z)$, are exchanged by inversion. Since magnetic moments are axial vectors, a primed inversion ($\bar{1}'$) makes the two moments antiparallel, whereas an unprimed inversion makes them parallel. The rhombohedral MSGs allow moments only along $c$ (Table~\ref{tab:msg}), so in-plane order requires lowering the symmetry to a monoclinic subgroup, with the twofold axis along a hexagonal $a$ axis. Of the four monoclinic candidates, two are ferromagnetic ($C2/m$ and $C2'/m'$) and two are antiferromagnetic ($C2'/m$ and $C2/m'$).

\begin{table}[htbp]
\caption{\label{tab:msg}Maximal magnetic space groups of $R\bar{3}m$ for $\mathbf{k}=0$ and the moment components they allow on the Ce site, given in Belov--Neronova--Smirnova (BNS) notation, together with their corresponding primary magnetic irreducible representations (irreps). Parallel or antiparallel refers to the two Ce ions of the primitive cell. The twofold axis of the monoclinic groups is along a hexagonal $a$ axis.}
\setlength{\tabcolsep}{8pt}
\begin{tabular}{llccccc}
\hline\hline
MSG & BNS No. & Irrep & Inversion & Two Ce ions & In-plane moment & $c$-axis moment \\
\hline
$R\bar{3}'m'$ & 166.100 & $m\Gamma_1^-$ & $\bar{1}'$ & antiparallel & -- & allowed \\
$R\bar{3}m'$ & 166.101 & $m\Gamma_2^+$ & $\bar{1}$ & parallel & -- & allowed \\
$C2/m$ & 12.58 & $m\Gamma_3^+$ & $\bar{1}$ & parallel & along $a$ & -- \\
$C2'/m'$ & 12.62 & $m\Gamma_3^+$ & $\bar{1}$ & parallel & perpendicular to $a$ & allowed \\
$C2'/m$ & 12.60 & $m\Gamma_3^-$ & $\bar{1}'$ & antiparallel & along $a$ & -- \\
$C2/m'$ & 12.61 & $m\Gamma_3^-$ & $\bar{1}'$ & antiparallel & perpendicular to $a$ & allowed \\
\hline\hline
\end{tabular}
\end{table}

The absence of a net in-plane moment associated with the transition (Sec.~\ref{sec:SM_chi_ab}) selects the antiferromagnetic candidates, $C2'/m$ (moments along $a$) and $C2/m'$ (moments perpendicular to $a$). $C2'/m$ forbids a $c$-axis component; $C2/m'$ allows one, which must be small because a static $c$-axis moment would scatter with $g_\parallel\mu_{\mathrm B}/2\approx2\,\mu_{\mathrm B}$ per unit $\sigma^z$. The U(1)-symmetric XXZ Hamiltonian does not distinguish the two, and neither do the diffraction data (Sec.~\ref{sec:SM_bound2}). Each forms three domains related by the threefold axis, which are averaged in the spin-wave calculations.

\subsection{Structure factor of the $\mathbf k=0$ antiferromagnet}
\label{sec:SM_bound}

For both antiferromagnetic candidates, the two Ce ions carry antiparallel moments and scatter with relative phase $4\pi zL$. The magnetic structure factor is therefore proportional to $\sin(2\pi zL)$, independent of the in-plane moment direction, which enters only through the orientation factor. Magnetic intensity appears at nuclear positions with weight $\sin^{2}(2\pi zL)$, which vanishes at every $L=0$ reflection, is $\approx0.75$ for $L$ not a multiple of $3$, for example at $(1,0,1)$ or $(0,1,2)$, and nearly vanishes for $L=3n$. Only $L\neq0$ reflections therefore constrain the order.

\subsection{Mesh scans and the upper bound}
\label{sec:SM_bound2}

\begin{figure}[tbp]
    \centering
    \includegraphics[width=\linewidth]{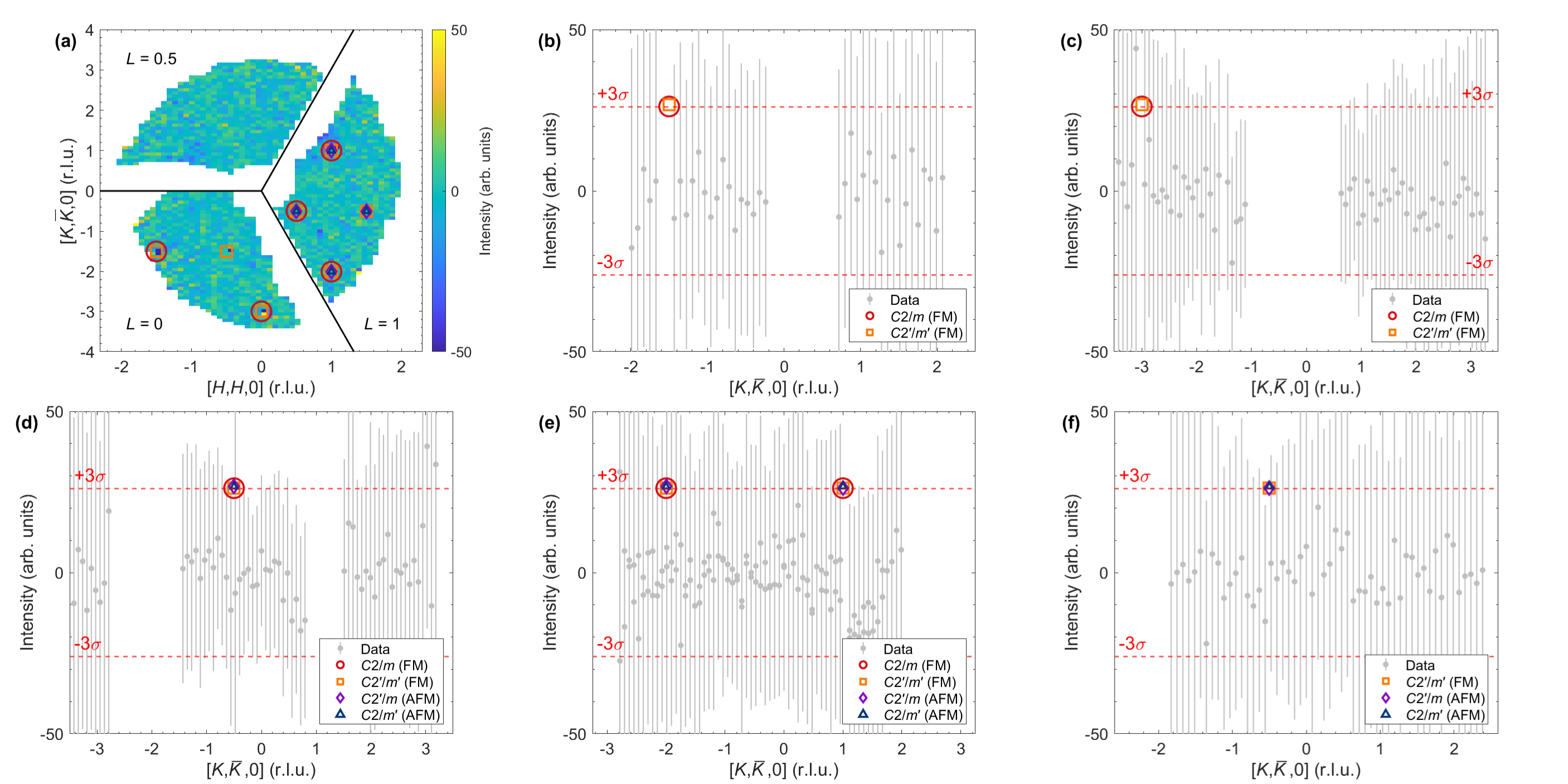}
    \caption{\textbf{Search for magnetic Bragg peaks in the DEMAND mesh scans.} (a) Subtracted mesh scans ($0.3$~K $-$ $3$~K) from DEMAND, shown along $[H,H,0]$ and $[K,\bar{K},0]$ at $L=0$, $0.5$, and $1$ in the three $120^{\circ}$ sectors. Open symbols mark the positions of reflections with nonzero calculated magnetic intensity for the ferromagnetic (FM) structures $C2/m$ (circles) and $C2'/m'$ (squares) and the antiferromagnetic (AFM) structures $C2'/m$ (diamonds) and $C2/m'$ (triangles), the MSGs in Table~\ref{tab:msg}.
    (b)--(f) One-dimensional cuts along $[K,\bar{K},0]$, taken within $\pm0.05$ of $[H,H,0]=-1.5$, $0$, $0.5$, $1$, and $1.5$, respectively. The red dashed lines mark $\pm3\sigma$, with $3\sigma\approx26$~counts, and the symbols on the $+3\sigma$ line mark the positions of the magnetic reflections of the candidate structures. For an in-plane ordered moment equal to the single-ion value, $0.03\,\mu_{\mathrm B}$, the calculated intensities, converted with the scale factor of the nuclear refinement, are at most $\approx1$~count. Intensities are shown on the count scale of the nuclear refinement. Error bars show the standard deviation of the pixel intensities within each bin; $\sigma$ for the dashed lines is the uncertainty of the binned intensities, the error bars divided by $\sqrt{N-1}$ with $N$ the number of pixels per bin. The outlying points near $K=-3$ in (c) coincide with the nuclear $(\bar{3},3,0)$ reflection and are attributed to imperfect subtraction.}
    \label{fig:SI_MagInt}
\end{figure}

Mesh scans covering the $(H,K,0)$-type planes at $L=0$, $0.5$, and $1$ were collected at $0.3$ and $3$~K and reduced with background subtraction, using $201\times201\times101$ bins along $H$, $K$, and $L$, the instrumental vanadium mask, and a detector-height offset of $-8$~mm. The subtracted scans show no intensity beyond the noise (main-text Fig.~\ref{fig:ThermodynamicProp}(e,f)). We calculated the magnetic structure factors of each candidate structure for a single domain in Mag2Pol with the Ce$^{3+}$ form factor for an ordered moment of $1\,\mu_{\mathrm B}$/Ce (Table~\ref{tab:magnetic_structure_factors}) and converted them to counts with the scale factor of the nuclear refinement. The sample contains three domains related by the threefold axis, so the intensity at each reflection is the population-weighted average of the single-domain $\lvert Q_m\rvert^{2}$ over the corresponding threefold-related reflections. The summed intensity of such a family does not depend on the domain populations, so its strongest member carries at least the family average, and a bound derived from the average holds for any population. Within the scanned planes, the strongest family is $(\bar1,1,1)$, $(1,0,1)$, and $(0,\bar1,1)$, with $\langle\lvert Q_m\rvert^{2}\rangle\approx0.52$ for both $C2'/m$ and $C2/m'$, corresponding to $\approx1.0\times10^{3}$~counts at $1\,\mu_{\mathrm B}$/Ce. Because the intensity scales as the square of the moment, the $3\sigma$ noise floor of the subtracted scans, $\approx26$~counts, with $\sigma$ the uncertainty of the binned intensities (Fig.~\ref{fig:SI_MagInt}), bounds the ordered moment to
\begin{equation}
\mu_{\perp}^{\mathrm{ord}}\lesssim0.16\,\mu_{\mathrm B}\quad(3\sigma)
\end{equation}
for either in-plane moment direction and any domain population. A second crystal, measured at $1.5$ and $3$~K, likewise showed no magnetic intensity.

For the monoclinic MSGs, the moments were constrained to the $ab$ plane, also where a $c$-axis component is symmetry allowed. The calculations cover $-3\le h,k,l\le3$, and the scale factor of the nuclear refinement at $3$~K was retained for all six configurations. Since the intensity is proportional to $\lvert Q_m\rvert^{2}$, Table~\ref{tab:magnetic_structure_factors} identifies the reflections most sensitive to each configuration. Figure~\ref{fig:SI_MagInt} shows the four monoclinic MSGs compatible with in-plane order.

\begin{table*}[tbp]
\centering
\caption{Calculated single-domain magnetic structure factor magnitudes ($Q_m$) for the six candidate magnetic configurations of Ce$_2$Zn$_{17}$ with $\mathbf{k}=(0,0,0)$, assuming an ordered moment of $1\,\mu_{\mathrm{B}}$/Ce. Columns are labeled by the magnetic irrep, the BNS number, and the parallel (FM) or antiparallel (AFM) alignment of the two Ce ions (Table~\ref{tab:msg}). Only reflections exhibiting nonzero $Q_m$ for all six configurations are included. Symmetry-equivalent reflections with identical $Q_m$ values across all six configurations are represented once. Additional reflections with nonzero $Q_m$ exist for individual configurations. Reflections are listed in ascending order of the maximum calculated $Q_m$ across all six configurations.}
\label{tab:magnetic_structure_factors}
\small
\setlength{\tabcolsep}{4pt}
\renewcommand{\arraystretch}{1.08}
\begin{tabular}{@{}rrrcccccc@{}}
\hline\hline
\multicolumn{3}{c}{Reflection} & \multicolumn{2}{c}{Rhombohedral} &
\multicolumn{4}{c}{Monoclinic} \\
\cline{1-3}\cline{4-5}\cline{6-9}
$\phantom{-}h$ & $\phantom{-}k$ & $\phantom{-}l$ &
$m\Gamma_1^{-}$ & $m\Gamma_2^{+}$ &
\multicolumn{2}{c}{$m\Gamma_3^+$} & \multicolumn{2}{c}{$m\Gamma_3^-$} \\
 & & & 166.100 & 166.101 & 12.58 & 12.62 & 12.60 & 12.61 \\
 & & & AFM & FM & FM & FM & AFM & AFM \\
\hline
$-3$ & $-2$ & $-1$ & 0.67 & 0.40 & 0.07 & 0.40 & 0.12 & 0.67 \\
$-3$ & $-3$ & $-3$ & 0.03 & 0.63 & 0.22 & 0.67 & 0.01 & 0.03 \\
$-3$ & $-2$ & $\phantom{-}2$ & 0.66 & 0.35 & 0.10 & 0.37 & 0.20 & 0.68 \\
$-3$ & $-1$ & $-2$ & 0.72 & 0.39 & 0.17 & 0.39 & 0.31 & 0.73 \\
$-3$ & $-1$ & $\phantom{-}1$ & 0.74 & 0.44 & 0.14 & 0.43 & 0.24 & 0.72 \\
$-3$ & $\phantom{-}1$ & $\phantom{-}2$ & 0.76 & 0.41 & 0.36 & 0.32 & 0.67 & 0.60 \\
$-1$ & $\phantom{-}3$ & $\phantom{-}2$ & 0.76 & 0.41 & 0.36 & 0.32 & 0.67 & 0.61 \\
$-3$ & $\phantom{-}2$ & $-2$ & 0.76 & 0.41 & 0.43 & 0.23 & 0.79 & 0.42 \\
$\phantom{-}0$ & $-2$ & $\phantom{-}2$ & 0.76 & 0.41 & 0.32 & 0.43 & 0.59 & 0.79 \\
$-2$ & $\phantom{-}0$ & $-2$ & 0.75 & 0.41 & 0.32 & 0.43 & 0.59 & 0.79 \\
$-2$ & $\phantom{-}3$ & $-2$ & 0.76 & 0.41 & 0.43 & 0.23 & 0.80 & 0.42 \\
$-3$ & $\phantom{-}0$ & $-3$ & 0.04 & 0.76 & 0.59 & 0.80 & 0.03 & 0.04 \\
$-3$ & $\phantom{-}1$ & $-1$ & 0.81 & 0.48 & 0.38 & 0.34 & 0.64 & 0.56 \\
$-3$ & $\phantom{-}2$ & $\phantom{-}1$ & 0.81 & 0.48 & 0.47 & 0.19 & 0.78 & 0.32 \\
$-2$ & $-1$ & $-1$ & 0.81 & 0.48 & 0.14 & 0.49 & 0.24 & 0.81 \\
$-1$ & $\phantom{-}3$ & $-1$ & 0.81 & 0.49 & 0.38 & 0.34 & 0.64 & 0.56 \\
$-1$ & $-2$ & $\phantom{-}1$ & 0.81 & 0.49 & 0.14 & 0.49 & 0.24 & 0.82 \\
$-1$ & $\phantom{-}0$ & $-1$ & 0.78 & 0.47 & 0.37 & 0.50 & 0.61 & 0.82 \\
$-2$ & $-1$ & $\phantom{-}2$ & 0.76 & 0.41 & 0.20 & 0.44 & 0.37 & 0.82 \\
$-2$ & $\phantom{-}0$ & $\phantom{-}1$ & 0.83 & 0.50 & 0.29 & 0.46 & 0.49 & 0.76 \\
$\phantom{-}0$ & $-1$ & $\phantom{-}1$ & 0.79 & 0.47 & 0.37 & 0.50 & 0.61 & 0.83 \\
$\phantom{-}0$ & $-2$ & $-1$ & 0.84 & 0.50 & 0.29 & 0.46 & 0.49 & 0.77 \\
$-2$ & $-2$ & $-3$ & 0.04 & 0.75 & 0.39 & 0.84 & 0.02 & 0.04 \\
$-2$ & $\phantom{-}2$ & $-1$ & 0.84 & 0.50 & 0.52 & 0.15 & 0.87 & 0.25 \\
$-2$ & $\phantom{-}2$ & $\phantom{-}2$ & 0.76 & 0.41 & 0.47 & 0.24 & 0.87 & 0.45 \\
$\phantom{-}0$ & $-1$ & $-2$ & 0.60 & 0.32 & 0.41 & 0.47 & 0.76 & 0.87 \\
$-1$ & $\phantom{-}0$ & $\phantom{-}2$ & 0.59 & 0.32 & 0.41 & 0.47 & 0.76 & 0.87 \\
$-3$ & $\phantom{-}3$ & $-3$ & 0.04 & 0.76 & 0.88 & 0.45 & 0.04 & 0.02 \\
$-1$ & $\phantom{-}1$ & $\phantom{-}1$ & 0.79 & 0.47 & 0.55 & 0.28 & 0.90 & 0.47 \\
$-1$ & $\phantom{-}1$ & $-2$ & 0.60 & 0.32 & 0.49 & 0.38 & 0.90 & 0.71 \\
$-2$ & $\phantom{-}1$ & $-3$ & 0.03 & 0.69 & 0.91 & 0.78 & 0.04 & 0.04 \\
$-1$ & $-1$ & $-3$ & 0.03 & 0.68 & 0.70 & 0.98 & 0.03 & 0.05 \\
\hline\hline
\end{tabular}
\end{table*}

To compare the different $L$ slices in a single map (Fig.~\ref{fig:SI_MagInt}(a)), we used the threefold symmetry of $R\bar{3}m$ to place each slice in a separate region. The slices were projected onto different, symmetry-equivalent in-plane axes: $[-2H,H,0]$ and $[0,-K,0]$ for $L=0$, $[K,-2K,0]$ and $[H,0,0]$ for $L=0.5$, and $[H,H,0]$ and $[-H,H,0]$ for $L=1$. These sets of axes are related by the threefold rotation about $\mathbf{c}$. For consistency with the other figures, the map is labeled with the $[H,H,0]$ and $[K,\bar{K},0]$ axes. Because $(h,k,l)$ and $(k,h,\bar{l})$ are equivalent in $R\bar{3}m$, this labeling corresponds to reversing the sign of $L$ relative to the measured value. A position $(H,K)$ in the slice measured at $L$ therefore corresponds to the reflection $(H+K,\,H-K,\,-L)$.

\clearpage
\section{Fitting of crystal electric field (CEF) spectra}

The CEF excitations were fitted with the CrystalField package of Mantid~\cite{Arnold2014} for Ce$^{3+}$ ($J = 5/2$) in $C_{3v}$ symmetry, $H_{\mathrm{CEF}} = B_2^0 O_2^0 + B_4^0 O_4^0 + B_4^3 O_4^3$. Energy cuts from SEQUOIA ($E_i = 30$~meV), integrated over $Q\le2$~\AA$^{-1}$ to avoid the phonon contribution at higher $Q$, at 7, 50, 100, 200 and 300~K were fitted simultaneously over 2.025--23.925~meV (734 points; elastic line excluded), with one set of Stevens parameters and Lorentzian line shapes. Peak positions and relative intensities follow from the CEF eigenstates and their thermal populations; each temperature has its own scale factor, background and widths. The widths of energy-gain peaks were tied to their energy-loss partners, and zero-intensity peaks were fixed. The 7~K quasielastic width was fixed at $0.2$~meV. Fixing it at the instrumental resolution ($0.955$~meV) instead drives the background negative, because a Lorentzian of that width has much longer tails than the Gaussian resolution function and extends far into the fitted range. Left free, the width refines to $0.217$~meV with nearly identical CEF parameters (Table~\ref{tab:cef_fitting_results}, ``7~K QE width free''), so the reference fit keeps the fixed value, which removes one unnecessary parameter.

Each fit was started from 11 sets of Stevens parameters based on those of Sato \textit{et al.}~\cite{Sato1988} ($B_2^0=-9.7$~K, $B_4^0=0.1$~K, $B_4^3=10.8$~K, i.e., $-0.836$, $0.0086$, and $0.931$~meV). An initial fit of our data started from the published values gave $B_2^0=-0.8092$, $B_4^0=0.004276$, and $B_4^3=0.1964$~meV; the 11 starts are these refined values, the same values with one parameter scaled, and the results of earlier fits that had themselves started from the refined values. Overall, the starting parameters lie within $-10$ to $0$\,\% ($B_2^0$), $-2$ to $+41$\,\% ($B_4^0$), and $-50$ to $+82$\,\% ($B_4^3$) of the refined values, that is, 3--13\,\%, 30--51\,\%, and 62--90\,\% smaller in magnitude than the published parameters~\cite{Sato1988}. The 11 starts converge to several distinct solutions. Four of them, including the refined values, reach the same solution, which has the lowest $\chi^2$ among the solutions whose peak widths are all positive and no larger than $30$~meV, and we take it as the reference fit. Solutions with wider peaks were discarded, because a width comparable to the fitted energy range flattens the peak and effectively removes it from the fit. The reference fit gives $B_2^0=-0.7864$, $B_4^0=0.004679$, and $B_4^3=0.2300$~meV ($-9.13$, $0.0543$, and $2.67$~K).

\begin{figure}[htbp]
    \centering
    \includegraphics[width=\linewidth]{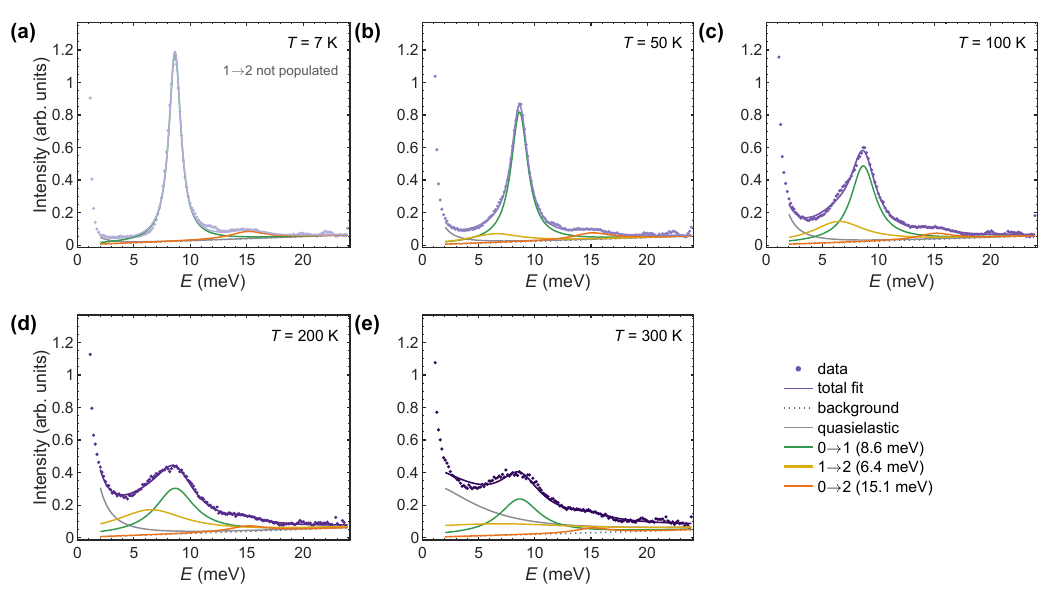}
    \caption{\textbf{Crystal-field fit of Ce$_2$Zn$_{17}$ at all five temperatures.} Energy cuts measured on SEQUOIA ($E_i = 30$~meV), integrated over $Q\le2$~\AA$^{-1}$ to avoid the phonon contribution at higher $Q$, at (a) 7, (b) 50, (c) 100, (d) 200 and (e) 300~K (points), with the reference fit (solid line in the color of each temperature; Table~\ref{tab:cef_fitting_results}). The fitted components are drawn on top of the background $A_1E$ (dotted): the quasielastic line (gray) and the transitions $0\to1$ (8.6~meV, green), $1\to2$ ($\sim6.4$~meV, gold) and $0\to2$ (15.1~meV, orange), all Lorentzian. Peak positions and relative intensities follow from one set of Stevens parameters and the thermal populations at each temperature. The data include the elastic line; the fit covers $E \ge 2$~meV. At 7~K the first excited doublet is not populated, so there is no $1\to2$ component. All panels share the same intensity scale, so the decrease of the $0\to1$ peak and the growth of the $1\to2$ peak with temperature can be compared directly.}
    \label{fig:SI_CEF}
\end{figure}

The background was chosen by testing alternatives with the same constraints. A flat background required unphysical widths at every attempt (a negative 7~K quasielastic width, or the 50~K $0\to2$ peak broadened out of the fit), also when only $E \ge 4$~meV was fitted or the quasielastic width was fixed at the resolution (0.955~meV); a linear background with a free offset gave negative offsets at 7--200~K; and including the elastic line with a Gaussian made the fit worse. A background rising linearly from zero, $A_1E$, has one parameter per temperature like the flat background, gives physical widths at all temperatures and a much lower $\chi^2$ for the same data and number of parameters (49\,186 versus 88\,921). The fit components are shown in Fig.~\ref{fig:SI_CEF}.

Here $\chi^2=\sum_i[(y_i-f_i)/\sigma_i]^2$ over all points, with $\sigma_i$ the statistical uncertainties. The reference fit has $\chi^2_\nu=70.3$ ($N-p=700$), well above 1, since the uncertainties are statistical only and the model does not capture every systematic feature of the data. The quoted uncertainties are therefore systematic and are obtained from the spread over all physically acceptable fits, which include the next-best solution of the reference setup and variants with the $7$~K quasielastic width free or $B_4^3$ fixed (Table~\ref{tab:cef_fitting_results}). The constrained fits with $B_4^3$ fixed reach a lower $\chi^2$ than the reference fit, so the reference fit is the lowest solution found from the 11 unconstrained starts rather than the global minimum. These fits are included in the quoted ranges. For each quantity, the error bar is the largest deviation of any acceptable fit from the reference value, a conservative symmetric bound on ranges that are themselves asymmetric: $\alpha=0.989(3)$ (range 0.987--0.992), $\beta=0.146(19)$ (0.127--0.161), $g_\parallel=4.18(3)$ (4.15--4.20), $g_\perp=0.055(14)$ (0.041--0.067), $\mu_c=2.09(1)\,\mu_{\mathrm B}$ (2.08--2.10), and $\mu_{ab}=0.028(7)\,\mu_{\mathrm B}$ (0.021--0.033).

\begin{table}[ht]
\centering
\caption{Physically acceptable CEF fits (734 points, background $A_1E$). $p$: free parameters. The main text reports the reference fit, with a systematic error bar equal to the largest deviation from it in each column.}
\label{tab:cef_fitting_results}
\small\setlength{\tabcolsep}{4pt}
\begin{tabular}{@{}lcccccccc@{}}
\toprule
Fit & $p$ & $\chi^2$ & $\alpha$ & $\beta$ & $g_\parallel$ & $g_\perp$ & $\mu_c$ ($\mu_B$) & $\mu_{ab}$ ($\mu_B$) \\
\midrule
\textbf{Reference fit}     & 34 & 49\,186 & 0.989 & 0.146 & 4.18 & 0.055 & 2.09 & 0.028 \\
Next-best solution         & 34 & 51\,674 & 0.987 & 0.161 & 4.15 & 0.067 & 2.08 & 0.033 \\
7~K QE width free          & 35 & 49\,059 & 0.989 & 0.148 & 4.17 & 0.056 & 2.09 & 0.028 \\
$B_4^3$ fixed at 0.200~meV & 33 & 46\,372 & 0.992 & 0.127 & 4.20 & 0.041 & 2.10 & 0.021 \\
$B_4^3$ fixed at 0.205~meV & 33 & 46\,130 & 0.992 & 0.130 & 4.20 & 0.043 & 2.10 & 0.022 \\
\bottomrule
\end{tabular}
\end{table}

\clearpage
\section{Inelastic neutron scattering: Brillouin zone, integration ranges, and temperature dependence}
\label{sec:SM_INS}

\subsection{Brillouin zone and labels of high-symmetry points}

\begin{figure}[!h]
\centering
\includegraphics[width=0.4\linewidth]{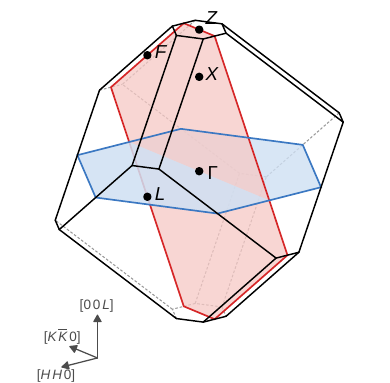}
\caption{\textbf{Brillouin zone of the majority twin of \CZn{}.} The $(K,\bar K,L)$ plane (red) and the $(H,K,0)$ plane (blue) pass through $\Gamma$. Dashed lines are edges on the far side of the zone, and the arrows give the $[H,H,0]$, $[K,\bar K,0]$, and $[0,0,L]$ directions. Points mark the high-symmetry positions of Table~\ref{tab:hsp}. The zone of the minority twin follows by $L\rightarrow -L$.}
\label{fig:BZ3D}
\end{figure}

\CZn{} crystallizes in the rhombohedral space group $R\bar{3}m$. We index wavevectors in the hexagonal setting, $\mathbf Q=(H,K,L)$ in reciprocal lattice units, with $a=9.0907$~\AA{} and $c=13.2847$~\AA{}. The corresponding rhombohedral angle is $\alpha=82.9^\circ<90^\circ$, so the Brillouin zone is the fourteen-faced polyhedron of the RHL$_1$ type~\cite{Setyawan2010}, shown in Fig.~\ref{fig:BZ3D} for the majority twin. Its faces are centered at $Z$, at the midpoints toward the six reciprocal lattice vectors of the $(1,\bar1,\bar1)$ type ($L$ points), and at the midpoints toward the six vectors of the $(1,\bar1,2)$ type ($F$ points).

\begin{table}[h]
\caption{High-symmetry points of the majority twin, with representative coordinates in the $(K,\bar K,L)$ plane in hexagonal reciprocal lattice units. The points of the minority twin follow by $L\rightarrow -L$.}
\label{tab:hsp}
\begin{ruledtabular}
\begin{tabular}{ccl}
Point & $\mathbf Q_0$ & Location \\
\hline
$\Gamma$ & $(0,0,0)$ & zone center \\
$Z$ & $(0,0,\tfrac32)$ & face center, toward $(0,0,3)$ \\
$L$ & $(\tfrac12,\bar{\tfrac12},\bar{\tfrac12})$ & face center, toward $(1,\bar1,\bar1)$ \\
$F$ & $(\tfrac12,\bar{\tfrac12},1)$ & face center, toward $(1,\bar1,2)$ \\
$X$ & $(0,0,1)$ & on the $\Gamma$--$Z$ line, inside the zone \\
\end{tabular}
\end{ruledtabular}
\end{table}

\begin{table}[h]
\caption{Labels of the wavevectors marked in Fig.~\ref{fig:H0L}(f) and Fig.~\ref{fig:HK0}, with the reciprocal lattice vector $\mathbf G$ of each twin that maps $\mathbf Q$ onto the corresponding point of Table~\ref{tab:hsp}, or onto its image under $L\rightarrow -L$ for the minority twin ($-$ indicates that $\mathbf Q-\mathbf G$ equals the inverse of that point). A dash indicates that $\mathbf Q$ is not a labeled point in that twin.}
\label{tab:path}
\begin{ruledtabular}
\begin{tabular}{ccc}
$\mathbf Q$ & Majority twin, $\mathbf G$ & Minority twin, $\mathbf G$ \\
\hline
$(\tfrac32,\bar{\tfrac32},\tfrac32)$ & $L$, $(1,\bar1,2)$ & $L$, $(1,\bar1,1)$ \\
$(\tfrac32,\bar{\tfrac32},0)$ & $F$, $(1,\bar1,\bar1)$ & $F$, $(1,\bar1,1)$ \\
$(1,\bar1,\bar1)$ & $\Gamma$, $(1,\bar1,\bar1)$ & $-X$, $(1,\bar1,\bar2)$ \\
$(1,\bar1,\bar{\tfrac12})$ & -- & $Z$, $(1,\bar1,1)$ \\
$(1,\bar1,0)$ & $X$, $(1,\bar1,\bar1)$ & $X$, $(1,\bar1,1)$ \\
$(1,\bar1,\tfrac12)$ & $Z$, $(1,\bar1,\bar1)$ & -- \\
$(\tfrac12,\bar{\tfrac12},\bar1)$ & -- & $F$, $(0,0,0)$ \\
$(0,0,\bar1)$ & $-X$, $(0,0,0)$ & $X$, $(0,0,0)$ \\
$(\bar{\tfrac12},\tfrac12,\bar1)$ & $F$, $(\bar1,1,\bar2)$ & -- \\
\hline
$(1,1,0)$ & $\Gamma$, $(1,1,0)$ & $\Gamma$, $(1,1,0)$ \\
$(\tfrac12,\tfrac12,0)$ & $F$, $(0,1,\bar1)$ & $F$, $(0,1,1)$ \\
$(1,0,0)$ & $-X$, $(1,0,1)$ & $-X$, $(1,0,\bar1)$ \\
\end{tabular}
\end{ruledtabular}
\end{table}

The sample contains two twin domains in the obverse and reverse settings. The reciprocal lattice of the majority twin consists of the vectors $\mathbf G=(h,k,l)$ with $-h+k+l=3n$, and that of the minority twin of the vectors with $h-k+l=3n$. The two lattices, and therefore the two zones, are related by $L\rightarrow -L$. The zone and the labels of the minority twin thus follow from Fig.~\ref{fig:BZ3D} and Table~\ref{tab:hsp} by reversing the sign of $L$. Within the $(H,K,0)$ plane the zone boundaries of the two twins coincide, whereas within the $(K,\bar K,L)$ plane they are mirror images of each other.

Table~\ref{tab:hsp} lists the high-symmetry points used in this work, with representative coordinates in the $(K,\bar K,L)$ plane. $X$ denotes the point $(0,0,1)$ on the $\Gamma$--$Z$ line, two-thirds of the way from $\Gamma$ to $Z$. Unlike $Z$, $L$, and $F$, it lies inside the zone rather than on its boundary. A wavevector $\mathbf Q$ carries the label of a listed point $\mathbf Q_0$ when $\mathbf Q-\mathbf G$ equals $\mathbf Q_0$ up to an operation of the point group $\bar3m$, which includes inversion, for some $\mathbf G$ in the reciprocal lattice of the twin under consideration. Because the two twins have different reciprocal lattices, the same $\mathbf Q$ generally carries different labels in the two twins. This is why Fig.~\ref{fig:H0L}(f) carries separate rows of labels for the majority and minority twins. Table~\ref{tab:path} gives the translation for every labeled point in Fig.~\ref{fig:H0L}(f) and in the $(H,K,0)$ plane of Fig.~\ref{fig:HK0}.

\subsection{Integration ranges}

Table~\ref{tab:SM_ranges} lists the energy windows and momentum integration widths of the maps and cuts in the main-text figures.

\begin{table}[htbp]
\caption{\label{tab:SM_ranges}Integration ranges of the maps and cuts. Perp.\ width is the full integration width normal to the scattering plane. Int.\ widths 1 and 2 are the nominal full integration widths within the scattering plane, each followed by the direction of integration; $\perp$ path denotes the direction perpendicular to the plotted path. Dashes mark quantities that are plotted rather than integrated. Energy windows for Figs.~3, 4, 6(d), and 6(e) are the exact edges of the 0.03~meV bins included; the figure labels and captions give the nominal windows.}
\footnotesize
\setlength{\tabcolsep}{3pt}
\begin{ruledtabular}
\begin{tabular}{llllllll}
Figure & Instrument & Plane & $T$ (K) & Energy window & Perp.\ width & Int.\ width 1 & Int.\ width 2 \\
 & & & & (meV) & (\AA$^{-1}$) & (\AA$^{-1}$) & (\AA$^{-1}$) \\
\hline
Main Fig.~3(b--e) & HYSPEC & $(H,K,0)$ & 0.3 & 0.11–0.20, 0.20–0.35, & 0.213 & -- & -- \\
 & & & & 0.35–0.50, 0.50–0.71 & & & \\
Main Fig.~3(f) & HYSPEC & $(H,K,0)$ & 0.3 & -- & 0.213 & 0.08, $\perp$ path & -- \\
Main Fig.~3(h,i) & HYSPEC & \KKL & 0.3 & -- & 0.276 & 0.095, $[0,0,L]$ & -- \\
Main Fig.~3(j) & HYSPEC & $(H,K,0)$ & 0.3 & -- & 0.213 & 0.04, $[H,H,0]$ & 0.08, $[K,\bar{K},0]$ \\
Main Fig.~3(k) & HYSPEC & $(H,K,0)$ & 0.3 & -- & 0.213 & 0.08, $[H,H,0]$ & 0.04, $[K,\bar{K},0]$ \\
Main Fig.~3(m) & HYSPEC & $(H,K,0)$ & 0.3 & -- & 0.213 & 0.06, $[H,H,0]$ & 0.06, $[K,\bar{K},0]$ \\
Main Fig.~4(b--e) & HYSPEC & \KKL & 0.3 & 0.11–0.20, 0.20–0.35, & 0.213 & -- & -- \\
 & & & & 0.35–0.50, 0.50–0.71 & & & \\
Main Fig.~4(f) & HYSPEC & \KKL & 0.3 & -- & 0.213 & 0.08, $\perp$ path & -- \\
Main Fig.~4(g) & HYSPEC & \KKL & 0.3 & 0.11–0.20 & 0.213 & 0.06, $[0,0,L]$ & -- \\
Main Fig.~4(h) & HYSPEC & \KKL & 0.3 & 0.11–0.20 & 0.213 & 0.06, $[K,\bar{K},0]$ & -- \\
Main Fig.~4(i,j) & HYSPEC & \KKL & 0.3 & -- & 0.213 & 0.06, $[K,\bar{K},0]$ & 0.06, $[0,0,L]$ \\
Main Fig.~5(a) & HYSPEC & \KKL & 0.3 & -- & 0.276 & 0.095, $[0,0,L]$ & -- \\
Main Fig.~5(b) & HYSPEC & $(H,K,0)$ & 0.3 & -- & 0.095 & 0.138, $[H,H,0]$ & -- \\
Main Fig.~5(c) & HYSPEC & $(H,K,0)$ & 0.3 & -- & 0.095 & 0.080, $[K,\bar{K},0]$ & -- \\
Main Fig.~5(d) & HYSPEC & \KKL & 0.3 & -- & 0.276 & 0.160, $[K,\bar{K},0]$ & -- \\
Main Fig.~5(e) & HYSPEC & \KKL & 0.3 & -- & 0.276 & 0.095, $[0,0,L]$ & -- \\
Main Fig.~5(f) & HYSPEC & \KKL & 0.3 & -- & 0.276 & 0.095, $[0,0,L]$ & -- \\
Main Fig.~5(g) & HYSPEC & \KKL & 0.3 & -- & 0.276 & 0.095, $[0,0,L]$ & -- \\
Main Fig.~5(h) & HYSPEC & \KKL & 0.3 & -- & 0.276 & 0.160, $[K,\bar{K},0]$ & -- \\
Main Fig.~6(d) & HYSPEC & \KKL & 0.3 & 0.11--0.20 & 0.213 & -- & -- \\
Main Fig.~6(e) & HYSPEC & tilted & \Tbase & 0.11--0.20 & 0.212 & -- & -- \\
Main Fig.~6(f) & MACS & $(H,K,0)$ & 1.8 $-$ 8 & elastic (FWHM 0.35) & 0.37 & -- & -- \\
\end{tabular}
\end{ruledtabular}
\end{table}

\subsection{Temperature dependence}

\begin{figure}[htbp]
    \centering
    \includegraphics[width=\linewidth]{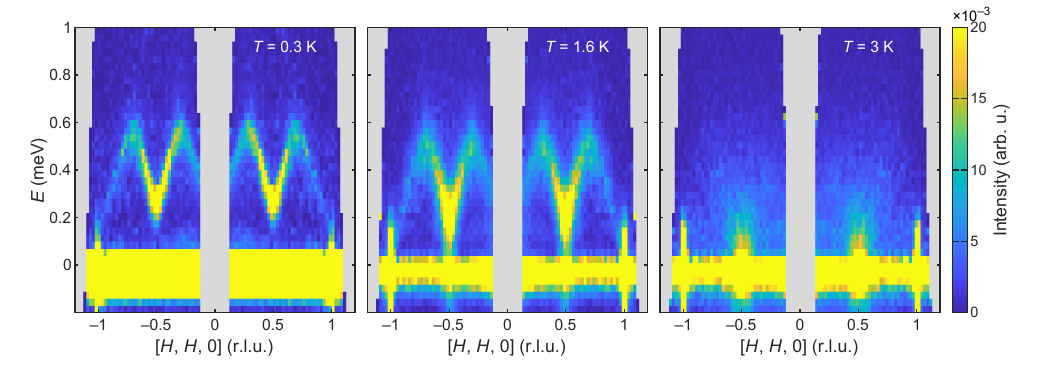}
    \caption{\textbf{Temperature dependence of the excitations.} Spectra along $[H,H,0]$ at $0.3$~K (left), a nominal $\Tbase$~K (center; sensor reading $1.59$--$1.60$~K), and $3$~K (right). The center and right panels come from the tilted-plane experiment, measured in an orange cryostat without the $^{3}$He insert at its base temperature, and the left panel was measured with the $^{3}$He insert. Well-defined, though softened, spin waves at $1.6$~K show that this measurement lies in the ordered state, whereas at $3$~K they give way to broad quasielastic scattering. The difference in elastic intensity reflects the different cryostat backgrounds.}
    \label{fig:SI_Tdep}
\end{figure}

On warming, the dispersive modes soften and give way to diffuse scattering above $T_{\mathrm N}$ (Fig.~\ref{fig:SI_Tdep}). At $0.3$~K (left panel), the excitations have a bandwidth of approximately $0.6$~meV and a lowest energy of $\approx0.26$~meV at $F=(\tfrac12,\tfrac12,0)$. At \Tbase~K, close to $T_{\mathrm N}$ (center panel), the low-energy minima extend toward the elastic line, nearly closing the gap, and the spin waves broaden. At $3$~K (right panel), the dispersive modes are no longer distinguishable, and only diffuse paramagnetic scattering remains.

\clearpage
\section{Structural twins}
\label{sec:SM_twins}

The obverse and reverse settings of $R\bar3m$, with nuclear reflections at $-h+k+l=3n$ and $h-k+l=3n$, are related by a twofold rotation about $c$, $(h,k,l)\to(-h,-k,l)$, equivalent with Friedel symmetry to $(h,k,l)\to(h,k,-l)$. A crystal containing both therefore superposes two copies of the spectrum related by $L\to-L$. The $(H,K,0)$ plane and all other $L=0$ data are free of twin effects. With $S(\mathbf Q,\omega)=S(-\mathbf Q,\omega)$ within one twin and $p$ the volume fraction of the majority twin, the intensity in the \KKL{} plane is
\begin{equation}
m(K,L,\omega)=p\,S(K,L,\omega)+(1-p)\,S(K,-L,\omega).
\label{eq:twinmix}
\end{equation}
In the \KKL{} plane, the only symmetrization that preserves the twin information is $\mathbf Q\to-\mathbf Q$, which was applied to the volume used throughout. Symmetrizing $K\to-K$ at fixed $L$ would erase it. We determined $p$ in two ways from the \KKL{} volume at $0.3$~K (Table~\ref{tab:twin}).

\textit{Twin-specific Bragg reflections.}---Pairs of nuclear reflections $(K,\bar K,\pm L)$ allowed for only one twin each share $|F|^{2}$, $|\mathbf Q|$, and the Lorentz and Debye--Waller factors, so their intensity ratio is $p/(1-p)$ in the absence of extinction. The volume covers both members of two pairs, whose Friedel partners $(\bar K,K,\bar L)$ are averaged in the symmetrized volume. The strong pair $(1,\bar1,\bar1)/(1,\bar1,1)$ gives $p=0.602(1)$. Because extinction, and possibly detector saturation, reduce the stronger member more, this value is a lower bound. The weak pair $(1,\bar1,2)/(1,\bar1,\bar2)$ gives $p=0.215(4)$, so its minority-twin reflection is the stronger one, opposite to the strong pair. Twinning alone requires every pair to give the same ratio, so a further contribution must be present. A stacking-fault origin is unlikely, because no diffuse rods are visible along $(1,\bar1,L)$. Weak reflections, although least affected by extinction, are the most sensitive to additive contributions of roughly fixed size, such as multiple scattering or scattering from a minor additional component. We therefore do not use the weak pair.

\textit{Soft-mode intensities.}---At $0.12$--$0.22$~meV, the majority-twin minima at $\mathbf q^{*}$ carry intensity, whereas at the mirror positions $(K,\bar K,-L)$ the majority-twin band lies above this window, so the intensity there comes mainly from the minority twin. Let $m_\pm$ be the integrated intensities at $\pm L$, and $b$ the intensity that a single twin gives in this window at the mirror position, relative to that at its own minimum. Then $m_+/m_-=[p+(1-p)b]/[pb+(1-p)]$. Because the band at the mirror position lies near $0.3$--$0.4$~meV (main-text Fig.~\ref{fig:H0L}(i)), $b$ is small. LSWT for model A$'$ gives $b=0.0001$--$0.039$, which shifts $p$ by at most $0.02$. Including this correction, the minima at $K=\pm\tfrac23$, $\pm\tfrac43$, and $\pm\tfrac53$ give $p=0.71(1)$, $0.68(1)$, and $0.73(2)$, respectively.

We take the mean of the three soft-mode values, $p=0.71\pm0.02$, as the twin fraction. It is consistent with the lower bound from the strong Bragg pair, $p\ge0.60$. With $b=0.0001$--$0.039$, it predicts an intensity ratio of $2.3$--$2.4$ between the minima at $\pm L_0$ ($2.1$--$2.7$ within the uncertainty of $p$), consistent with the measured $2.1(4)$--$2.6(3)$ (main-text Sec.~\ref{sec:landscape}).

\begin{table}[htbp]
\caption{\label{tab:twin}Twin fraction $p$ from the \KKL{} volume at $0.3$~K. Positions are in the \KKL{} setting; the first member of each pair belongs to the majority twin. All values are from the $\mathbf Q\to-\mathbf Q$-symmetrized volume.}
\begin{ruledtabular}
\begin{tabular}{lcc}
Method & Positions & $p$ \\
\hline
Bragg, strong pair & $(1,\bar1,\bar1)$ / $(1,\bar1,1)$ & $0.602(1)$ (lower bound) \\
Bragg, weak pair & $(1,\bar1,2)$ / $(1,\bar1,\bar2)$ & $0.215(4)$ (not used) \\
Soft modes, $0.12$--$0.22$~meV & $\pm(\tfrac23,\bar{\tfrac23},0.67)$ & $0.71(1)$ \\
Soft modes, $0.12$--$0.22$~meV & $\pm(\tfrac43,\bar{\tfrac43},0.33)$ & $0.68(1)$ \\
Soft modes, $0.12$--$0.22$~meV & $\pm(\tfrac53,\bar{\tfrac53},\bar{0.33})$ & $0.73(2)$ \\
\hline
Average of soft modes & & $0.71\pm0.02$ (s.d.)
\end{tabular}
\end{ruledtabular}
\end{table}

\clearpage
\section{Parameter sets and saturation field}
\label{sec:SM_models}

Table~\ref{tab:SM_models} lists models A and A$'$ and four further parameter sets of the seven-parameter XXZ model that reproduce the dispersion comparably well. Fits were accepted if they reproduced the held-out cuts (Fig.~\ref{fig:INS_Modeling}(e,h) of the main text) with an rms deviation of at most $0.11$~meV, had a classical saturation field within $7\pm1$~T, consistent with the measured saturation (Fig.~\ref{fig:SI_MH}), and stayed stable on an extended probe that includes small $q$ near $\Gamma$. Of the nine survivors, model 1 has the lowest $\chi^{2}$, and models 2--4 were added by farthest-point selection in coupling space. Model~2 has $J_{p2}=0$ and places the soft mode at $\mathbf q^{*}$ at $0.32$~meV, well above the measured $0.18$~meV, whereas the other sets give $0.16$--$0.23$~meV. All sets share a large anisotropy on $J_{p1}$ and $J_2/J_1=0.198$--$0.203$.

\begin{table}[htbp]
\caption{\label{tab:SM_models}Parameter sets of the seven-parameter XXZ model (meV). In Sunny, $J_{p1}$ is entered as $J\,\mathbb 1+J_{\mathrm{ani}}\,\mathrm{diag}(-\tfrac12,-\tfrac12,1)$, so that $J_{p1}=J-J_{\mathrm{ani}}/2$ and $\Delta_{p1}J_{p1}=J+J_{\mathrm{ani}}$. Energies are LSWT energies of the lowest mode of the majority twin;  $H_{\mathrm{sat}}^{c}$ is the $c$-axis saturation field, Eq.~(\ref{eq:hsat}), with $g_\parallel=4.18$. The in-plane stiffness is the curvature $\kappa_{ab}$ of the lowest classical eigenvalue at $\mathbf k=0$ divided by $\tfrac34a_0^2J_1$, its value from $J_1$ alone.}
\begin{ruledtabular}
\begin{tabular}{lcccccc}
 & A & A$'$ & 1 & 2 & 3 & 4 \\
\hline
$J_{p1}$ & $-0.3665$ & $-0.3459$ & $-0.3546$ & $-0.2455$ & $-0.2925$ & $-0.2753$ \\
$\Delta_{p1}J_{p1}$ & $-0.6086$ & $-0.6065$ & $-0.6084$ & $-0.5017$ & $-0.5422$ & $-0.5259$ \\
$J_{1}$ & $0.6591$ & $0.7265$ & $0.655$ & $0.585$ & $0.612$ & $0.616$ \\
$J_{c1}$ & $0.0189$ & $0.0378$ & $0.017$ & $0.024$ & $0.020$ & $0.021$ \\
$J_{c2}$ & $-0.0906$ & $-0.0819$ & $-0.091$ & $-0.080$ & $-0.080$ & $-0.077$ \\
$J_{p2}$ & $0.0472$ & $0.0215$ & $0.049$ & $0$ & $0.042$ & $0.044$ \\
$J_{2}$ & $0.1309$ & $0.1439$ & $0.131$ & $0.119$ & $0.123$ & $0.125$ \\
Sunny $J$ ($J_{p1}$ bond) & $-0.447$ & $-0.433$ & $-0.439$ & $-0.331$ & $-0.376$ & $-0.359$ \\
Sunny $J_{\mathrm{ani}}$ ($J_{p1}$ bond) & $-0.161$ & $-0.174$ & $-0.169$ & $-0.171$ & $-0.166$ & $-0.167$ \\
\hline
$J_2/J_1$ & 0.199 & 0.198 & 0.200 & 0.203 & 0.201 & 0.203 \\
In-plane stiffness, rel.\ to $J_1$ alone & 0.112 & 0.089 & 0.102 & 0.099 & 0.087 & 0.066 \\
$E(F)$ & 0.302 & 0.280 & 0.304 & 0.293 & 0.307 & 0.307 \\
$E(\mathbf q^{*})$ & 0.167 & 0.210 & 0.163 & 0.317 & 0.226 & 0.222 \\
$H_{\mathrm{sat}}^{c}$ (T) & 6.59 & 7.60 & 6.55 & 6.01 & 6.29 & 6.42 \\
rms, fitted / held out & 0.080/0.062 & 0.097/0.084 & 0.081/0.064 & 0.080/0.080 & 0.079/0.077 & 0.080/0.089 \\
\end{tabular}
\end{ruledtabular}
\end{table}

\begin{figure}[htbp]
    \centering
    \includegraphics[width=\linewidth]{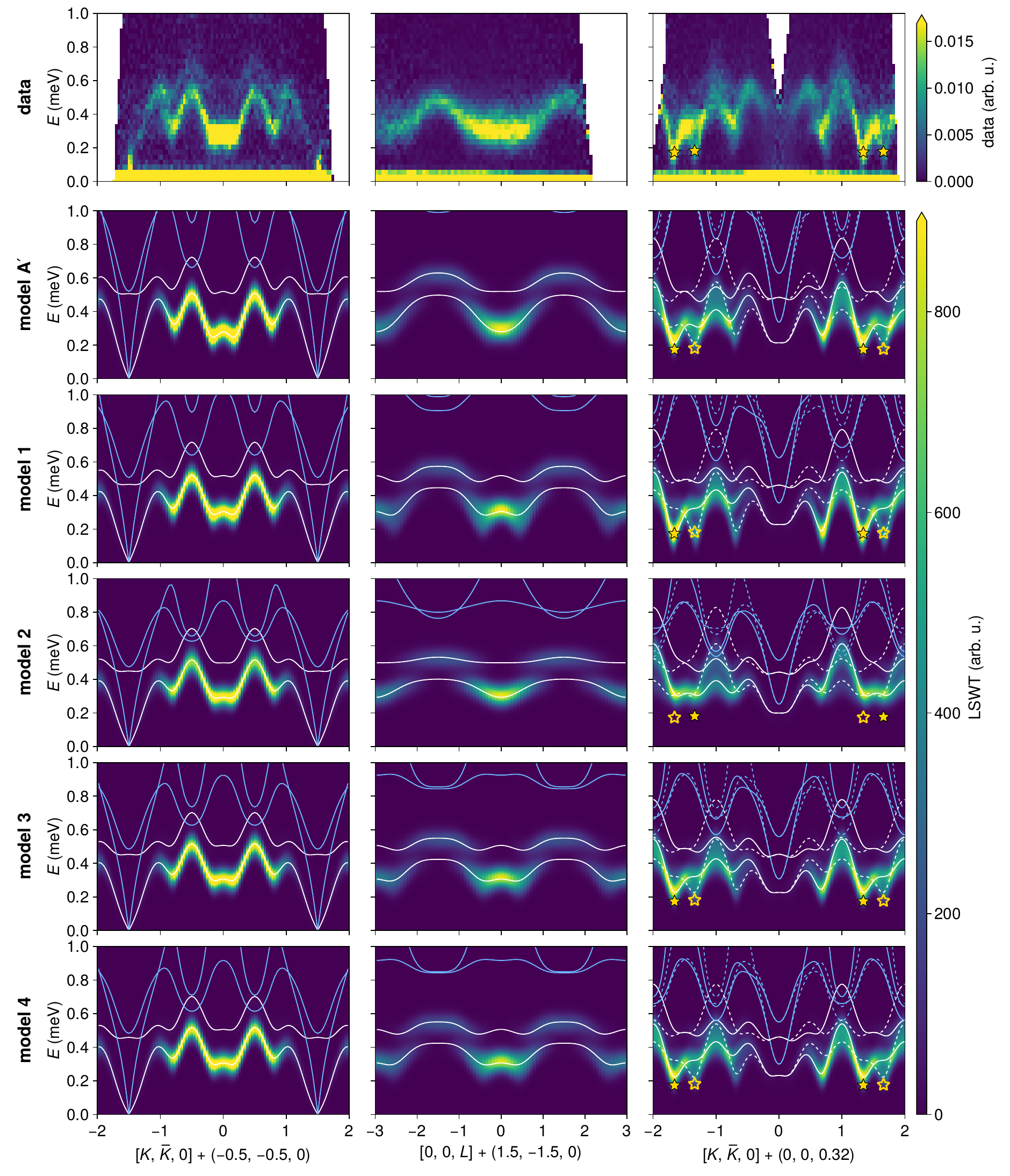}
    \caption{\textbf{Other dispersion-constrained models of the collective excitations of \CZn{} at $T=0.3$~K.} Row 1 shows measured spectra, while the remaining rows show the corresponding linear spin-wave calculations from models A$'$ and 1--4 (Table~\ref{tab:SM_models}). The data in the first two columns were used to fit the model dispersion, whereas the data in the third column, the cut of main-text Fig.~\ref{fig:INS_Modeling}(g), were not used in the fit. White lines show the LSWT dispersion. Blue lines include the first-order energy shift from Eq.~(\ref{eq:magnon_shift}), evaluated at the same fitted exchange parameters. Dashed lines denote the minority twin. Filled and open stars mark $\mathbf q^{*}$ in the majority and minority twins. Calculated intensities are weighted over the two twins ($71{:}29$) and broadened in energy by a Gaussian of $0.09$~meV full width at half maximum.}
 \label{fig:more_model}
\end{figure}

\subsection{Leading $1/S$ correction}
\label{sec:SM_1S}

Table~\ref{tab:1S} lists the results for the six parameter sets of Table~\ref{tab:SM_models}. Across all of them, the zero-point reduction is $\Delta S/S=0.64$--$0.87$, and the soft-mode energies at $F$ and $\mathbf q^{*}$ increase by factors of $4.0$--$7.8$ and $3.4$--$20$, respectively, so that the corrected energies lie far above the measured ones. We call a harmonic fit unstable under the $1/S$ correction when the correction is comparable to the harmonic quantity itself, so that the expansion about the fitted state is not controlled. Each model would also cease to have the in-plane $\mathbf k=0$ state as its classical ground state if $J_2$ alone were increased by only $2.5$--$8\%$ (last column of Table~\ref{tab:1S}). As a benchmarking check of the implementation, the same code applied to the nearest-neighbor spin-$\tfrac12$ honeycomb Heisenberg antiferromagnet, the $J_2/J_1\to0$ end of the gray curves in main-text Fig.~\ref{fig:ring}(a), gives $\Delta S/S=0.52$ and a uniform renormalization of the magnon energies by a factor $1+0.210/(2S)=1.21$, in agreement with spin-wave theory~\cite{Oguchi1960,Weihong1991}, and keeps the Goldstone mode gapless.

\begin{table*}[t]
\caption{\label{tab:1S}Leading $1/S$ results at $S=\tfrac12$ for the parameter sets of Table~\ref{tab:SM_models} (model 2 has $J_{p2}=0$). $\Delta S/S$ is the zero-point reduction of the ordered moment at leading order, $\Delta S/S=\langle a_i^{\dagger}a_i\rangle/S$. Energies (meV) are those of the lowest mode of the majority twin at $F$ and at $\mathbf q^{*}=(\tfrac23,\bar{\tfrac23},0.67)$, from LSWT and including the correction. $J_2^{\mathrm c}/J_1$ is the value at which the in-plane $\mathbf k=0$ state ceases to be the classical ground state when $J_2$ is increased with all other exchanges fixed.}
\begin{ruledtabular}
\begin{tabular}{lccccccc}
Model & $\Delta S/S$ & $E(F)$: LSWT $\to$ $1/S$ & Ratio & $E(\mathbf q^{*})$: LSWT $\to$ $1/S$ & Ratio & $J_2/J_1$ & $J_2^{\mathrm c}/J_1$ \\
\hline
A & 0.85 & 0.302 $\to$ 1.899 & 6.28 & 0.167 $\to$ 3.249 & 19.46 & 0.199 & 0.204 \\
A$'$ & 0.87 & 0.280 $\to$ 2.187 & 7.81 & 0.210 $\to$ 2.757 & 13.16 & 0.198 & 0.210 \\
1 & 0.84 & 0.304 $\to$ 1.854 & 6.09 & 0.163 $\to$ 3.256 & 19.96 & 0.200 & 0.205 \\
2 & 0.64 & 0.293 $\to$ 1.180 & 4.03 & 0.317 $\to$ 1.084 & 3.42 & 0.203 & 0.219 \\
3 & 0.72 & 0.307 $\to$ 1.382 & 4.50 & 0.226 $\to$ 1.733 & 7.67 & 0.201 & 0.216 \\
4 & 0.72 & 0.307 $\to$ 1.349 & 4.39 & 0.222 $\to$ 1.706 & 7.70 & 0.203 & 0.214 \\
Measured & & 0.26--0.28 & & 0.18 & & & \\
\end{tabular}
\end{ruledtabular}
\end{table*}

\subsection{Saturation field}
\label{sec:SM_hsat}

For a field along $c$, the fully polarized state is an exact eigenstate of the U(1)-symmetric XXZ Hamiltonian, and its one-magnon spectrum, $\omega(\mathbf q)=g_\parallel\mu_{\mathrm B}H-S[\mathcal J^{\parallel}_{\mathrm{tot}}-\lambda_\perp(\mathbf q)]$, is exact. Here $\mathcal J^{\parallel}_{\mathrm{tot}}=\sum_j J^{\parallel}_{ij}$ and $\lambda_\perp(\mathbf q)$ is the lowest eigenvalue of the in-plane exchange matrix, minimal at the in-plane $\mathbf k=0$ antiferromagnetic state. Provided saturation proceeds by single-magnon condensation, the saturation field is therefore free of $1/S$ corrections and given by
\begin{equation}
g_\parallel\mu_{\mathrm B}H_{\mathrm{sat}}^{c}=S\left[(1+\Delta_{p1})J_{p1}+6J_1+6J_{c1}+2J_{p2}\right],
\label{eq:hsat}
\end{equation}
where the same-sublattice bonds $J_{c2}$ and $J_2$ cancel. Equation~(\ref{eq:hsat}) gives $6.01$--$7.60$~T for the parameter sets (Table~\ref{tab:SM_models}), within the window of $7\pm1$~T imposed in their selection on the basis of the measured saturation near $7$~T (Fig.~\ref{fig:SI_MH}). Because Eq.~(\ref{eq:hsat}) is free of $1/S$ corrections and does not contain the intra-sublattice $J_2$ and $J_{c2}$, this criterion fixes a combination of the inter-sublattice exchanges that the dispersion alone leaves loosely determined.

\clearpage
\section{Additional data supporting the geometrical checks of the ring}
\label{sec:SM_ring}

Figures~\ref{fig:SI_ring_kkl}--\ref{fig:SI_ring_hk0} show how the measured radii in Fig.~\ref{fig:ring}(g) of the main text are extracted in the three geometries of Fig.~\ref{fig:ring}(c) of the main text (Appendix~\ref{app:ring}). Two rules apply throughout. First, no step uses the twin fraction. The soft modes are extracted from the twin-mixed spectra, and the $L=0$ data are twin-independent. Second, each quantity is obtained by an operation on the data alone, and the same operation is applied to the calculation of model A$'$. What Fig.~\ref{fig:ring}(g) shows is the ratio of the two. Neither quantity is the classical ring radius $r^{*}\simeq0.32$--$0.33\,a^{*}$, and the absolute values depend on details of the operation (fit window, profile definition) which should cancel in the ratio.

\subsection{Soft-mode minima in the $(K,\bar K,L)$ plane}
\label{sec:SM_ring_soft}

\begin{figure}[htbp]
    \centering
    \includegraphics[width=\linewidth]{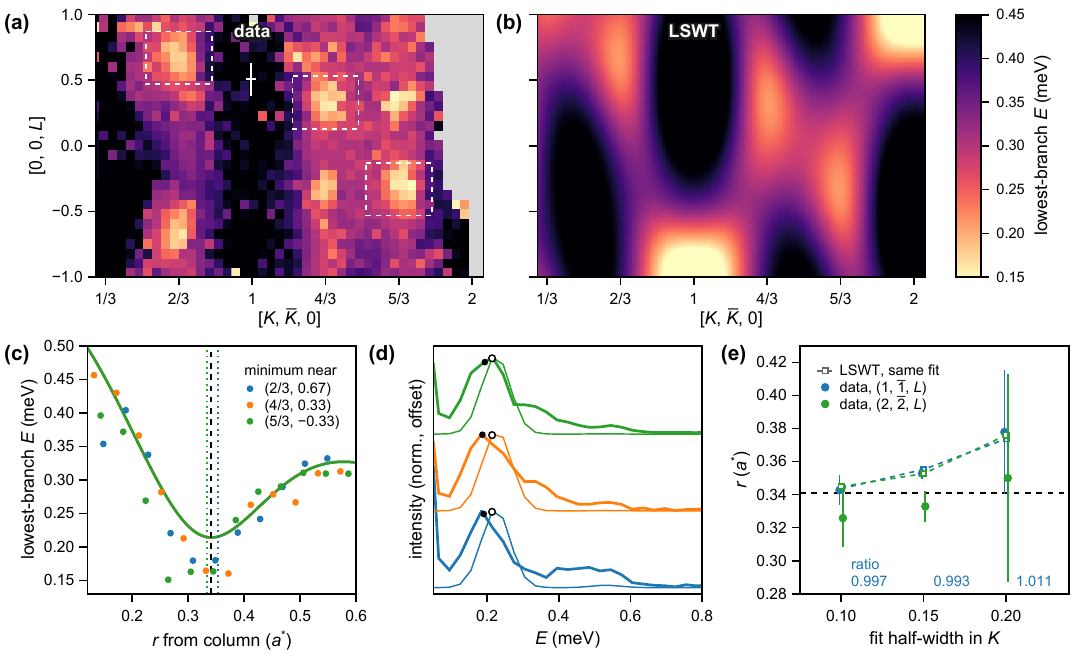}
    \caption{\textbf{Soft-mode minima in the $(K,\bar K,L)$ plane at $0.3$~K.}
    (a)~Energy of the lowest branch of the twin-mixed spectra. Dashed boxes: windows of the paraboloid fits; white cross: the $(1,\bar1,L)$ column located from the inversion pair; gray: no data or no peak.
    (b)~Lowest majority-twin branch of LSWT A$'$, on the same color scale.
    (c)~Lowest-branch energy along $[K,\bar K,0]$ through each fitted minimum, against the distance $r$ from the located column (symbols), and the LSWT branch (line), which is the same for the three minima because they are related by symmetry. Dotted lines: measured radii; dashed line: LSWT minimum, $r=0.340\,a^{*}$.
    (d)~Spectra at the three fitted minima ($3\times3$ pixels; thick lines) and LSWT A$'$ spectra of the majority twin at the corresponding calculated minima, with a Gaussian energy resolution of $0.09$~meV (FWHM) (thin lines), normalized and offset, in the colors of (c). Filled dots: fitted minimum energies of the data; open circles: minimum energy of LSWT A$'$ from the same peak search, $0.214$~meV.
    (e)~Measured radius (filled) and the radius obtained by the identical fit to the LSWT branch (open, dashed) against the half-width of the fit window in $K$ (the window in $L$ scales with it). Numbers: ratio for the $(1,\bar1,L)$ column; dashed line: true LSWT minimum.}
    \label{fig:SI_ring_kkl}
\end{figure}

The extraction is defined as a sequence of operations applied identically to the twin-mixed spectra at $0.3$~K and to $\mathcal S(\mathbf Q,\omega)$ of LSWT A$'$ for the majority twin alone, calculated on the same $(K,L,E)$ grid, integrated over the same perpendicular width, and convolved with the instrumental energy resolution. No twin weighting is needed because, near the minima, the lowest energies carry negligible minority-twin weight, so the lowest branch of the data is that of the majority twin. At each $(K,L)$ pixel, the energy of the lowest branch is obtained from the spectrum in $0.085\le E\le0.9$~meV as follows. As a background estimate that is insensitive to the peaks, we take the intensity exceeded by $80\%$ of the energy bins (the 20th percentile). A local maximum is accepted as a peak if it rises above this background by at least $35\%$ of the difference between the largest intensity in the spectrum and the background. The lowest-energy accepted peak is taken as the lowest branch, and its energy is the intensity-weighted mean energy over the five bins centered on that peak (Fig.~\ref{fig:SI_ring_kkl}(a,b)).

The $(K,\bar K,L)$ plane crosses the majority-twin rings at three accessible positions: near $(\tfrac23,\bar{\tfrac23},0.67)$ and $(\tfrac43,\bar{\tfrac43},0.33)$ on opposite sides of the ring around the $(1,\bar1,L)$ column, and near $(\tfrac53,\bar{\tfrac53},\bar{0.33})$ on the ring around the $(2,\bar2,L)$ column. The minimum $(K^{*},L^{*})$ near each crossing is the vertex of a paraboloid (Fig.~\ref{fig:SI_ring_kkl}(c)) fitted to the lowest-branch energies of the $N$ pixels within $\pm0.15$ in $K$ and $\pm0.20$ in $L$ (dashed boxes in Fig.~\ref{fig:SI_ring_kkl}(a)). Its uncertainty is estimated by bootstrap. Specifically, we form 300 resampled sets, each of $N$ pixels drawn at random from the same window with replacement, so that some pixels enter a set more than once and others not at all. The paraboloid is refitted to each set, and the standard deviation of the 300 vertices is quoted as the uncertainty of the minimum. Because the lowest-branch energies come from a peak search without reliable error bars for individual pixels, and the vertex depends nonlinearly on the fitted coefficients, we estimate its uncertainty by bootstrap rather than from the fit covariance.

The first two minima are related by inversion through $(1,\bar1,\tfrac12)$, so their midpoint locates the $(1,\bar1,L)$ column independently of any model, and half their separation along $[K,\bar K,0]$ gives the radius. Any offset of the column from its nominal position is a momentum-scale offset of the data and is corrected before the radius of the third minimum, about the $(2,\bar2,L)$ column, is evaluated. Figure~\ref{fig:SI_ring_kkl}(d) compares the measured spectra at the three minima with the calculated spectra at the corresponding minima of LSWT A$'$. In each case the lowest peak, which the procedure takes as the lowest branch, appears at nearly the same energy.

Because the dispersion is asymmetric about its minimum, steep toward the column and shallow away from it (Fig.~\ref{fig:SI_ring_kkl}(c)), the vertex of a paraboloid fitted over a finite window shifts outward as the window grows. The quantity compared with the model is therefore the ratio of the radii obtained by the identical procedure from the data and from the calculated spectra. As Fig.~\ref{fig:SI_ring_kkl}(e) shows, the measured and calculated radii both increase with the window, while their ratio stays constant within its uncertainty. The measured radius quoted in Table~I of the main text is this ratio multiplied by the true minimum of LSWT A$'$, $r=0.340\,a^{*}$. The ratio is $0.99$ for the $(1,\bar1,L)$ column, independent of the fit window (Fig.~\ref{fig:SI_ring_kkl}(e)), and $0.94$ for the $(2,\bar2,L)$ column, with a weighted mean of $0.98\pm0.01$ (main-text Fig.~\ref{fig:ring}(g)).

\subsection{Soft-mode minima in the tilted plane}
\label{sec:SM_ring_tilt}

\begin{figure}[htbp]
    \centering
    \includegraphics[width=\linewidth]{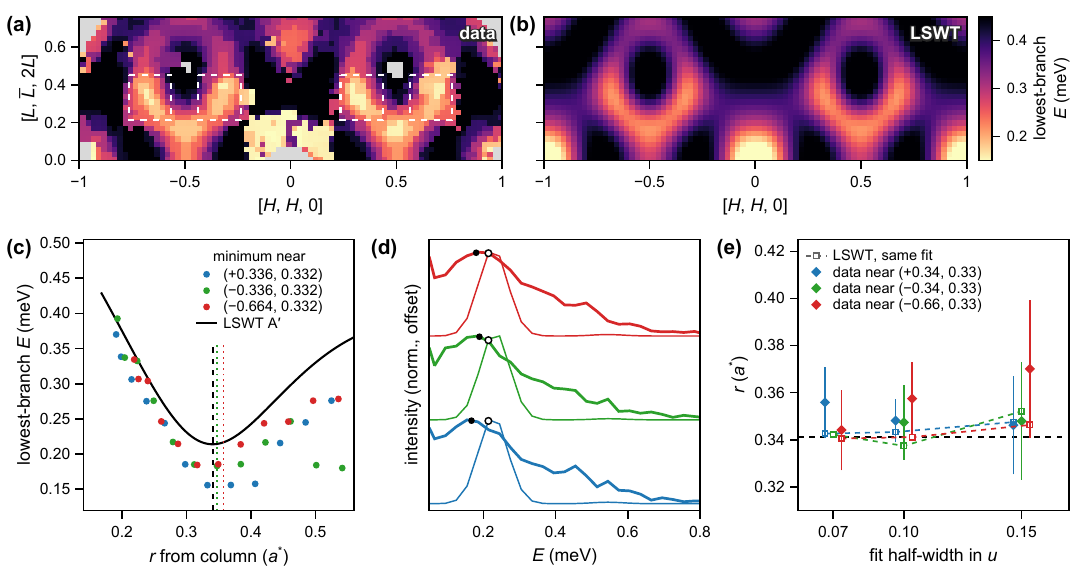}
    \caption{\textbf{Soft-mode minima in the tilted plane at \Tbase~K.}
    (a)~Energy of the lowest branch, averaged over $(u,v)$ and $(u,-v)$, which preserves the twin information, with $-v$ folded onto $+v$; data and calculation are smoothed with the same $3\times3\times3$ average over neighboring bins in $u$, $v$ and energy before the peak search. Dashed boxes: windows of the paraboloid fits; gray: no data or no peak.
    (b)~Lowest minority-twin branch of LSWT A$'$, on the same color scale.
    (c)~Lowest-branch energy along $[H,H,0]$ through the three resolved minima, against the distance $r$ from the column (symbols), and the LSWT branch (line). Dotted lines: fitted minima; dashed line: LSWT minimum, $r=0.340\,a^{*}$.
    (d)~Spectra at the three resolved minima (thick lines) and LSWT A$'$ spectra of the minority twin at the corresponding calculated minima, with a Gaussian energy resolution of $0.09$~meV (FWHM) (thin lines), normalized and offset, in the colors of (c). Filled dots: fitted minimum energies of the data; open circles: minimum energy of LSWT A$'$ from the same peak search, $0.214$~meV.
    (e)~Measured radius (filled) and the radius obtained by the identical fit to the LSWT branch (open, dashed) against the half-width of the fit window in $u$ (the window in $v$ scales with it). Dashed line: true LSWT minimum.}
    \label{fig:SI_ring_tilt}
\end{figure}

In the tilted plane $(u+v,\,u-v,\,2v)$, a point $(u,v)$ lies at $r=[3(\lvert u\rvert-\tfrac12)^{2}+(v-\tfrac12)^{2}]^{1/2}\,a^{*}$ from the column through $(1,0,L)$ (or $(0,\bar1,L)$ for $u<0$) and at height $\lvert L\rvert=2v$. A soft surface of radius $r$ that is nearly independent of $L$ around the column therefore appears in the plane as an ellipse centered at $(\pm\tfrac12,\tfrac12)$, where the plane meets the column at the majority-twin Bragg points $(1,0,1)$ and $(0,\bar1,1)$. The classical ring of the minority twin, the loop of radius $r^{*}$ on which $\lambda_\parallel(\mathbf q)$ is minimal, meets this plane at two points about each column, $(0.340,0.326)$ and $(0.660,0.326)$ about $(1,0,L)$ for model A$'$ (Appendix~\ref{app:ring} of the main text), and at the corresponding points about $(0,\bar1,L)$ (diamonds in main-text Fig.~\ref{fig:ring}(c)). These crossings lie at $r\approx0.33\,a^{*}$ and $\lvert L\rvert\approx0.65$. The fit windows below are centered at $(\pm0.336,0.332)$ and $(\pm0.664,0.332)$, within $0.006$ of these points. In the data, the minority ellipses are clearly resolved and follow the calculated minority branch (Fig.~\ref{fig:SI_ring_tilt}(a,b)).

The \Tbase~K spectra at $(u,v)$ and $(u,-v)$ are related by symmetry and are averaged to improve the statistics. Points at $u$ and $-u$ are not averaged, because the $u$ bins are not centered symmetrically about $u=0$, so the crossings at $u>0$ and $u<0$ are analyzed separately. The lowest-branch energy and the minima are obtained as in Sec.~\ref{sec:SM_ring_soft} (Fig.~\ref{fig:SI_ring_tilt}(a)), after a $3\times3\times3$ average over neighboring bins in $u$, $v$ and energy, since the \Tbase~K data are too noisy for a stable peak search in single bins. The minimum near each crossing is then located by a paraboloid fit within $\pm0.10$ in $u$ and $\pm0.12$ in $v$, and counts as resolved when the paraboloid curves upward in both directions and its vertex lies inside the window. Three crossings give resolved minima at $(u^{*},v^{*})=(0.327(5),\,0.323(10))$, $(-0.328(8),\,0.321(20))$ and $(-0.665(5),\,0.286(23))$, i.e., $r=0.348(9)$, $0.347(16)$ and $0.357(16)\,a^{*}$, at $0.17$--$0.19$~meV (Fig.~\ref{fig:SI_ring_tilt}(c,d)). At the fourth, $(0.664,\,0.332)$, other low-energy loops in Fig.~\ref{fig:SI_ring_tilt}(a) pass through the fit window and no minimum is resolved. These data were taken close to $T_{\mathrm N}$, where the measured mode at $F$ is significantly softer than at $0.3$~K (Fig.~\ref{fig:SI_Tdep}). In line with this, the minima lie $10$--$20\%$ below $0.214$~meV, the minimum of the minority branch of LSWT A$'$ obtained from the same peak search, which describes the $0.3$~K spectra.

The identical fit to the lowest minority-twin branch of LSWT A$'$ (Fig.~\ref{fig:SI_ring_tilt}(b)) gives $r=0.343$, $0.337$ and $0.341\,a^{*}$ (true minimum $0.340\,a^{*}$), so that $r/r_{\mathrm{LSWT}}=1.01(3)$, $1.03(5)$ and $1.05(5)$, with a weighted mean of $1.024\pm0.021\,(\mathrm{stat})\pm0.014\,(\mathrm{sys})$. The systematic error is determined by the change of the mean when the window is widened to $\pm0.15$ in $u$, which gives $1.00$, $0.99$ and $1.07$ (weighted mean $1.01\pm0.04$; Fig.~\ref{fig:SI_ring_tilt}(e)). In a narrower window ($\pm0.07$ in $u$), the crossing at $(-0.336,\,0.332)$ is not resolved, and the other two give $1.04$ and $1.01$.

\subsection{Diffuse scattering at $L=0$}
\label{sec:SM_ring_hk0}

\begin{figure}[htbp]
    \centering
    \includegraphics[width=\linewidth]{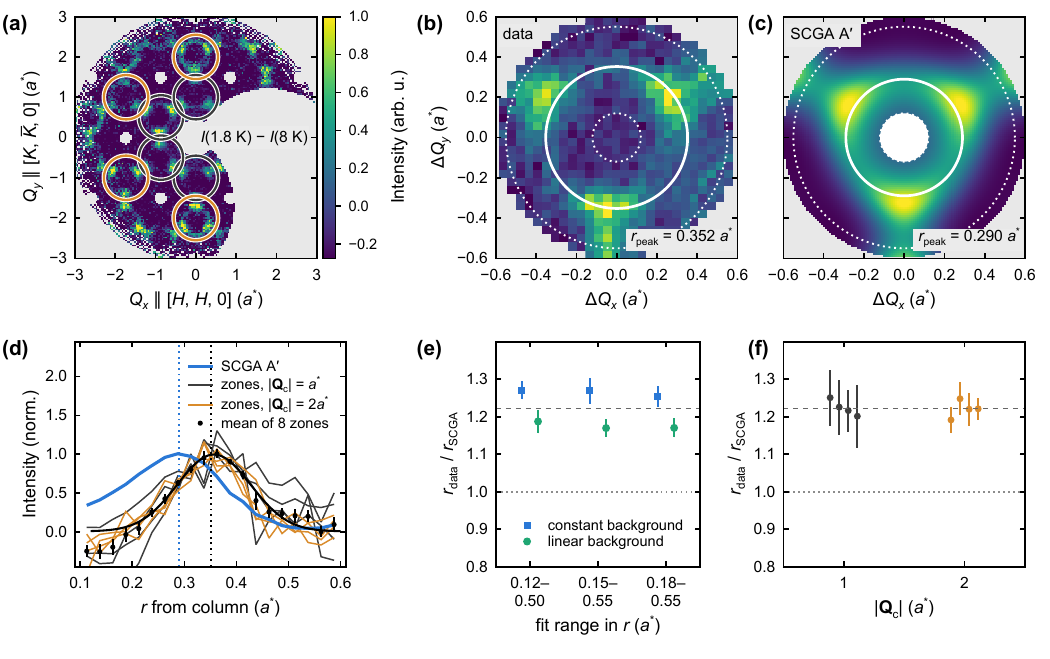}
    \caption{\textbf{Radius of the $L=0$ diffuse scattering in the $(H,K,0)$ plane.}
    (a)~Elastic diffuse scattering, $I(1.8\,\mathrm K)-I(8\,\mathrm K)$. Circles: the zones used ($r\le0.55\,a^{*}$), at $\lvert\mathbf Q_{\mathrm c}\rvert=a^{*}$ (dark gray) and $2a^{*}$ (orange).
    (b)~Data in the zone centered at $(0,\bar1,0)$ and (c)~SCGA difference map of model A$'$ between $T/T_{\mathrm N}=1.13$ and $5.0$, averaged over $L$, each on its own color scale. Dotted circles: envelope of the fit ranges, $0.12\le r\le0.55\,a^{*}$; solid circles and labels: fitted peak radius in this zone.
    (d)~Azimuthally averaged radial profiles, background subtracted and normalized, for the individual zones (thin lines, colors as in (a)), their mean (symbols, with standard errors and Gaussian fit), and SCGA A$'$ (blue). Dotted lines: peak radii.
    (e)~Mean ratio of the measured to the calculated peak radius over the eight zones for each fit range, with a constant (squares) or linear (circles) background; error bars: standard deviation over zones.
    (f)~Ratio per zone (median of the six fit variants; error bars: half their range). Dashed lines: mean ratio; dotted line: ratio of 1.}
    \label{fig:SI_ring_hk0}
\end{figure}

The elastic data in the $(H,K,0)$ plane at $1.8$~K, above $T_{\mathrm N}$, minus those at $8$~K are analyzed as follows. Points within $0.15\,a^{*}$ of a nuclear Bragg position and at $\lvert\mathbf Q\rvert<0.45\,a^{*}$ are masked. Around each column, the diffuse intensity forms three lobes related by the threefold axis of the column (Fig.~\ref{fig:SI_ring_hk0}(a, b)). The data were reduced with $a=9.09$~\AA{}, $c=13.28$~\AA{}, and a sample-rotation offset $\Delta A3=1^{\circ}$, with which the nuclear Bragg peaks of the unsubtracted elastic data lie at their integer positions within the bin width.

At each column, the intensity is averaged over $\varphi$ and the radial profile is fitted with a Gaussian peak on a background (Fig.~\ref{fig:SI_ring_hk0}(d)). The fit is repeated for six variants (fit ranges $0.12$--$0.50$, $0.15$--$0.55$, and $0.18$--$0.55\,a^{*}$, each with a constant or a linear background), and we take the median of the six for each zone, with half their range as its uncertainty. None of the eight zones used is centered on a Bragg position, so the mask does not enter the fit ranges. The mean over the eight zones is $r_{\mathrm{peak}}=0.352\pm0.004\,a^{*}$ (standard deviation over zones). The vertical acceptance of MACS, $\pm6.8^{\circ}$, integrates the elastic data over $\lvert L\rvert\le0.39$~r.l.u. The SCGA difference map of model A$'$ between $T/T_{\mathrm N}=1.13$ and $5.0$ is therefore averaged over $L$ with a Gaussian of the same rms width, $\sigma_L=0.22$~r.l.u., and the identical operation then gives $0.289\,a^{*}$ ($0.280$--$0.298$ over the variants). The ratio is $1.22\pm0.02$ (standard deviation over zones), with no dependence on $\lvert\mathbf Q_{\mathrm c}\rvert$ (Fig.~\ref{fig:SI_ring_hk0}(f)), and has a systematic uncertainty of $\pm0.04$ from the background model, since the variant means are $1.25$--$1.27$ for a constant and $1.17$--$1.19$ for a linear background (Fig.~\ref{fig:SI_ring_hk0}(e)). As a cross-check, fitting the data with the SCGA map stretched radially by a factor $s$ gives $s={1.21}\pm{0.01}\,(\mathrm{stat})\pm{0.04}\,(\mathrm{sys})$.

\end{document}